\documentclass[11pt]{article}
\usepackage[margin=1in]{geometry}
\usepackage{amsmath,amsthm,amssymb,mathtools}
\usepackage{bbm}
\usepackage{svg}
\usepackage[textsize=tiny,textwidth=1.9cm,color=green!50!gray]{todonotes} 
\usepackage{float}
\usepackage{xcolor}
\usepackage{thm-restate}
\usepackage[colorlinks=true]{hyperref}
\usepackage[capitalize]{cleveref}
\usepackage{lineno}
\usepackage{algorithm}
\usepackage{thm-restate}
\usepackage[noend]{algpseudocode}
\usepackage{xspace}
\usepackage{setspace}
\usepackage{tikz}

\usepackage{cleveref}

\usetikzlibrary{automata, positioning}

\hypersetup{
    citecolor=orange,
    urlcolor=magenta
}

\newcommand{\opt}{\textsc{Opt}\xspace}
\newcommand{\Opt}{\textsc{Opt}\xspace}
\newcommand{\OPT}{\textsc{Opt}\xspace}
\newcommand{\Alg}{\textsc{Alg}}
\newcommand{\vol}{\mathrm{vol}}
\newcommand{\old}{\mathrm{old}}
\newcommand{\new}{\mathrm{new}}

\newcommand{\Th}{^{\mathrm{th}}}
\newcommand{\floor}[1]{\left\lfloor#1\right\rfloor}
\newcommand{\ceil}[1]{\left\lceil#1\right\rceil}
\newcommand{\abs}[1]{\left|#1\right|}
\newcommand{\prob}[2][]{\mathbb{P}_{#1}\left[#2\right]}
\newcommand{\expec}[2][]{\mathbb{E}_{#1}\left[#2\right]}
\newcommand{\var}[2][]{\mathrm{Var}_{#1}\left[#2\right]}

\newcommand{\whp}{\text{w.h.p.}}

\renewcommand{\epsilon}{\varepsilon}
\newcommand{\eps}{\varepsilon}
\renewcommand{\hat}{\widehat}

\DeclareFontFamily{U}{mathx}{}
\DeclareFontShape{U}{mathx}{m}{n}{ <-> mathx10 }{}
\DeclareSymbolFont{mathx}{U}{mathx}{m}{n}
\DeclareFontSubstitution{U}{mathx}{m}{n}
\DeclareMathAccent{\widecheck}{0}{mathx}{"71}
\renewcommand{\check}{\widecheck}

\newtheorem{theorem}{Theorem}[section]
\newtheorem{lemma}[theorem]{Lemma}
\newtheorem{claim}[theorem]{Claim}
\newtheorem{remark}[theorem]{Remark}
\newtheorem{corollary}[theorem]{Corollary}
\newtheorem{proposition}[theorem]{Proposition}

\theoremstyle{definition}

\DeclareMathOperator{\concat}{\boldsymbol{\cdot}}

\algrenewcommand\algorithmicrepeat{\textbf{run}}

\title{Optimal Online Bin Packing under \\Prophet, Random-Order, and Learning-from-Samples Models\footnote{A preliminary version appeared at FOCS '26.
Part of this work was done when Kailash was an intern and Samyak was a research associate at IISc.}}

\author{
Kailash Gopal Darmasubramanian\\
Indian Institute of Technology Madras\\
\texttt{kailash.gopal@gmail.com}
\and
Samyak Jha\\
Indian Institute of Science\\
\texttt{samyakjha05@gmail.com}
\and
Arindam Khan\\
Indian Institute of Science\\
\texttt{arindamkhan@iisc.ac.in}
\and
K. V. N. Sreenivas\\
Indian Institute of Science\\
\texttt{venkatanaga@iisc.ac.in}
}

\date{\empty}

\begin{document}

\maketitle
\pagenumbering{roman}
\begin{abstract}

We give a unified and asymptotically optimal approach to online bin packing in stochastic settings. We introduce the {\sc Learn-and-Execute} framework, which achieves the gold-standard guarantee of $\OPT + o(\OPT)$ bins, where $\OPT$ denotes the optimal number of bins, across a broad range of models, including non-identical distributions (the prophet setting), stochastic arrival models, and learning-augmented settings. 

Our key insight is that a coarse structural representation of the input can be learned from a small sample via {\em linear grouping}. We then instantiate this framework in three canonical stochastic models.

\smallskip
\noindent
\textbf{(i) Prophet.} In the {\em prophet bin packing} problem, where items arrive from independent, non-identical distributions, we show that no algorithm can achieve a $(1+\varepsilon)$-competitive ratio, even with access to any constant number of moments of each distribution. In contrast, using only a single prior sample per distribution, our algorithm achieves a packing into $\OPT + o(\OPT)$ bins.

\smallskip
\noindent
\textbf{(ii) Learning-from-samples.} In the {\em adversarial-order-with-sample} (AOS) model, a uniformly random $p$-fraction of the input is revealed in advance, and the remaining items arrive in adversarial order. Our algorithm achieves $\OPT + o(\OPT)$ bins even when $p$ is subconstant.

\smallskip
\noindent
\textbf{(iii) Random-order.} In the {\em random-order model}, items arrive in a uniformly random permutation. This model generalizes the {\em IID model}, where items are drawn from an unknown i.i.d.\ distribution. 
Shor (Combinatorica 1986) showed that any online algorithm must use $\opt+\Omega(\sqrt{\opt \log \opt})$ bins,  even for the IID model. Previously, the best-known (polynomial-time) competitive ratios for the random-order and IID models were $(3/2 - 10^{-10})$ (Hebbar et al., SODA~2024) and $(1+\varepsilon)$ (Ayyadevara et al., ICALP~2022), respectively. Our results establish optimal competitive ratios for both models, resolving a longstanding open problem posed by Kenyon (SODA 1996).
\end{abstract}
\newpage
\tableofcontents
\newpage

\setcounter{page}{1}
\pagenumbering{arabic}
\section{Introduction}

The bin packing problem is a central and extensively studied problem in combinatorial optimization. 
It is a prototypical strongly NP-hard \cite{GareyJ78} resource allocation problem. It also models resource allocation under uncertainty, where the  uncertainty can stem from randomness or lack of complete information about the future. 
Thus, bin packing has been the cornerstone for multiple algorithmic paradigms, including approximation algorithms \cite{DBLP:conf/stoc/GareyGU72, johnson-thesis, CoffmanGareyJohnson1997}, online algorithms \cite{ullman1971performance, DBLP:journals/jcss/Johnson74, csirik2005line}, and probabilistic analysis \cite{Shapiro1977, Lueker1982, hofri1987bin, coffman1993probabilistic}.  
In the classical bin packing problem, we are given a list of $n$ items $(x_1, x_2, \dots, x_n)$, where item $x_i$ has size $\vol(i) \in (0,1]$ for $i \in [n]$, and our goal is to pack them into the minimum number of unit-capacity bins (i.e., partition them into a minimum $m$ number of subsets $B_1, B_2, \dots, B_m$ such that $\sum_{x_i \in B_j} \vol(i) \le 1$ for all $j \in [m]$).
In the online variant, the items appear one by one. Once an item $x_i$ appears, we need to feasibly pack it into some bin immediately and irrevocably, before the future items (i.e., $x_{i+1}, \dots, x_n$) are revealed. 
For a bin packing algorithm $\mathcal{A}$, its performance guarantee is given by
$R_{\mathcal{A}}^{\infty}
= \limsup_{m\to\infty}
\{\sup_{I:\Opt(I)=m}
({\mathcal A(I)}/{\Opt(I)})
\}$, here $\mathcal{A}(I)$ and ${\Opt(I)}$ (for brevity, sometimes denoted by $\opt$) denote the number of bins used by $\mathcal{A}$ and the optimal algorithm on instance $I$, respectively.
If $\mathcal A$ is an offline algorithm, this is called the \emph{asymptotic approximation ratio}; if $\mathcal A$ is online, it is called the \emph{competitive ratio}.

For (offline) bin packing, de la Vega and Lueker  \cite{VegaL81} introduced the {\em linear grouping} technique to obtain an algorithm with asymptotic approximation ratio of $(1+\eps)$, working in time $C_{\eps}+Cn \log(1/\eps)$, where $C_{\eps}$ is a constant that depends only on $\eps$ and $C$ is an absolute constant. 
Then  Johnson~\cite{johnson1982npcolumn4} asked: ``Is there a polynomial time algorithm $\mathcal{A}$ with $R_{\mathcal{A}}^{\infty}=1$?". He answered in the affirmative by providing a packing in $\Opt+o(\Opt)$ bins. Packing into $\Opt+o(\Opt)$ bins has since remained the ``gold standard" for bin packing problems. 
Afterwards, Karp and Karmarkar \cite{KarmarkarK82} obtained a packing into $\Opt+O(\log^2(\Opt))$ bins. The present best guarantee is $\Opt+O(\log(\Opt))$, due to Hoberg and Rothvoss \cite{DBLP:conf/soda/HobergR17}. 
For online bin packing, however, Yao \cite{yao1980new} already showed a hardness of 3/2 on competitive ratio.  The present best upper bound and lower bound on competitive ratio for bin packing are 1.57829 \cite{BaloghBDEL18} and 1.54278 \cite{DBLP:journals/algorithmica/BaloghBDEL21}, respectively.
These lower bounds for online bin packing motivated the study of online bin packing in stochastic settings, where items arrive online but partial (stochastic) information about the input  is available. The two most-studied models are the IID model and the random-order model. 

In the \emph{IID model}~\cite{coffman1993probabilistic}, the input \(I_n(F) := (X_1, X_2, \dots, X_n)\) appears online and is a sequence of $n$ i.i.d.\ random variables drawn from an unknown distribution $F$ supported on $(0,1]$. 
The performance of an algorithm is evaluated via the \emph{expected competitive ratio (ECR)} defined as
\begin{align*}
    ECR_{\mathcal A} := \lim_{M\to\infty}\sup_{n,F:\expec{\opt(I_n(F))} \ge M}\frac{\mathbb{E}[\mathcal A(I_n(F))]}{\mathbb{E}[\OPT(I_n(F))]}.
\end{align*} 
Much of the prior work focuses on uniform distributions (continuous or discrete).
A large body of work \cite{coffman1980stochastic, LL87, bentley1984some, shor1986average,coffman1997bin} studies specific heuristics such as Best-Fit (BF), Next-Fit (NF),  Harmonic algorithms, etc.
Shor \cite{shor1986average} showed that even for uniform distribution on $[0,1]$,  any online algorithm must use $n/2+\Omega{(\sqrt{n \log n})}$ bins. 
Rhee and Talagrand~\cite{rhee1993lineB} designed an algorithm that, with high probability, uses $\OPT+O(\sqrt{n}\log^{3/4}n)$ bins for any distribution $F$ on $(0,1]$. However, the competitive ratio of their algorithm can be large when $\OPT\ll n$. Recently, \cite{DBLP:conf/icalp/AyyadevaraD0S22} gave an algorithm with ECR of $(1+\eps)$ under the IID model for arbitrary general distributions. They mention the following open problem: ``An interesting question of theoretical importance is to find whether achieving an ECR of 1 is possible or not."

Kenyon~\cite{DBLP:conf/soda/Kenyon96} initiated the study of another stochastic model -- the random-order model -- with bin packing as the foundational problem. 
In the \emph{random-order model}, the adversary specifies the multiset of items, but their arrival order is chosen uniformly at random. The performance is measured  by  the \emph{asymptotic random-order ratio (ARR)}:
$
RR_{\mathcal{A}}^{\infty} :=
\limsup_{m \to \infty}
\left(
\sup_{I:\OPT(I)=m}
\frac{\mathbb{E}[\mathcal{A}(I_\sigma)]}{\OPT(I)}
\right)
$, 
 where $\sigma$ is drawn uniformly at random from the set of permutations of $n$ items, and
$I_\sigma := (x_{\sigma(1)},\dots,x_{\sigma(n)})$ denotes the permuted sequence.
The random-order model generalizes the IID  model~\cite{albers_et_al_MFCS}, and therefore lower bounds in the IID  model also apply to the random-order model.
Kenyon~\cite{DBLP:conf/soda/Kenyon96} analyzed Best-Fit (BF) algorithm, showing $1.08 \le RR_{BF}^{\infty} \le \tfrac{3}{2}$.
She conjectured that $RR_{BF}^{\infty}$ is around $1.15$. The conjecture has attracted considerable attention over the past two decades. Recently, the upper bound was slightly improved to $3/2 - 10^{-10}$ ~\cite{soda-gadgets}, and the present best lower bound is 1.158 \cite{EpsteinL25a}.
Despite decades of work, Kenyon's question \cite{DBLP:conf/soda/Kenyon96} of finding an asymptotically optimal (i.e., ARR 1) algorithm (even in exponential time) remains open. Fischer~\cite{fischer_thesis} presented an exponential-time algorithm achieving ARR $(1+\varepsilon)$ and commented that the replacement procedure by Rhee and Talagrand and their First-Fit approach may not be enough, and a new approach might be necessary to obtain ARR of 1. 
Best-Fit still remains the best-known polynomial-time algorithm with ARR $3/2 - 10^{-10}$ and \cite{soda-gadgets} mentions: ``Another interesting question is to find a polynomial-time algorithm with a $(1 + \eps)$ random-order ratio (or show its impossibility)."

While the IID and random-order models implicitly assume a degree of symmetry or stationarity, many real-world scenarios involve heterogeneous inputs, where the items are drawn from non-identical distributions. This setting is captured by the \emph{prophet model}~\cite{krengel1977semiamarts, krengel1978stopping}, which has been extensively studied for constrained selection problems. Notable examples include matroid constraints~\cite{KleinbergWeinberg12, FeldmanSV15}, bipartite matching and related allocation problems~\cite{FeldmanSV15, GravinWZ16}, as well as applications in mechanism design~\cite{ChawlaHK07, ChawlaHK10}.
In the \emph{prophet bin packing} problem, each item $x_i$ is drawn independently from its own distribution $F_i$. This heterogeneity fundamentally breaks the “learn-one-distribution” paradigm underlying IID settings, as the algorithm now must cope with a sequence of potentially disparate distributions.
Azar, Kleinberg, and Weinberg~\cite{azar2014prophet} introduced \emph{order-oblivious algorithms} for some problems in the prophet setting. This follows a two-phase paradigm: in the first phase, the algorithm observes a uniformly random sample without making decisions, and in the second phase, the remaining items arrive in an adversarial order and must be processed online. They showed that for packing problems in the random-order model, such order-oblivious algorithms can be converted into prophet algorithms using only a single sample from each distribution.
However, this approach does not directly extend to bin packing, which is fundamentally a covering problem. 
Further, there is no known asymptotically optimal {\em order-oblivious} algorithm for bin packing.
Kaplan, Naori, and Raz~\cite{kaplan2020competitive} introduced a related model, the \emph{adversarial-order-with-sample} (AOS) model, in which a small random sample is revealed in an initial training phase, followed by an adversarially ordered testing phase on which the performance is evaluated. They also define the \emph{random-order-with-sample} (ROS) model, where the testing phase itself is randomly ordered and the performance is measured across both phases.
These models fall broadly under the umbrella of {\em learning-augmented algorithms}. They have been studied for a range of optimization problems, including load balancing, network design, clustering, and facility location~\cite{ArgueF0S22, lattanzi2021robust}. Although bin packing has been explored in other learning-augmented settings, such as those with predictions or advice~\cite{BoyarKLL16, AngelopoulosKS23, Gehnen25}, to the best of our knowledge, it has not been studied in the prophet or AOS models. This leaves a fundamental gap in our understanding of online bin packing under  partially revealed input  or heterogeneous stochastic instances.

\subsection{Our Contributions}
We obtain asymptotically optimal guarantees across the prophet, AOS, random-order, and IID models, thereby resolving several longstanding open problems from~\cite{DBLP:conf/soda/Kenyon96, fischer_thesis, DBLP:conf/icalp/AyyadevaraD0S22, soda-gadgets}.

Our approach is based on a two-stage framework: \textsc{Learn-and-Execute}. See \Cref{sec:lande} for details.

\noindent \textbf{Learn phase.}
Given a set of items $S$ (either a prefix of the input or samples from the underlying distributions), we extract coarse structural information about the instance. We define a threshold $\delta$ to classify items into \emph{large} or \emph{small}, and partition large items into groups using linear grouping~\cite{VegaL81}. Unlike classical applications, we need a delicate choice of a superconstant number of groups to capture a finer structure.
\footnote{This exposes a fundamental trade-off: the number of groups must be large to tame rounding error, yet small to preserve statistical stability. See \cref{sec:round} for a discussion on feasible rounding strategies.} 
We then construct a surrogate instance $S'$ (obtained by suitably replicating $S$) and compute a near-optimal packing of $S'$ using the algorithm of Karmarkar and Karp~\cite{KarmarkarK82}, which uses $\OPT(S') + O(\log^2 \OPT(S'))$ bins. We refer to this packing as the \emph{blueprint packing}. Intuitively, $S'$ serves as a proxy for the full input $I$, and the blueprint captures its coarse packing structure.
Our key insight is that such a packing structure suffices to simulate a near-optimal offline packing in an online manner, without precise knowledge of the complete input.

\noindent \textbf{Execute phase.}
Using the blueprint packing, we process the (remaining) items in $I$ online. Each bin in the blueprint reserves space (slots) for items of different types. Small items are packed greedily into the designated residual space, opening new bins if necessary. 
For large items, we pack each arriving item into its corresponding slot. 
If no suitable slot is available, the item is placed in a new bin greedily.
A key technical step is to show that, with high probability, the realized number of items in each size group closely matches the estimates derived from $S'$. This follows from careful application of concentration bounds tailored to each stochastic model. Consequently, most items can be accommodated within the blueprint packing.
By carefully choosing parameters, we ensure that the number of additional bins opened during execution is $o(\OPT(I))$.

\medskip

We instantiate this framework to obtain asymptotically optimal guarantees across multiple models.
While the competitive ratios of these models are defined in terms of expectation, our algorithm in fact achieves $\OPT + o(\OPT)$ bins with high probability.



\paragraph{Prophet Bin Packing.}

We introduce the \emph{prophet bin packing} problem, where a sequence of $n$ items arrives online such that the $i$-th item $X_i$ is drawn independently from a (possibly distinct) distribution $\mathcal{X}_i$. Let $\mathbb{X} = (\mathcal{X}_1, \dots, \mathcal{X}_n)$ denote the joint distribution, and let $I_n = (X_1, \dots, X_n)$ denote the realized input sequence. The goal is to pack items irrevocably upon arrival using as few bins as possible.
In the absence of distributional information, this problem is as hard as classical online bin packing. We therefore assume that the algorithm is given one sample from each distribution $\mathcal{X}_i$ in advance. 
Let $S = (x_1,\dots,x_n)$ denote the sequence of samples, with $x_i \sim \mathcal{X}_i$ independently. This set $S$ is given before the online arrival of input items in $I_n$.  
We evaluate performance using the expected competitive ratio:
$
ECR_{\mathcal{A}} := \limsup_{m \to \infty} \left( \sup_{\mathbb{X} : \mathbb{E}[\OPT(I_n)] = m} 
\frac{\mathbb{E}_{I_n, S \sim \mathbb{X}}[\mathcal{A}(I_n; S)]}{\mathbb{E}_{I_n \sim \mathbb{X}}[\OPT(I_n)]} \right)$.

This is the first study of bin packing under non-identical distributions. The previous
 techniques for stochastic bin packing problems, e.g., stochastic upright matching \cite{rhee1993lineB}, sum-of-squares \cite{csirik2006sum}, etc., were mostly tailor-made for the i.i.d.~(or random-order) case.
One challenge here is that the sample $x_i$ and the realized input $X_i$ for a particular distribution may differ significantly with non-negligible probability. Nevertheless, we show that the coarse structural properties of $I_n$ and $S$ are similar, with high probability. 
A key ingredient in our analysis is \emph{distributional linear grouping}, which allows us to approximate $n$ (non-identical) distributions by a single mixture distribution with small support size. Using this, we show that the blueprint packing based on the sample can accommodate most of the items in the realized input.
We use the given  $n$ samples as $S'$ and set $\delta$ to be a subconstant quantity $\vol(S')^{-1/10}$, and then use the \textsc{Learn-and-Execute} framework to obtain the following result: \footnote{For any set $J$, we define $\vol(J)= \sum_{x_i \in J} \vol(x_i)$, $\max(J)=\max_{x_i \in J}x_i$, and $\min(J)=\min_{x_i \in J}x_i$.} 

\begin{theorem}
\label{thm:prophet-upper}
There exists a polynomial-time, deterministic online algorithm $\mathcal{A}$ that, given one sample from each distribution $\mathcal{X}_i$, achieves
$\expec{\mathcal{A}(I_n)} \le \expec{\OPT(I_n)} + o(\expec{\OPT(I_n)})$, 
where the expectation is over the randomness in both the samples and the input.
\end{theorem}

We complement this with an impossibility result that the moment information alone is insufficient.
The techniques for this result are similar to \cite{cristi-moments}, who studied the power of moment information in case of prophet inequalities.

\begin{restatable}{theorem}{prophetlb}
\label{thm:prophet-lb}
For any constant $K$, any algorithm (even randomized) that is given only the first $K$ moments of each distribution 
must incur an expected competitive ratio of at least $1 + \Omega\left(\frac{1}{K}\right)$.
\end{restatable}

This lower bound extends to superconstant moments as well: even if an algorithm knows the first $(\mathbb{E}[\opt(I_n)])^{\varepsilon}$ moments of each distribution, it cannot achieve a packing into $\expec{\OPT(I_n)} + o(\expec{\OPT(I_n)}^{1-\varepsilon})$ bins, in expectation.
Our construction uses families of distributions that match on the first $K$ moments but differ in mass near the mean, forcing incompatible packing decisions. The construction relies on symmetric moment-matching distributions obtained via a Vandermonde-matrix-based interpolation argument. See \Cref{sec:prophet} for details on prophet bin packing.

\paragraph{AOS Model.}
In the  \emph{adversarial-order-with-sample} (AOS) model, given an input $I$, the arrival sequence $I_p^n$ is defined as follows:
first, $pn$ items are drawn uniformly at random from $n$ items and given as an offline sample, and then the remaining $(n-pn)$ items arrive online in an adversarial order.
It is standard \cite{ArgueF0S22} to assume that the value of $n$ is known. 
Here, the performance is measured in terms of {\em expected competitive ratio (ECR)}:
$ECR_{\mathcal{A}} :=
\limsup_{m \to \infty}
\left(
\sup_{I:\OPT(I)=m}
\frac{\mathbb{E}[\mathcal{A}(I_{p}^n)]}{\OPT(I)}
\right).
$ 
While performance in this model is typically evaluated only on the online phase, our algorithm achieves guarantees over the entire input.\footnote{\cite{kaplan2020competitive,ArgueF0S22}, e.g., treat $I\setminus S$ as the input, where $S$ is the offline sample, and compare the performance against $\opt(I\setminus S)$. We consider the requirement that the entire set $I$ be packed, with the algorithm's cost compared against $\opt(I)$. This will mainly simplify the exposition of the random-order model, where we use the AoS algorithm as a black box.
}
See \Cref{sec:aos} for details.

\begin{theorem}
\label{thm:aosupper}
Let $I$ be an instance with $n$ items, and suppose a uniformly random subset of $pn$ items is revealed offline.
If $p \ge \Omega(\vol(I)^{-1/20})$, 
then there exists a polynomial-time, deterministic, online algorithm that packs $I$ using
$\OPT(I) + o(\OPT(I))$
bins in expectation, even when the remaining items arrive in adversarial order.
\end{theorem}
This establishes the asymptotically optimal guarantee for bin packing even with a sample of subconstant fraction of the input. 
At a high level, we amplify the sample by constructing a surrogate instance $S'$ consisting of $1/p$ copies of the observed sample $S$, and set $\delta = \left(\frac{p}{\vol(S)}\right)^{1/10}$. While the algorithm follows our \textsc{Learn-and-Execute} framework, the analysis involves new challenges.
Since $p$ may be subconstant, we must show that $\OPT(S')$ approximates $\OPT(I)$ with high probability. We establish this using structural properties of linear grouping together with properties of the bin packing configuration LP.
Also, the analysis requires concentration bounds for sampling without replacement, in contrast to the with-replacement case, as used in the prophet model.

Finally, we complement our upper bound with a lower bound: if $p = o(1/\vol(I))$, then every algorithm (even randomized) has competitive ratio at least $4/3$.



\paragraph{Random-Order and IID Model.}

We next extend our framework to the random-order model.

\begin{theorem}
\label{thm:roaupper}
Let $\sigma$ be a uniformly random permutation of $[n]$, and let $I_\sigma$ denote the permuted instance according to $\sigma$. There exists a polynomial-time, deterministic online algorithm $\mathcal{A}$ such that
$\mathbb{E}_{\sigma}[\mathcal{A}(I_\sigma)] \le \OPT(I) + o(\OPT(I))$.
\end{theorem}

Two main challenges arise in this setting. First, our framework requires estimating a parameter $\delta$ that depends on $\vol(I)$. Standard approaches, such as the doubling trick (used, e.g., in the IID model by \cite{DBLP:conf/icalp/AyyadevaraD0S22}), incur an additional $(1+\varepsilon)$ multiplicative loss. Since we aim for a $(1+o(1))$ guarantee, even such a loss is unacceptable.
Second, the algorithm must identify and pack a carefully chosen subset $S'$ of items in an online manner. 
We overcome both challenges via a new estimation procedure that avoids such multiplicative loss and integrates seamlessly with our \textsc{Learn-and-Execute} framework. This approach may be of independent interest for other online problems requiring such a fine-grained competitive ratio guarantees.
See \Cref{sec:roa} for details.  

Since the random-order model generalizes the IID model~\cite{albers_et_al_MFCS}, our result immediately implies an asymptotically optimal guarantee for the IID model as well. 
There exists a lower bound of $\opt+\Omega(\sqrt{n \log n})$  for IID uniform distributions \cite{shor1986average}. Hence, this lower bound extends to random-order model. 

Notably, such equivalence of random-order and IID model does not hold in general: for example, the Steiner tree problem admits a constant-factor approximation in the IID model but has an $\Omega(\log n)$ lower bound in the random-order model~\cite{Gupta020}. 



\paragraph{Related Works.}
For more related works, we refer the reader to the surveys on bin packing \cite{galambos2025updated, ChristensenKPT17},  random-order model \cite{ferguson1989solved, Gupta020}, prophet model \cite{hill1992survey, DBLP:journals/sigecom/CorreaFHOV18}, probabilistic analysis \cite{coffman1993probabilistic, hofri1987bin}, and algorithms with predictions or advice \cite{mitzenmacher2022algorithms, boyar2017online}.  

For a discussion of rounding techniques in bin packing (e.g., why we use linear grouping instead of more sophisticated methods such as geometric grouping~\cite{KarmarkarK82} or discrepancy rounding~\cite{DBLP:conf/soda/HobergR17}), as well as extensions of our techniques to other rounding-based problems (e.g., bin covering) and models (e.g., algorithms with predictions), we refer the reader to the conclusion (\Cref{sec:conc}).

\section{\textsc{Learn-and-Execute} Framework}
\label{sec:lande}


The \textsc{Learn-and-Execute} framework has three parameters: a threshold $\delta$ for item classification, the number of groups $k$ needed for linear grouping, and a set $S'$ used as a proxy for the input.

\textbf{Linear Grouping \cite{VegaL81}.}
Given a set of sorted (in \emph{non-decreasing} order of size) items $J$, partition them into $k$ groups $G_1, G_2, \dots,  G_k$, each having $|J|/k$ items such that $\max(G_{i}) \le \min(G_{i+1})$ for $i\in [k-1]$. Define $\max(G_k)=1$.
Let $\hat J$ denote the rounded-up instance from $J$, where the size of each item $x_i' \in G_i$ is rounded-up to $\max(G_i)$. 
A key property is that in any packing of $J$, for every $i \in [k-1]$, (rounded-up) items in $G_i$ can be feasibly packed into the slots occupied by items in $G_{i+1}$, due to the same  cardinality.
The last group $G_k$ contains $|J|/k$ items, which we pack separately, incurring an additive cost of at most $|J|/k$ bins. This yields $\Opt(J)\le \Opt(\hat J)\le \Opt(J)+\frac{|J|}{k}$. \footnote{As we are in the asymptotic setting, for simplicity, we ignore ceiling and floor functions. E.g., we assume $|J|/k$ is an integer. This assumption can be removed by adding another $O(k)$ number of bins.}
If every item has size $>\delta$, then 
by choosing $k= 1/\delta^2$, we obtain
$\Opt(\hat J)\le (1+\delta)\Opt(J)$.

\subsection{Two Phases of the \textsc{Learn-and-Execute} Framework}

\begin{figure}
    \centering
    \includesvg[width=0.9\linewidth]{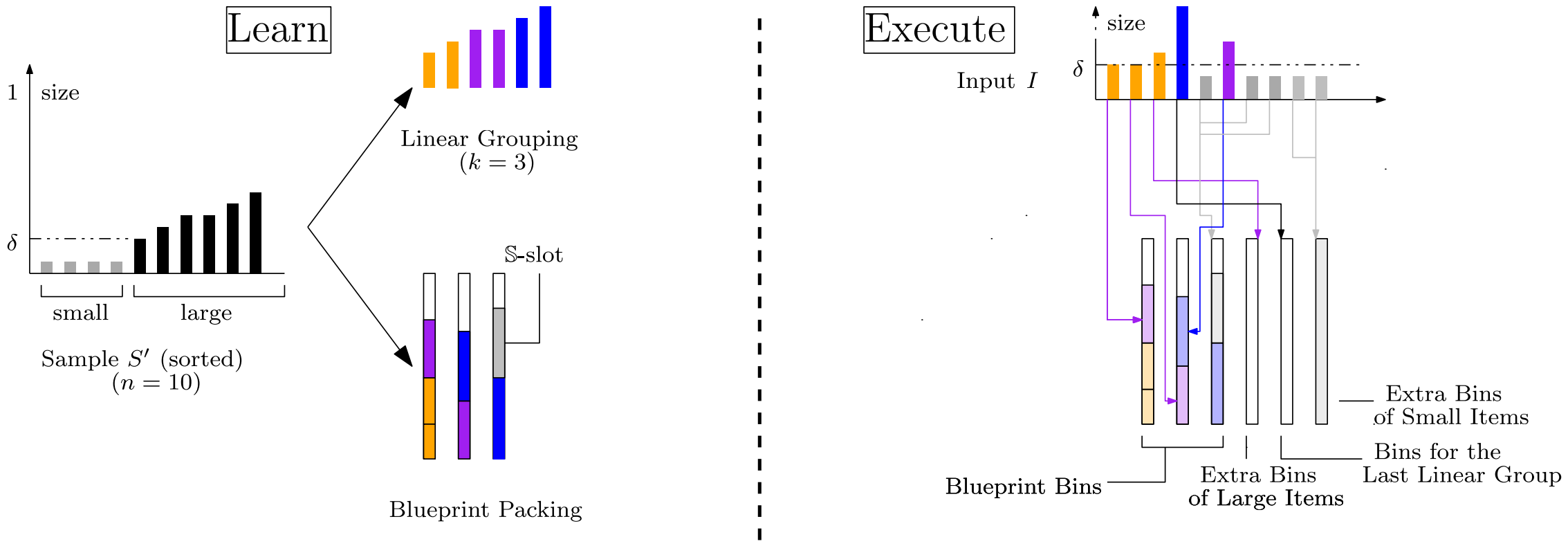}
    \caption{The \textsc{Learn-and-Execute} framework}
    \label{fig:blueprint}
\end{figure}

For pseudocode, see \cref{alg:prophet-bp} in Appendix \ref{sec:lne}. An illustrative example is given in \cref{fig:blueprint}.

\paragraph{{\sc Learn phase}:}
We construct a coarse structural representation of the instance via classification into large and small items, followed by linear grouping, and construction of a blueprint packing.

\textbf{Classification and grouping of items.}
We begin with a proxy set $S'$ derived from a sample set $S$ (in some settings $S'=S$, while in others $S'$ consists of multiple copies of $S$). 
We choose a threshold $\delta$ (which is typically subconstant, e.g., $\vol(S')^{-1/10}$), and classify items as \emph{small} if their size is at most $\delta$, and \emph{large} otherwise. Let $S_L'$ denote the set of large items in $S'$.

We then apply linear grouping~\cite{VegaL81} to the large items in $S'$. 
Sorting items by nondecreasing order of size, we partition them into groups $G_1, \dots, G_k$, each containing at most $|S_L'|/k$ items, such that
$\max(G_{i}) < \min(G_{i+1})$, for all $i \in [k-1]$.
\footnote{For simplicity, assume that for every $j \in [k-1]$, $\max(G_j)$ is strictly less than $\max (G_{j+1})$ 
 so that any given item can be unambiguously assigned to one of the $k$ groups.
This assumption can be removed; see \cref{subsec: alg for same size groups}.}

\textbf{Blueprint packing:}
We compute a near-optimal packing of $S'$ using the algorithm of Karmarkar and Karp~\cite{KarmarkarK82}, which uses $\OPT(S') + O(\log^2 \OPT(S'))$ bins. 
We refer to this as the \emph{blueprint packing}. For convenience, we assume that small items are packed together within bins.

\paragraph{{\sc Execute phase}:}
We pack the online input items using the blueprint packing as a template.

\textbf{Packing small items.}
From each bin in the blueprint, we remove the small items and treat the resulting free space as an \emph{$\mathbb S$-slot}.
We discard \emph{$\mathbb S$}-slots of size at most $2\delta$. (This ensures a volume guarantee in all packed bins.) 
Arriving small items are packed into $\mathbb S$-slots using Next-Fit \cite{johnson-thesis}. If all slots are exhausted, we open a new bin and treat it as an $\mathbb S$-slot.

\textbf{Packing large items.}
We assign each large item to a group based on its size: an item belongs to group $j$ if its size lies in $(\max(G_{j-1}), \max(G_j)]$.
When a large item $X_i$ appears, if it belongs to group $j \in [k-1]$, then we attempt to place it in the slot corresponding to an item in $G_{j+1}$ in the blueprint packing. If such a slot is available, we pack $X_i$ there; otherwise, we open a new bin. Items that belong to the last group are always placed in new bins.
The intuition is that, with high probability, the number of items in each group closely matches that in the proxy instance $S'$, allowing most items to be accommodated within the blueprint.

\section{Prophet Model} 
\label{sec:prophet}

In this section, we first describe our algorithm and then present the hardness results.

\subsection{Algorithm}
We are given a sample $S = \{x_1, \dots, x_n\}$ before the arrival of the online input sequence $I = (X_1, X_2, \dots, X_n)$, where for each $i$, both $x_i$ and $X_i$ are drawn independently from the distribution $\mathcal{X}_i$. We set $S' := S$.
We set the parameters
$\delta = \vol(S)^{-1/10}$, $k = 1/\delta^2$.
Finally, to process the input, we invoke the subroutine \textsc{Learn-and-Execute}$(S', \delta, k)$.





\paragraph{Analysis.}We now give a proof sketch that the algorithm achieves the guarantee of \Cref{thm:prophet-upper}.

Let $s_L$  denote the number of large items in the sample $S$, and let $n_L$ denote the corresponding number in the input $I$. 
Let $I_S$ (resp. $I_L$) denote the set of input items that are small (resp. large), and let $S_S$ (resp. $S_L$) denote the set of small (resp. large) items in the sample.
Using standard concentration inequalities (e.g., Bernstein’s inequality), we have with high probability that $n_L$, $\vol(I_S)$, and $\vol(I)$ are tightly concentrated around their expectations, and $\vol(I_S) \approx \vol(S_S)$.

Now we analyze the number of bins due to blueprint packing and the additional bins.
By construction, the blueprint packing uses at most
$\OPT(S) + O(\log^2 \OPT(S))$ 
bins~\cite{KarmarkarK82}.

Next, we show that the number of additional bins opened for small items is negligible. Specifically, w.h.p.~it is at most $O(\delta \OPT(I)) + \tilde{O}(\OPT(I)^{2/3})$.
This follows from the fact that discarded $\mathbb S$-slots have small total volume, and each of the  remaining slots incurs at most $\delta$ additive waste.

Now we bound the number of extra bins opened by large items. If $\mathbb{E}[|I_L|] \le \delta \mathbb{E}[\vol(I)]$, then large items are sparse and can be packed efficiently.
The more intricate case is when $\expec{\abs{I_L}} > \delta \expec{\vol(I)}$.
On a high level, we would like to show the following guarantee:
``If $n_j$ denotes the number of input items with sizes in $(\max(G_j),\max(G_{j+1})]$, then $n_j$ is close to $s_L/k$ (the cardinality of $G_{j+1}$).''
The intricacy in doing so is that $\max(G_{j}), \max(G_{j+1}), n_j$ are all random variables.

To get around this issue, we extend the classical linear grouping technique to operate on distributions.
We introduce a \emph{mixture distribution} $\mathcal M$, defined as $f_{\mathcal M}(x) = \frac{1}{n} \sum_{i=1}^n f_{\mathcal X_i}(x)$, where $f_{\mathcal X_i}$ denotes the density function of distribution $\mathcal X_i$.
\footnote{
For notational simplicity, we assumed that the mixture distribution $\mathcal M$
admits a density function. The analysis can be extended to arbitrary mixture
distributions that may contain point masses. See \Cref{sec:atomic-mixtures} for details. }
 This allows us to approximate the distribution of large items using a small number of groups while preserving the expected packing structure. Let $F_{\mathcal M}$ be the cumulative distribution function of the distribution $\mathcal M$.
We mark $k+1$ points $y_0,y_1,\dots,y_k$ in the interval $[\delta,1]$ as follows:
We set $y_0=\delta$. For every $j\in[k]$, we set $y_j$ such that 
$F_{\mathcal M}(y_j)-F_{\mathcal M}(y_{j-1}) =\frac{F_{\mathcal M}(1)-F_{\mathcal M}(\delta)}{k}$. 
Intuitively, this \emph{distributional linear grouping} partitions $[\delta,1]$ into $k$ intervals using quantiles of $F_{\mathcal M}$ such that each interval contains equal probability mass.
It can also be easily seen that  $\expec{n_L}=\expec{s_L}=(F_{\mathcal M}(1)-F_{\mathcal M}(\delta))n$.

Next, we show that the random interval $(\max(G_j),\max(G_{j+1})]$ can be closely approximated by the deterministic interval $[y_j,y_{j+1}]$.
Specifically, for every $y_j$, we define two close-by points $y_j^{(\ell)}$ and $y_j^{(u)}$ such that $y_j^{(\ell)} < y_j < y_j^{(u)}$.
Then we show that $\max(G_j) \in (y_j^{(\ell)}, y_j^{(u)}]$ with high probability.
In this way instead of dealing with a random interval $(\max(G_j),\max(G_{j+1})]$, we can work with the proxy, deterministic interval $(y_j,y_{j+1}]$.
Finally, we show that $n_j$ is close to $s_L/k$ since $\expec{n_j}\approx (F_{\mathcal M}(y_{j+1})-F_{\mathcal M}(y_{j}))n = \expec{s_L/k}$.
So the blueprint packing remains valid for most items as there are sufficient slots ($\approx s_L/k$) for each group (with $n_j$ items).

The previous guarantees work in the high probability regime. To handle the low probability regime, first we show that the number of bins used by our algorithm is at most $\frac{1}{\delta}\opt(I)+1$. However, as $\delta$ and $\opt(I)$ both are random variables, the analysis requires intricate applications of conditional expectations based on several thresholds. 

Putting everything together, the total number of bins used is
$\expec{\OPT(I)} + o(\expec{\OPT(I)})$. See Appendix~\ref{sec: Prophet Bin Packing} for a detailed proof. 

\paragraph{Remark.}
In the prophet model, a key aspect is the arrival order of items, which may be adversarial, random, or even chosen adaptively (free-order models).
A notable feature of our algorithm is that it is \emph{order-robust}: the input sequence $I$ may arrive in an arbitrary (adversarial) order, independent of the order of the samples in $S$. In particular, our algorithm does not rely on any alignment between the sample and the realized arrival sequence.

 
\subsection{Hardness}
\label{main body hardness}
We show that moment information alone is insufficient for achieving asymptotically optimal guarantees. Even if the algorithm is given a superconstant number of moments  (e.g., $\expec{\opt(I)}^\varepsilon$) from each distribution, it cannot achieve a packing into  $\expec{\OPT(I)} + o(\expec{\OPT(I)}^{1-\varepsilon})$ bins. 

\textbf{Warm-up: mean-only hardness.}
We first illustrate the main idea in the case where only the expectation of each distribution is known.
Let $n$ be even. Consider the following distributions (for $i \in [n/2]$):
 $X_i = 1/2 - \varepsilon$ deterministically, 
 $Y_i = 1/2 + \varepsilon$ deterministically,
 $Z_i = 1/2$ with probability $2\varepsilon$, and  $\frac{1}{2(1-2\varepsilon)}$ with probability $1 - 2\varepsilon$.
Note that $\mathbb{E}[Y_i] = \mathbb{E}[Z_i] = 1/2 + \varepsilon$, so these distributions are indistinguishable given only the mean (though in this case, they can be differentiated based on their variance and other higher moments).

\textbf{Adversarial strategy.}
The adversary proceeds in two phases. In the first phase, it reveals $n/2$ items of size $1/2 - \varepsilon$ (corresponding to $X_1, X_2, \dots, X_{n/2}$). Let $U$ denote the number of bins containing exactly one item.
In the second phase, the adversary adapts as follows: 
If $U \le 3n/10$, it reveals items drawn from $Y_1, \dots, Y_{n/2}$.
Otherwise, it reveals items drawn from $Z_1, \dots, Z_{n/2}$.

\textbf{Analysis.}
In the first case, $\OPT = n/2$, while the algorithm requires at least $3n/4-3n/20=6n/10 = \frac{6}{5}\OPT$ bins.
In the second case, with high probability the instance contains $\varepsilon n \pm o(n)$ items of size $1/2$ and $(n/2 - \varepsilon n) \pm o(n)$ items of size $\frac{1}{2(1-2\varepsilon)}$. Here, $\OPT \approx 3n/4$, while the algorithm uses at least $\approx 3n/4 + 3n/20 = 18n/20= \frac{6}{5}\OPT$ bins.
Thus, any algorithm based only on expectations incurs an expected competitive ratio of at least $6/5$.



\paragraph{Extension to Multiple Moments.}
This extension relies on two carefully designed moment-matching distributions $D_A$ and $D_B$, which are constructed as follows: 
Both distributions are symmetric around $\mu=\frac12+\epsilon$ and have finite supports.
We assign probabilities to ensure that they differ in a crucial structural way:
$D_A$ places noticeable mass $\alpha_K>1/K$ at $\mu$, and  $D_B$ places no mass at that point.
Finally, we also ensure that their first $K$ moments match by solving a linear system induced by a Vandermonde matrix.

We now briefly describe the construction.
Assume for simplicity that $K$ is of the form $2m$, with $m$ odd.
To construct $D_A,D_B$, we first compute two distributions $P,Q$ symmetric around $0$ and then shift them by $\mu$ to obtain $D_A,D_B$.
We choose the respective supports of $P,Q$ to be $\mathcal S_P = \{0,\pm \lambda, \pm 2\lambda,\dots,\pm (m+1)\lambda\}$
and $\mathcal S_Q = \{\pm \lambda,\dots,\pm m\lambda\}$, where $\lambda$ is a small, positive parameter.
Let $p_i = \prob[X\sim P]{X = i\lambda}$ for $i\in[m+1]$ and $q_j = \prob[X\sim Q]{X = j\lambda}$ for $j\in[m]$.
We choose every $q_j$ to be just $1/(2m)$.
Now, we need to find $p_i$-s such that the first $K$ moments of $P,Q$ are equal and $p_0 = \alpha_K$.
This task can be set as a linear system $Vp = b$, where $p$ is the vector of $p_i$-s, $V$ is an invertible Vandermonde matrix, and $b$ is a vector corresponding to the moments of $Q$.
By solving this system, we obtain $p_i = \frac 1K - \frac{\alpha_K}{2}c_i$ for all $i\in[m]$, and $p_{m+1} = -\frac{\alpha_K}{2}c_{m+1}$.
Here, each $c_i\:(i\in[m])$ is the constant term of an appropriate Lagrangian basis polynomial.
It turns out that we can choose $\alpha_K = \Omega(\frac 1K)$ so that all $p_i$-s are valid probabilities.


The remaining proof follows the same template as the expectation case. 
If the algorithm uses only a few bins in Phase 1, the adversary uses $D_A$. The algorithm then lacks enough {\em singleton} bins to absorb the specific items from $D_A$, forcing it to open many new bins.
If the algorithm uses many bins in Phase 1, the adversary uses $D_B$. In this case, the optimal packing is much more efficient than the algorithm’s spread-out packing.
Considering both cases, one can show that the asymptotic competitive ratio is at least
    $\frac{10}{10 - \alpha_K}$.
For missing details, see Appendix~\ref{sec: Prophet Lower Bounds}. 

\section{AOS Model} 
\label{sec:aos}
First, we describe our algorithm for the AOS model when $p = \Omega(\vol(I)^{-1/20})$:

\textbf{Algorithm.} Let $S$ denote the given (offline) random sample of $pn$ items.
We construct a surrogate instance $S'$ by taking $1/p$ copies of $S$. We set the parameters
$\delta = \left({p}/{\vol(S)}\right)^{1/10}$, and $k = 1/\delta^2$,
and invoke the subroutine \textsc{Learn-and-Execute}$(S', \delta, k)$ to pack the entire input $I$.
\footnote{Note that in expectation, $\vol(S)/p = \vol(I)$. Hence, we can show w.h.p. that $\delta<1$.}

%

One technical challenge in the analysis, compared to the prophet setting, is to show that $\opt(S') \approx \opt(I)$. 
The blueprint, for instance, uses roughly $\opt(S')$ number of bins, and we need to upper bound this in terms of $\opt(I)$. 
This challenge does not arise in the prophet setting as, there, $S'$ and $I$ are sampled from the same set of distributions and thus, we can use symmetry.
In the AOS model, while it is straightforward to show that $\vol(S') \approx \vol(I)$, establishing that $\OPT(S') \approx \OPT(I)$ is substantially more challenging,
since $\OPT(\cdot)$ is highly non-linear. In particular, two instances with nearly identical total volume may differ by a constant factor in their optimal number of bins. Kenyon~\cite{DBLP:conf/soda/Kenyon96} claimed a related scaling lemma for constant $p$, using stochastic upright matching and the Modified Best-Fit algorithm. However, it is not clear (due to omitted proofs) how to extend it to the regime where $p$ is subconstant.
One of our key technical contributions here is to overcome this barrier by leveraging linear grouping. We show that
$\OPT(S') \le (1 + O(\delta)) \OPT(I)+o(\opt(I))$, thereby establishing that the surrogate instance approximately preserves the optimal value.

Finally, we complement this with a lower bound: when $p \in o(1/\vol(I))$, the problem is as hard as classical online bin packing, and no algorithm (even randomized) can achieve a competitive ratio strictly smaller than $4/3$.
For missing details (including the proof of \Cref{thm:aosupper}), see Appendices~\ref{appsec:aos},  \ref{appsec:aos lower bound}.

\textbf{Remark.}
In our algorithm, $I$ can come in any adversarial order (may not follow the corresponding arrival orders of $S$). Thus, the result directly holds for the ROS model as well. 


\section{Random-Order and IID Model}
\label{sec:roa}
We now extend our framework to the random-order model. 
It is well-known \cite{albers_et_al_MFCS} that any $\alpha$-competitive algorithm for the random-order model yields an $\alpha$-competitive algorithm for the IID model. Thus, we obtain an expected competitive ratio of 1 for the IID model as well.

\textbf{Warm-up: known $n$ and $\vol(I)$.}
If both $n$ and $\vol(I)$ are known, a simple $1$-competitive algorithm follows. 
Let $p = \vol(I)^{-1/20}$.
We first pack the first $pn$ items using Next-Fit, and then treat them as a sample for the AOS algorithm in \cref{sec:aos} applied to the remaining items. 

The first phase uses at most $O(\OPT(I)^{19/20})$ bins, while the second phase uses $\OPT(I) + o(\OPT(I))$ bins by \Cref{thm:aosupper}, yielding an overall $1$-competitive algorithm.

\textbf{Only $n$ is known.}
We now remove the assumption that $\vol(I)$ is known. 
Note that if we can somehow detect when we see $p = 1/\vol(I)^{1/20}$ fraction of items, then we are done, as we can use the algorithm for
the AOS model for the rest of the input. Although we cannot precisely detect this event, we can do so approximately as follows.

Let $I_\sigma$ denote the input under a uniformly random permutation, and let $I_\sigma(t)$ denote the prefix of length $t$. At each time $t$, we check whether
$\frac{t}{n} \approx \frac{1}{\vol(I_\sigma(t))^{1/19}}$.

Since $t/n$ is increasing and $1/\vol(I_\sigma(t))$ is decreasing in $t$, the condition is satisfied at a unique time $\hat t$. We pack items using Next-Fit till time $\hat t$ when LHS exceeds RHS; and then use the arrived items as sample and then use the algorithm for the AOS model.

Now, observe that for $t^*=pn$, the above check holds true (in expectation) because
$
    {t^*}/{n} = {\vol(I)^{-1/20}} = \left({\vol(I)^{-19/20}}\right)^{1/19} = {\expec{\vol(I_\sigma(t^*))}^{-1/19}},
$
where the last equality follows because $\expec{\vol(I_\sigma(t^*))} = \frac{t^*}{n}\vol(I) = \vol(I)^{19/20}$.
Using  concentration inequalities, and crucially using the fact that the check holds true only for $\hat t$, we can show that $t^*$ and $\hat t$ are very close to each other.
This way, we can solve the random order model when $n$ is known.

\textbf{Both $n$ and  $\vol(I)$ are unknown.}
Though knowledge of $n$ is critical for the secretary problem \cite{ferguson1989solved}, for bin packing we can remove this assumption, by employing a refined doubling scheme.

In the standard doubling trick, one starts with an initial guess (e.g., $n=1$) and doubles it whenever the number of observed items exceeds the current guess. The items processed between two consecutive guesses form an \emph{epoch}, and the algorithm is restarted in each epoch. However, if the input terminates far before the end of the final epoch, the analysis incurs a non-negligible loss.

Prior work in IID model \cite{DBLP:conf/icalp/AyyadevaraD0S22} avoids this by increasing the guess multiplicatively by $(1+\varepsilon)$ instead of $2$, ensuring that the final epoch contains at most an $\varepsilon$-fraction of the input. However, this introduces an additive $O(\varepsilon)$ loss in the competitive ratio, which is unacceptable in our setting.

To overcome this, we use an adaptive update rule.
Let $n_i$ denote the number of items that have arrived till the end of the $i\Th$ epoch, and let $V_i$ denote their total volume.
Our next guess of $n$ is going to be $n_{i+1}\coloneqq n_i(1+\mu_{i+1})$ where $\mu_{i+1} = V_i^{-1/5}$.
Each epoch runs the algorithm for the known-$n$ case independently.
This adaptive update ensures that the final epoch contains only an $o(1)$ fraction of the input, avoiding the loss incurred by the standard doubling approaches.

However, such adaptive updates imply that the lengths and positions of the epochs are no longer deterministic. This makes the analysis a lot trickier. We get around this by working with deterministic `proxy epochs' that closely approximate the original epochs. See Appendix~\ref{sec: app roa} for full details and Algorithm \ref{alg: RoA full pseudocode} for the pseudocode.
\section{Conclusion}
\label{sec:conc}

\paragraph{A Discussion on Grouping Techniques for Bin Packing.}
\label{sec:round}
Rounding (or grouping) is a central technique in bin packing, where item sizes are rounded up to a smaller number of types. While this increases the value of the optimal solution, it significantly reduces the number of configurations, making the problem more tractable. Many classical algorithms (e.g., First-Fit, Best-Fit) implicitly rely on such rounding, often analyzed via weight functions~\cite{coffman2013bin}.
\vspace{-1mm}

Broadly, rounding schemes fall into two categories~\cite{BansalK14}: 
(i) \emph{input-agnostic}, where rounding thresholds are fixed in advance (e.g., harmonic rounding~\cite{lee-lee}), and 
(ii) \emph{input-sensitive}, where thresholds depend on the input (e.g., linear grouping~\cite{VegaL81}, geometric grouping~\cite{KarmarkarK82}). 
Input-agnostic rounding is inherently limited: even rounding $n$ items to $o(n)$ distinct sizes cannot yield a $(1+\varepsilon)$-approximation, and in fact incurs a barrier of $3/2$-approximation. Thus, achieving asymptotically optimal guarantees requires input-sensitive rounding. However, in the online setting, the input is not known in advance, making it challenging to apply such techniques directly.

Our approach overcomes this by performing input-sensitive rounding based on statistical information learned from a small prefix or sample.
A key issue is selecting the number of groups $k$.
Note that each group can have $n/k$ items and recall that the items in the last group are packed separately in additional  bins.
Hence, if $k$ is too small (e.g., $O(1/\varepsilon)$ as in~\cite{VegaL81} or $poly\log(\opt)$ as in \cite{johnson1982npcolumn4}), the number of such extra bins will be too large to finally achieve bounds of the form $\OPT + O(\OPT^{1-\varepsilon})$.
On the other hand, if $k$ is too large, stochastic fluctuations dominate. In our setting, the size of each group concentrates around $n/k \pm \tilde{O}(\sqrt{n})$. When $k$ grows too quickly (e.g., $k = \OPT^{0.9}$), these fluctuations become comparable to the group sizes, making it impossible to maintain accurate estimates across groups. 
This reveals a fundamental trade-off: {\em $k$ must be large enough to control rounding error, yet small enough to ensure statistical stability.}

There are other sophisticated rounding schemes, such as geometric grouping~\cite{KarmarkarK82} or discrepancy-based rounding~\cite{DBLP:conf/soda/HobergR17}. However, these methods rely on iterative refinement across $O(\log \OPT)$ stages, where early stages involve a large number of groups (e.g., $\Theta(\vol(I))$). Such intermediate representations are too fine-grained to be reliably estimated from samples, and therefore do not integrate well with our framework. Furthermore, already there exists a hardness of $\opt+\Omega(\sqrt{n \log n})$ for any online algorithms even for the IID uniform distribution.

\paragraph{Extension to Other Models and Problems.}
We believe that our framework is versatile and can be adapted to other models (e.g., bin packing with predictions).
Angelopoulos, Kamali, and Shadkami~\cite{AngelopoulosKS23} study bin packing under predictions, and model predictions as estimates of the frequency of item sizes, and design algorithms that achieve a smooth trade-off between consistency (performance under accurate predictions) and robustness (performance under adversarial prediction errors).
Our framework can be extended to a related prediction model: Each input item $i$ comes from some unknown distribution $X_i$ (as in the prophet model), and for item $i$, as a prediction, we are given another item $i'$ (say, from historical data). In the consistent setting, where, for all $i$ in input, $i$ and $i'$ are drawn from $X_i$, our {\sc Learn-and-Execute}  framework achieves a similar guarantee as in \cite{AngelopoulosKS23} for a small constant $\delta$. In the misspecified setting, we still achieve constant competitiveness by showing that almost all bins have load at least  $\delta$, thus ensuring robustness.

As {\em rounding} is a fundamental technique in approximation algorithms (e.g., see chapters 3 and 10 in \cite{williamson2011design}), we expect that our grouping techniques will have applications in other similar problems (such as bin covering, 2D bin packing, vector packing, etc. \cite{coffman2013bin, ChristensenKPT17}).

\section*{Acknowledgments}
We thank Andr\'{e}s Cristi for providing us with the manuscript of \cite{cristi-moments}.
We also thank Nikhil Ayyadevara for several helpful discussions about a previous version of the paper.

\textbf{Funding.}
We gratefully acknowledge the following funding sources for each of the authors.
\begin{itemize}
    \item[-] \emph{Kailash Gopal Darmasubramanian:} Walmart Center for Tech Excellence at IISc.
    \item[-] \emph{Samyak Jha:} Walmart Center for Tech Excellence at IISc.
    \item[-] \emph{Arindam Khan: }Google India Research Award, SERB Core Research Grant (CRG/2022/001176) on ``Optimization under Intractability and Uncertainty'', Ittiam Systems CSR grant, and the Walmart Center for Tech Excellence at IISc (CSR Grant WMGT-23-0001).
    \item[-] \emph{K.~V.~N.~Sreenivas:} Google PhD Fellowship Program, Microsoft Research India PhD Award.
\end{itemize}

\textbf{AI Usage.}
We used ChatGPT for several technical/presentation improvements to a previous version of the paper.
It also helped us with the proofs of \cref{lem:opt-close,lem:group-atoms}.
We have verified all the mathematics produced and take full accountability.

\bibliographystyle{alpha}
\bibliography{ref}

\appendix

\section{Preliminaries}

\subsection{Bernstein's Inequalities}
\begin{proposition}[Bernstein's Inequality \cite{bernstein-ref}]
\label{bernstein}
Let $Y_1,Y_2,\dots,Y_n$ be independent random variables such that each $Y_i\in[0,1]$.
Then, for any $\lambda>0$, the following inequality holds.
\begin{align*}
    \prob{\abs{\sum_{i=1}^nY_i-\sum_{i=1}^n\expec{Y_i}}\ge \lambda}\le 2\exp\left(-\frac{\lambda^2}{2\sum_{i=1}^n\expec{Y_i}+\frac 23\lambda}\right).
\end{align*}
\end{proposition}

\begin{proposition}[Bernstein's Inequality: Sampling without Replacement \cite{bernstein-without-replacement}]
    \label{bernstein without replacement}
    Consider $U := \{x_1,x_2,\dots,x_n\}$ where each $x_i\in [0,1]$.
    Let $X_1,X_2,\dots,X_{n'}$ be a set of $n'\le n$ numbers sampled from $U$ uniformly randomly, without replacement.
    Then, for any $\lambda > 0$,
    \begin{align*}
        \prob{\abs{\sum_{i=1}^{n'}X_i-\frac{n'}{n}\sum_{i=1}^{n}x_i} \ge \lambda} \le 2\exp\left(-\frac{\lambda^2}{2\frac{n'}{n}\sum_{i=1}^{n}x_i+\frac 23\lambda}\right).
    \end{align*}
\end{proposition}

\subsection{Next-Fit Algorithm}
Next-Fit \cite{johnson-thesis} is a simple, greedy, online algorithm for bin packing.
It always keeps exactly one bin open. When an item arrives, it packs the item in the open bin if it fits.
Otherwise, it closes this bin and opens a new bin and packs the item there.
\begin{lemma}
    For any an input $I$, let $\vol(I)$ be the total size of all items, $\mathrm{NF}(I)$ the number of bins used by the Next-Fit algorithm, 
    and $\opt(I)$ the number of bins in the optimal solution. Then the following holds:
    \begin{align*}
    \lceil \vol(I) \rceil \le \opt(I) \le \mathrm{NF}(I) \le \lceil 2\vol(I) \rceil.
\end{align*}
\end{lemma}
\begin{proof}
As each bin has capacity $1$, any packing (including the optimal packing) must use at least $\lceil \vol(I) \rceil$ bins. Hence, 
$\lceil \vol(I) \rceil \le \opt(I) \le \mathrm{NF}(I)$.

Now, we prove the upper bound. 
Let $k = \mathrm{NF}(I)$, and let $B_1,\dots,B_k$ be the bins opened in that order. For every $i \in [k-1]$, the algorithm opens $B_{i+1}$ only when the next item does not fit in $B_i$. Hence, the total load in $B_i \cup B_{i+1}$ exceeds $1$.
Pairing consecutive bins, we obtain that, for any $j\in [\lfloor k/2 \rfloor]$, each pair $(B_{2j-1}, B_{2j})$ has total load greater than $1$. Therefore,
$\vol(I) > \left\lfloor \frac{k}{2} \right\rfloor$,
which implies $k < 2\vol(I)+1$. Since $k$ is an integer, we conclude $\text{NF}(I) \le \lceil 2\vol(I) \rceil$.
\end{proof}



\subsection{Linear Grouping}
\begin{lemma}\cite{VegaL81}
   \label{lem:sandwich}
   Let $S$ be an instance of bin packing containing $m$ items. Let $k$ be the number of groups created after linear grouping.
   Further, let $\hat S$  denote the rounded up instance.
Then we have
    \begin{align*}
     \Opt(S)\le \Opt(\hat S)\le \Opt(S)+\frac{m}{k}.
    \end{align*}

Furthermore, if every item has size $>\delta$, then by choosing $k=1/\delta^2$, we obtain
       $\Opt(\hat S)\le (1+\delta)\Opt(S)$.

\end{lemma}

\section{\textsc{Learn-and-Execute Framework}}
\label{sec:lne}
\begin{figure}[H]
    \centering
    \includesvg[width=0.5\linewidth]{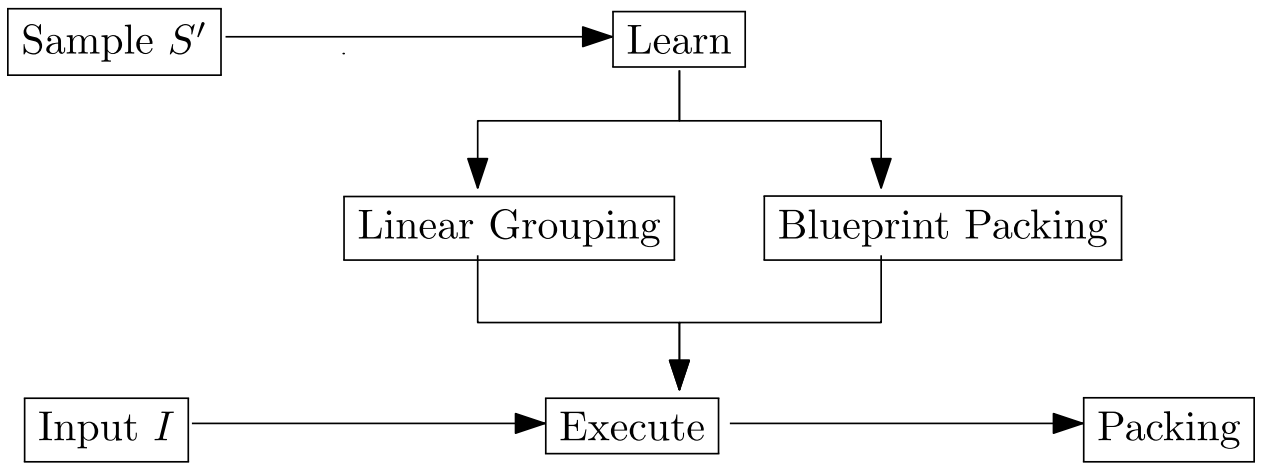}
    \caption{The \textsc{Learn-and-Execute} framework flowchart}
    \label{fig: flowchart}
\end{figure}

Now we describe \Cref{alg:prophet-bp}.
For simplicity, we assume that all items in sample as well as the input have distinct sizes.
A flowchart can be found in \cref{fig: flowchart}.
\begin{algorithm}[H]
\begin{spacing}{1.2}
    \caption{\textsc{Learn-and-Execute}($S'$, $\delta$, $k$)}
    \label{alg:prophet-bp}
    \begin{algorithmic}[1]
        \Statex \textcolor{gray}{\sc Learn phase}:
        \State Classify an item $x_i \in S'$: {\em small} if $\vol(x_i)\le \delta$ and {\em large} otherwise.
         \State Do Linear Grouping on large items in $S'$ into groups $G_1,\dots,G_k$. 
        \State Compute a blueprint packing of $S'$ in $\opt(S')+O(\log^2 \opt(S'))$ bins using \cite{KarmarkarK82}.

        \Statex \textcolor{gray}{\sc Execute phase:}
        \State Remove small items from each bin and designate the space as $\mathbb S$-slots.
        \State Exclude $\mathbb S$-slots with size at most $2\delta$.
        \For{each arriving item $X_i$}
            \If{$X_i$ is small}
                \State Try packing in $\mathbb S$-slots of size at least $2\delta$ using Next Fit.
                \If{$X_i$ cannot be packed}
                    \State Open a new bin and assign the entire bin as $\mathbb S$-slot.
                    \State Pack $X_i$ in the newly made $\mathbb S$-slot.
                \EndIf
            \ElsIf{$X_i$ has size $\in (\max(G_{j-1}), \max(G_j)]$ for some $j\in[k-1]$}\label{line: kfkdfjkd} \Comment{\texttt{large item}}
                \If{there exists item $b$ from $G_{j+1}$ in the blueprint packing}
                    \State pack $X_i$ in the place of $b$.
                \Else \Comment{\texttt{no place in blueprint packing}}
                    \State Pack $X_i$ in a new bin. \label{line:overflow-1}
                \EndIf
            \Else \Comment{\texttt{remaining unpacked items from the largest group}}
                \State Pack $X_i$ in a new bin. \label{line:overflow-2}
            \EndIf
        \EndFor
    \end{algorithmic}
\end{spacing}
\end{algorithm}


\section{Algorithm for Prophet Bin Packing}
\label{sec: Prophet Bin Packing}
Let us first recapitulate the algorithm. 

\subsection{Algorithm}
Given sample $S = \{x_1, \dots, x_n\}$ and input $I = (X_1, X_2, \dots, X_n)$, where for each $i$, both $x_i, X_i \sim \mathcal{X}_i$,  we set the parameters
$\delta = \vol(S)^{-1/10}$, $k = 1/\delta^2$.
Then, to process the input, we invoke the subroutine \textsc{Learn-and-Execute}$(S, \delta, k)$.

\paragraph{Parameters $\delta$ and $k$.}
The algorithm uses the samples to compute a \emph{Blueprint Packing}
which is in turn used to pack the arriving input items.
As mentioned above, we define two key parameters $\delta,k$ as follows.
\begin{align*}
    \delta = \frac{1}{\vol(S)^{1/10}}\quad\textrm{ and }\quad k = \frac{1}{\delta^2}.
\end{align*}
Note that $\vol(S)$ is a random variable.
For simplicity of exposition, since we are in the asymptotic setting and since $\vol(S)$ is concentrated around $\expec{\vol(S)}$, 
we will also work with the following definition of $\delta$: $\delta = \expec{\vol(I)}^{-1/10}$.

\subsection{Analysis}
Now we will prove \Cref{thm:prophet-upper}.
Recall that we categorize an item of size at most $\delta$ as \emph{small} and an item of size greater than $\delta$ as \emph{large}.
Note that the total number of bins used by our algorithm can be broken into three components:
\begin{enumerate}
    \item The number of bins used for the blueprint packing.
    \item The extra number of bins opened by small items.
    \item The extra number of bins opened by large items.
\end{enumerate}


By construction, if we were to use the algorithm by Karmarkar and Karp \cite{KarmarkarK82}, the number of bins used for the blueprint packing is at most
\begin{align}
    \opt(S)+O\left(\log^2\opt(S)\right).\label{eq:blueprint}
\end{align}

Next, we will analyze the number of extra bins.
 First, we prove a few concentration bounds in \Cref{subs:pro:conc}.
Then in \Cref{subs:pro:small} we show the extra bins due to small items are negligible.
The analysis for extra bins for large items is done in two cases: when they are insignificant (\Cref{sec:large-insignificant}) and when they are significant (\Cref{sec:large-significant}).
Finally, in \Cref{subs:pro:cr} we conclude by handling the low probability events.

\subsubsection{Some Concentration Bounds}
\label{subs:pro:conc}
Let us denote the set of large items in the input $I$ (resp. sample $S$) by $I_L$ (resp. $S_L$).
Define $n_L\coloneqq \abs{I_L}, s_L\coloneqq \abs{S_L}$.

We first show that the number of large items in the input (and sample) is concentrated around its mean.
\begin{lemma}
\label{lem:samplelarge-inputlarge-2}
    We have that
    \begin{align*}
        \prob{\abs{n_L-\expec{n_L}}\ge \expec{\opt(I)}^{23/40}} \le 2\exp\left(-\frac{3\delta}{8}\expec{\opt(I)}^{3/20}\right).
    \end{align*}
\end{lemma}
\begin{proof}
    Define an indicator random variable $Y_i$ to denote whether the item $X_i$ is large or not.
    Note that $n_L = \sum Y_i$.
    Applying Bernstein's inequality with $\lambda = \expec{\opt(I)}^{23/40}$, we obtain
    \begin{align*}
        \prob{\abs{\sum_{i=1}^nY_i-\sum_{i=1}^n\expec{Y_i}}\ge \lambda}\le 2\exp\left(-\frac{\lambda^2}{2\left(\sum_{i=1}^n\expec{Y_i}+\lambda/3\right)}\right).
    \end{align*}
    However, note that $\opt(I) \ge \delta\sum Y_i$ since a large item has size at least $\delta$.
    Hence, $\sum \expec{Y_i} \le \expec{\opt(I)}/\delta$.
    Therefore,
    \begin{align*}
        &\prob{\abs{n_L-\expec{n_L}}\ge \expec{\opt(I)}^{23/40}}\\
        \le\:& 2\exp\left(-\frac{\expec{\opt(I)}^{23/20}}{2\left(\frac{1}{\delta}\expec{\opt(I)}+\frac{\expec{\opt(I)}^{23/40}}{3}\right)}\right)\\
        \le\:& 2\exp\left(-\frac{3\delta}{8}\expec{\opt(I)}^{3/20}\right).
    \end{align*}
    This concludes the proof.
\end{proof}

Let $I_S$ denote the set of input items that are small and let $S_S$ denote the set of small items in the sample.
The next lemma shows that the volume of small items is concentrated around its expectation.
\begin{lemma}
    \label{lem:small-vol-conc}
    We have that
    \begin{align*}
        \prob{\abs{\vol(I_S)-\expec{\vol(I_S)}} \ge \expec{\opt(I)}^{23/40}} \le 2\exp\left(-\frac 38(\expec{\opt(I)})^{3/20}\right).
    \end{align*}
\end{lemma}
\begin{proof}
     Define the random variable $Y_i$ to be 
     \begin{align*}
    Y_i = 
    \begin{cases}
        X_i&\text{ if }X_i\le\delta,\\
        0&\text{ otherwise }
    \end{cases}
\end{align*}
     Hence $Y_i$ denotes the size of the $i^{\Th}$ item if it is small and zero otherwise.
    Note that ${\vol(I_S)} = \sum Y_i$.
    Applying Bernstein's inequality with $\lambda = \expec{\opt(I)}^{23/40}$, we obtain
    \begin{align*}
        \prob{\abs{\sum_{i=1}^nY_i-\sum_{i=1}^n\expec{Y_i}}\ge \lambda}\le 2\exp\left(-\frac{\lambda^2}{2\left(\sum_{i=1}^n\expec{Y_i}+\lambda/3\right)}\right).
    \end{align*}
    However, note that $\opt(I) \ge \sum Y_i$.
    Hence, $\sum \expec{Y_i} \le \expec{\opt(I)}$.
    Therefore,
    \begin{align*}
        &\prob{\abs{\vol(I_S)-\expec{\vol(I_S)}}\ge \expec{\opt(I)}^{23/40}}\\
        \le\:& 2\exp\left(-\frac{\expec{\opt(I)}^{23/20}}{2\left(\expec{\opt(I)}+\frac{\expec{\opt(I)}^{23/40}}{3}\right)}\right)\\
        \le\:& 2\exp\left(-\frac{3}{8}(\expec{\opt(I)})^{3/20}\right).
    \end{align*}
    This completes the proof.
\end{proof}
\begin{lemma}
    \label{cor:conc-vol}
    We have
    \begin{align*}
        \prob{\abs{\vol(I)-\expec{\vol(I)}} \ge \expec{\opt(I)}^{23/40}} \le 2\exp\left(-\frac 38(\expec{\opt(I)})^{3/20}\right).
    \end{align*}
\end{lemma}
\begin{proof}
    This proof is similar to \cref{lem:small-vol-conc} where we apply Bernstein's inequality just for $X_i$-s instead of $Y_i$-s.
\end{proof}

\subsubsection{Extra Bins Due to Small Items}
\label{subs:pro:small}
We now upper bound the number of extra bins opened by small items, and show that it is a negligible number. 
Intuitively, we show that only a small volume of $\mathbb S$-slots is discarded and all other slots are well-packed (at most $\delta$-waste per bin).

\begin{lemma}
    \label{lem:extra-bins-small}
    With probability at least
    $1-4\exp\left(-\frac 38(\expec{\opt(I)})^{3/20}\right)$,
    the number of extra bins opened by small items is at most
    \begin{align*}
        b_{\new} \le 7\delta\opt(S)+5 \expec{\opt(I)}^{23/40}.
    \end{align*}
\end{lemma}
\begin{proof}
If we do not use any extra bins for small items, then the lemma is trivial. So consider otherwise.
    Recall that we only utilize the $\mathbb S$-slots that are of volume at least $2\delta$ and discard the others.
    As a result, the effective volume of the $\mathbb S$-slots available for packing the small items is at least
    \begin{align}
        V&\coloneqq\vol(S_S) - 2\delta(\text{number of bins in blueprint})\nonumber\\
         &\ge\vol(S_S) - 2\delta\opt(S) - O\left(\delta \log^2\opt(S)\right)\label{eq:space-s-slots-prophet}.
    \end{align}
    Let $b_{\old}$ denote the number of these $\mathbb S$-slots in the blueprint packing.
    Let $b_{\new}$ denote the number of newly opened $\mathbb S$-slots.
    Each newly opened $\mathbb S$-slot has unit volume.
    The total volume of all the $\mathbb S$-slots is at least $V+b_{\new}$.
    On the other hand, in each of these $\mathbb S$-slots (with one possible exception), at most $\delta$ space will be wasted.
    Hence, we have 
    \begin{align}
        \vol(I_S) &\ge V+b_{\new}(1-\delta)-b_{\old}\delta-1\nonumber\\
                &\ge\vol(S_S) -2\delta \opt(S) -O\left(\delta \log^2\opt(S)\right) -b_{\old}\delta+b_{\new}(1-\delta)-1,\label{eq:s-slots-2-prophet}
    \end{align}
    where the last inequality follows from \cref{eq:space-s-slots-prophet}.
    By \cref{lem:small-vol-conc}, with probability at least
    $1-4\exp(-\frac 38(\expec{\opt(I)})^{3/20})$, we have
    \begin{align*}
        \vol(I_S) - \vol(S_S) \le 2\expec{\opt(I)}^{23/40}.
    \end{align*}
    On the other hand, $b_{\old}$ can be simply upper bounded by the size of the blueprint packing:
    \begin{align*}
        b_{\old} \le  \opt(S)+O(\log^2\opt(S)).
    \end{align*}
    Substituting these two bounds in \cref{eq:s-slots-2-prophet}, we obtain that
    \begin{align*}
        b_{\new} &\le 6\delta\opt(S)+5 \expec{\opt(I)}^{23/40}+O(\delta\log^2\opt(S)),\\
        &\leq 7\delta\opt(S)+5\expec{\opt(I)}^{23/40}
    \end{align*}
    with probability at least $1-4\exp(-\frac 38(\expec{\opt(I)})^{3/20})$. This completes the proof.
\end{proof}
Therefore, from \cref{eq:blueprint} and \cref{lem:extra-bins-small}, the number of bins for the blueprint, as well as for packing the extra small items, is at most
\begin{align}
    (1+7\delta)\opt(S)+ 5\expec{\opt(I)}^{23/40}+O(\log^2\opt(S)),\label{eq:blueprint+small}
\end{align}
with probability at least $1-4\exp\left(-\frac 38(\expec{\opt(I)})^{3/20}\right)$.

We are left with bounding the number of extra bins opened by large items.
We split this task into two parts: (1) when large items are an insignificant part of the input, and (2) when large items are significant.
The first task turns out to be easier.
\subsubsection{Extra Bins when Large Items are Insignificant}
\label{sec:large-insignificant}
We consider the case when the number of large items is only a small part of the input: 
when $\expec{n_L} \le \delta \expec{\vol(I)}$.
Then they can be greedily packed into $O(\delta \expec{\opt(I)})$ bins. 
\begin{lemma}
    Suppose $\expec{n_L} \le \delta \expec{\vol(I)}$.
    Then, with probability at least
    $1-8\exp(-\frac 38\delta(\expec{\opt(I)})^{3/20})$, the number of bins used to pack the input $I$ is at most
    \begin{align*}
        (1+24\delta)\opt(I)+15 \expec{\opt(I)}^{23/40}+O(\log^2\opt(I)).
    \end{align*}
\end{lemma}
\begin{proof}
    In this case, we simply bound the number of extra bins opened by large items by $n_L$, and we know
    \begin{align*}
        n_L&\le \expec{n_L}+\expec{\opt(I)}^{23/40}\tag{from \cref{lem:samplelarge-inputlarge-2}}\\
            &\le \delta \expec{\vol(I)}+\expec{\opt(I)}^{23/40}\\
            &\le \delta \vol(S)+2\expec{\opt(I)}^{23/40}\tag{from \cref{cor:conc-vol}}\\
            &\le \delta \opt(S)+2\expec{\opt(I)}^{23/40}.
    \end{align*}
    Combining this with \cref{eq:blueprint+small}, the total number of bins used by our algorithm in this case is at most
    \begin{align*}
        (1+8\delta)\opt(S)+7 \expec{\opt(I)}^{23/40}+O(\log^2\opt(S)).
    \end{align*}
    with probability at least
    $1-4\exp(-\frac 38\delta(\expec{\opt(I)})^{3/20})$.
    Due to symmetry, however, and since $\expec{\opt(I)} = \expec{\opt(S)}$, we have that
    \begin{align*}
        \opt(S) \le (1+8\delta)\opt(I)+7 \expec{\opt(I)}^{23/40}+O(\log^2\opt(I)).
    \end{align*}
    Hence, the total cost of our algorithm is at most
    \begin{align*}
        (1+24\delta)\opt(I)+15\expec{\opt(I)}^{23/40}+O(\log^2\opt(I)),
    \end{align*}
    with probability at least
    $1-8\exp\left(-\frac 38\delta(\expec{\opt(I)})^{3/20}\right)$.
    This completes the proof.
\end{proof}
\subsubsection{Extra Bins when Large Items are Significant}\label{sec:large-significant}
Now we consider the most intricate part of this section: when $\expec{n_L} \ge \delta \expec{\vol(I)}$.

\textbf{Linear Grouping on Distributions:}
A novel contribution of this work is that we extend the traditional notion of linear grouping on a set of items to a distribution.
Following a procedure similar to linear grouping,
we would like to convert an arbitrary distribution to another distribution of bounded support size, while staying close to the original distribution.

For the sake of simplicity, we assume that each of the input distributions $\mathcal X_1,\dots,\mathcal X_n$ admits a
density, i.e., the cumulative distribution function is continuous.
This assumption will be gotten rid of in Appendix~\ref{sec:atomic-mixtures}.
We define a mixture distribution $\mathcal M$, whose density function is defined as
\begin{align*}
    f_{\mathcal M}(x) = \frac{f_{\mathcal X_1}(x)+\dots+f_{\mathcal X_n}(x)}{n},
\end{align*}
where $f_{\mathcal X_i}$ denotes the density function of distribution $\mathcal X_i$.
In words, $\mathcal M$ is the average distribution of all the input distributions $\mathcal X_1,\dots,\mathcal X_n$.

\begin{figure}
    \centering
    \includesvg[width=0.7\linewidth]{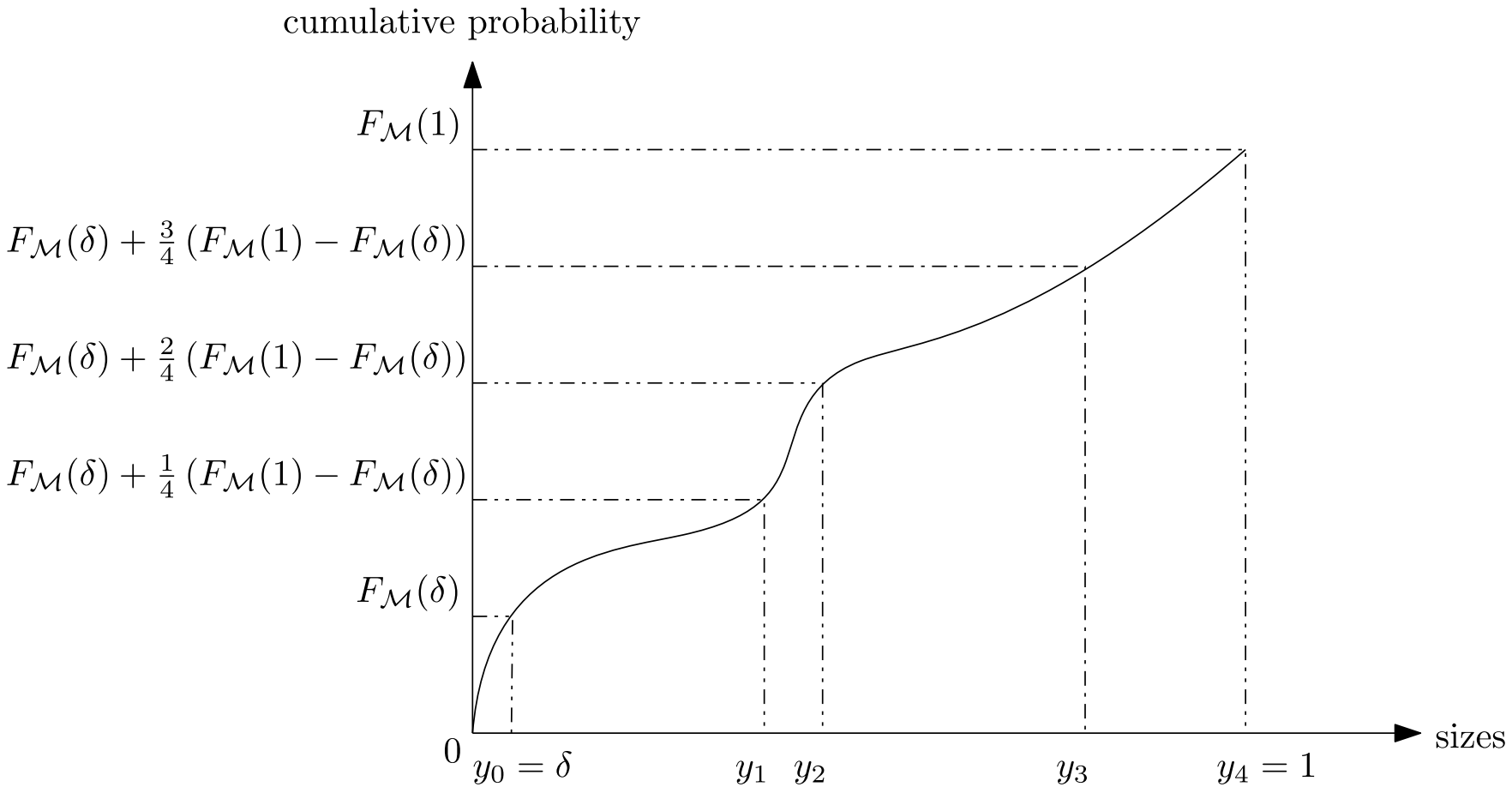}
    \caption{Mixture distribution $\mathcal M$ and generalized quantiles $y_0,y_1,\dots,y_k$ for $k=4$. Notice how the points marked on $y$-axis are equidistant.}
    \label{fig: mixture}
\end{figure}

Let $F_{\mathcal M}$ be the cumulative distribution function of the distribution $\mathcal M$.
We mark $k+1$ points $y_0,y_1,\dots,y_k$ in the interval $[\delta,1]$ as follows.
We set $y_0=\delta$. For every $j\in[k]$, we set $y_j$ such that 
\begin{align*}
    F_{\mathcal M}(y_j)-F_{\mathcal M}(y_{j-1}) =\frac{F_{\mathcal M}(1)-F_{\mathcal M}(\delta)}{k}.
\end{align*}
It can be easily seen that $y_k=1$ is a valid choice. 
See \cref{fig: mixture} as well.
    It can also be easily seen that $y_j$ satisfies
    \begin{align*}
        F_{\mathcal M}(y_j)-F_{\mathcal M}(\delta) =\left(F_{\mathcal M}(1)-F_{\mathcal M}(\delta)\right)\frac{j}{k}.
    \end{align*}
For each $y_j$, we also define two close-by points $y_j^{(\ell)}$ and $y_j^{(u)}$ such that $y_j^{(\ell)} < y_j < y_j^{(u)}$ and satisfy
\begin{align*}
    F_{\mathcal M}(y_j^{(\ell)}) - F_{\mathcal M}(\delta) = (F_{\mathcal M}(1)-F_{\mathcal M}(\delta))\left(\frac jk - 2\theta\right),\\
    F_{\mathcal M}(y_j^{(u)}) - F_{\mathcal M}(\delta) = (F_{\mathcal M}(1)-F_{\mathcal M}(\delta))\left(\frac jk + 2\theta\right),
\end{align*}
where we define $\theta$ as
\begin{align*}
    \theta = \frac{\sqrt k}{\expec{\opt(I)}^{17/40}}.
\end{align*}
We need to be careful while defining $y_0^{(\ell)}$ and $y_k^{(u)}$: we set $y_0^{(\ell)} = \delta$ and $y_k^{(u)} = 1$.
Note that since we assume $\mathcal M$ admits a density function, all $y_j,y_j^{(u)},y_j^{(\ell)}$-s are distinct, 
with the exceptions that $y_0^{(\ell)} = y_0$ and $y_k^{(u)} = y_k$.

We now mention a few points about our choice of $\theta$ and $y_j^{(\ell)},y_j^{(u)}$-s.
Recall that we chose $k$ to be $\expec{\vol(I)}^{1/5}$ which is much smaller than $\expec{\opt(I)}^{9/20}$.
Hence, $\theta$ is a very small quantity less than $1$.
Further, we can also infer that $y_j^{(u)} < y_{j+1}^{(\ell)}$ since $\frac jk+2\theta < \frac{j+1}{k}-2\theta$ for all $j$.
Consequently, we obtain that any two consecutive intervals $[y_j^{(\ell)},y_j^{(u)}]$ and $[y_{j+1}^{(\ell)},y_{j+1}^{(u)}]$ are disjoint.

We first show the following simple claim that proves concentration of $s_L$.
\begin{claim}
    \label{claim:prophet-small-intermediate}
    With probability at least $1-2\exp\left(-\frac{1}{6}k\delta\expec{\opt(I)}^{3/20}\right)$, we have
    \begin{align*}
        \expec{s_L}-\theta\expec{s_L} \le s_L \le \expec{s_L} + \theta\expec{s_L}.
    \end{align*}
\end{claim}
\begin{proof}
    Let $Z_i$ be the indicator random variable that takes value $1$ if $x_i$, the $i\Th$ item from the sample set is large.
    Note that $\sum_{i=1}^n Z_i = s_L$.
    Applying Bernstein's inequality,
    \begin{align*}
        \prob{\abs{\sum_{i=1}^nZ_i-\sum_{i=1}^n\expec{Z_i}}\ge \lambda}\le 2\exp\left(-\frac{\lambda^2}{2\left(\sum_{i=1}^n\expec{Z_i}+\lambda/3\right)}\right).
    \end{align*}
    Substituting $\lambda = \theta\expec{s_L}$ and $\sum_{i=1}^n\expec{Z_i} = \expec{s_L}$, we obtain
    \begin{align*}
        \prob{\abs{s_L-\expec{s_L}} \ge \theta\expec{s_L}} &\leq 2\exp\left(-\frac{\theta^2(\expec{s_L})^2}{2\left(\expec{s_L}+\theta\expec{s_L}/3\right)}\right)\\
        & \le 2\exp\left(-\frac 38 \theta^2\expec{s_L}\right)\\
        & = 2\exp\left(-\frac38\cdot\frac{k}{\expec{\opt(I)}^{17/20}}\times \expec{s_L}\right).
    \end{align*}
    Now, recall we are in the case when $\expec{s_L}\geq  \delta\expec{\vol(I)}$. Hence 
    \begin{align*}
        \prob{\abs{s_L-\expec{s_L}} \ge \theta\expec{s_L}} &\leq 2\exp\left(-\frac 38\frac{k}{\expec{\opt(I)}^{17/20}}\times \expec{s_L}\right)\\
        &\leq 2\exp\left(-\frac38\frac{k}{\expec{\opt(I)}^{17/20}}\times \delta\expec{\vol(I)}\right)\\
        &\leq 2\exp\left(-\frac 16\delta k\expec{\opt(I)}^{3/20}\right),
    \end{align*}
    where for the last inequality, we used that $\expec{\opt(I)}\le 2\expec{\vol(I)}+1\le \frac 94\expec{\vol(I)}$.
\end{proof}

After we have performed linear grouping on $S_L$, let us denote $s_j^{\max}$ to be the size of the largest item in the $j\Th$ group. The following lemma intuitively shows that the  size classes from linear grouping on $S_L$ is quite similar to the size classes due to distributional linear grouping.

\begin{claim}
    \label{claim:min-lg-sample}
    With probability at least $1-6\exp\left(-\frac{1}{6}k\delta\expec{\opt(I)}^{3/20}\right)$, we have
    \begin{align*}
        s_j^{\max} \in \left(y_j^{(\ell)},y_j^{(u)}\right].
    \end{align*}
\end{claim}
\begin{proof}
    Let $s_L$ denote the cardinality of $S_L$, i.e., the number of large items in the sample set.
    Suppose the items of $S_L$ are arranged in increasing order.
    Note that in this order, the $\frac jks_L$-th item has size $s_j^{\max}$.
    
    We first give the high level structure of the proof.
    We would like to show, \whp{}, that the $\frac{j}{k}s_L$-th item's size in $S_L$ lies in the interval $(y_j^{(\ell)},y_j^{(u)}]$.
    In turn, it suffices to show that, \whp{}, the number of items from $S_L$ with size below $y_j^{(\ell)}$ is at most $\frac jks_L$
    and the number with size below $y_j^{(u)}$ is at least $\frac jks_L$.
    This would complete the proof. Some care needs to be taken since $s_L$ is a random variable; to do so, we use the fact that $s_L$ is concentrated around $\expec{s_L}$.
    
    Let $Z_i^{(\ell)}$ be the indicator random variable that takes value $1$ if $x_i$, the $i\Th$ item from the sample set, is large as well as has size at most $y_j^{(\ell)}$.
    Let $Z^{(\ell)}=\sum_i Z_i^{(\ell)}$.
    (So, $Z^{(\ell)}$ denotes the number of large items from the sample set with size at most $y_j^{(\ell)}$.)
    We have
    \begin{align*}
        \expec{ Z^{(\ell)}} &= \sum_{i=1}^n \prob{\delta \le x_i\le y_j^{(\ell)}}\\
                &= n\sum_{i=1}^n \frac{\prob{\delta \le x_i\le y_j^{(\ell)}}}{n}\\
                &= n\left(F_{\mathcal M}(y_j^{(\ell)})-F_{\mathcal M}(\delta)\right)\tag{by definition of mixture distribution $\mathcal M$}\\
                &=n\left(F_{\mathcal M}(1)-F_{\mathcal M}(\delta)\right)\left(\frac jk-2\theta\right)\\
                &=\expec{s_L}\left(\frac jk-2\theta\right)\tag{As $\expec{s_L}=n(F_{\mathcal M}(1)-F_{\mathcal M}(\delta))$}.
    \end{align*}
    By Bernstein's inequality, we obtain
    \begin{align*}
        \prob{\abs{\sum_{i=1}^nZ_i^{(\ell)}-\sum_{i=1}^n\expec{Z_i^{(\ell)}}}\ge \lambda}\le 2\exp\left(-\frac{\lambda^2}{2\left(\sum_{i=1}^n\expec{Z_i^{(\ell)}}+\lambda/3\right)}\right).
    \end{align*}
    Substituting $\lambda = \theta\expec{s_L}$ and $\sum_{i=1}^n\expec{Z_i^{(\ell)}} = \expec{s_L}\left(\frac jk-2\theta\right)$, we obtain
    \begin{align*}
        \prob{Z^{(\ell)}-\expec{Z^{(\ell)}} \ge \theta\expec{s_L}} &\leq 2\exp\left(-\frac{\theta^2(\expec{s_L})^2}{2\left(\expec{s_L}\left(\frac jk-2\theta\right)+\theta\expec{s_L}/3\right)}\right)\\
        & = 2\exp\left(-\frac{\theta^2\expec{s_L}}{2\frac jk - 10\theta/3 }\right)\\
        & \le 2\exp\left(-\frac{k}{\expec{\opt(I)}^{17/20}}\times \expec{s_L}\times 1/2\right).
    \end{align*}

    Now, recall we are in the case when $\expec{s_L}\geq  \delta\expec{\vol(I)}$. Applying this, we get 
    \begin{align*}
        \prob{Z^{(\ell)}-\expec{Z^{(\ell)}} \ge \theta\expec{s_L}} &\leq 2\exp\left(-\frac{k}{\expec{\opt(I)}^{17/20}}\times \expec{s_L}\times 1/2\right)\\
        &\leq 2\exp\left(-\frac{k}{\expec{\opt(I)}^{17/20}}\times \delta\expec{\vol(I)}\times 1/2\right)\\
        &\leq 2\exp\left(-\frac 16\delta k\expec{\opt(I)}^{3/20}\right),
    \end{align*}
    where for the last inequality, we used that $\expec{\opt(I)}\le 2\expec{\vol(I)}+1\le 3\expec{\vol(I)}$.
    Hence, we obtain
    \begin{align*}
        \prob{Z^{(\ell)}-\expec{Z^{(\ell)}} \ge \theta\expec{s_L}}\le 2\exp\left(-\frac{1}{6}\delta k\expec{\opt(I)}^{3/20}\right).
    \end{align*}
    Substituting the expression for $\expec{Z^{(\ell)}}$ from above, we obtain
    \begin{align*}
        \prob{Z^{(\ell)} \ge \frac jk \expec{s_L} - \theta\expec{s_L}} \le 2\exp\left(-\frac{1}{6}k\delta\expec{\opt(I)}^{3/20}\right).
    \end{align*}
    Similarly, we define $Z^{(u)}$ to be the number of large items in the sample set with size at most $y_j^{(u)}$. 
    Calculating its expectation and using Bernstein's inequality once again, we obtain
    \begin{align*}
        \prob{Z^{(u)} \le \frac jk \expec{s_L} + \theta\expec{s_L}} \le 2\exp\left(-\frac{1}{6}k\delta\expec{\opt(I)}^{3/20}\right).
    \end{align*}
    Hence, with probability at least $1- 4\exp\left(-\frac{1}{6}k\delta\expec{\opt(I)}^{3/20}\right)$, we obtain that the interval $\left[Z^{(\ell)},Z^{(u)}\right]$ contains the interval $\left[\frac jk \expec{s_L} - \theta\expec{s_L},\frac jk \expec{s_L} + \theta\expec{s_L}\right]$.
    Further, we know from \cref{claim:prophet-small-intermediate} that with probability at least $1- 2\exp\left(-\frac{1}{6}k\delta\expec{\opt(I)}^{3/20}\right)$, the value $\frac jks_L$ is contained in the interval $\left[\frac jk \expec{s_L} - \theta\expec{s_L},\frac jk \expec{s_L} + \theta\expec{s_L}\right]$.

    Overall, we have with probability at least $1- 6\exp\left(-\frac{1}{6}k\delta\expec{\opt(I)}^{3/20}\right)$, the interval $\left[Z^{(\ell)},Z^{(u)}\right]$ contains $\frac jk s_L$.
    Since each group has $\frac{1}{k}s_L$ number of items, the maximum item of the $j^{\Th}$ group is contained in the interval $(y_{j}^{(\ell)}, y_{j}^{(u)}]$.
    This completes the proof.
\end{proof}

\begin{figure}
    \centering
    \includesvg[width=0.4\linewidth]{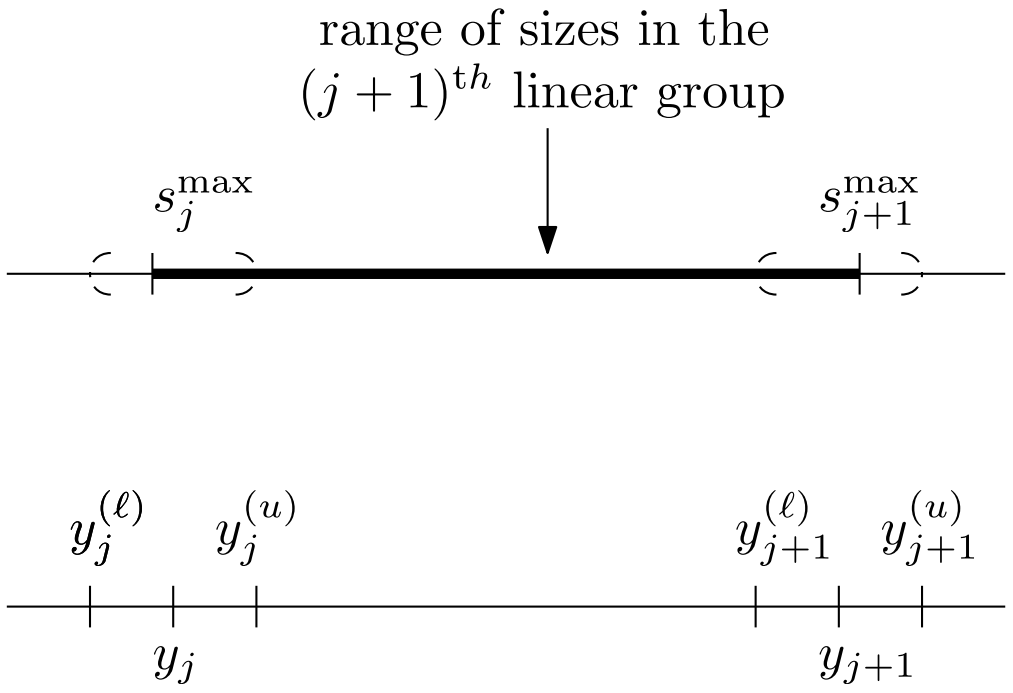}
    \caption{\cref{claim:min-lg-sample} says that the range of sizes in the $(j+1)\Th$ group of the sample/input almost coincides with the interval $(y_j, y_{j+1}]$.}
    \label{fig: yj}
\end{figure}

\Cref{fig: yj} gives a picture of \cref{claim:min-lg-sample}, which intuitively says that the boundaries of the linear groups of the large items in the sample lie very close to $y_j$-s which are deterministic values. This makes analysis easier.

The next two claims will, intuitively, show lower and upper bounds on the number of input items 
falling in groups due to distributional linear grouping.  
Using this, in the following lemma, we will show that input groups are quite similar to the groups from the samples. 

\begin{claim}
    \label{claim:lg-left-end}
    With probability at least $1-2\exp\left(-\frac{k\delta}{4}(\expec{\opt(I)})^{3/20}\right)$, the number of items in $I_L$ that have sizes in the interval $\left(y_{j}^{(u)},y_{j+1}^{(\ell)}\right]$ is at least 
    \begin{align*}
        \frac{\expec{n_L}}{k} - \frac{5\sqrt k}{\delta}(\expec{\opt(I)})^{23/40}.
    \end{align*}
\end{claim}
\begin{proof}
    Consider an input item $X_i\:(i\in[n])$ and let $Y_i$ be the indicator random variable that denotes if $X_i$ lies in the interval $\left(y_{j}^{(u)},y_{j+1}^{(\ell)}\right]$ or not.
    We have
    \begin{align*}
        \expec{Y_i} = F_{\mathcal X_i}\left(y_{j+1}^{(\ell)}\right)-F_{\mathcal X_i}\left(y_{j}^{(u)}\right).
    \end{align*}
    Let $Y=\sum_i Y_i$ denote the number of input items with size lying in $\left(y_{j}^{(u)},y_{j+1}^{(\ell)}\right]$.
    Then
    \begin{align*}
        \expec{Y} &= \sum_{i=1}^n \left(F_{\mathcal X_i}\left(y_{j+1}^{(\ell)}\right)-F_{\mathcal X_i}\left(y_{j}^{(u)}\right)\right)\\
                    &= n\left(F_{\mathcal M}\left(y_{j+1}^{(\ell)}\right)-F_{\mathcal M}\left(y_{j}^{(u)}\right)\right)\\
                    &= n\left(F_{\mathcal M}\left(1\right)-F_{\mathcal M}\left(\delta\right)\right)\left(\frac 1k-4\theta\right)\\
                    &= \expec{n_L}\left(\frac 1k-4\theta\right).
    \end{align*}
    
    
    We now apply Bernstein's inequality to obtain
    \begin{align*}
        \prob{\abs{Y-\expec{Y}}\ge \lambda}\le 2\exp\left(-\frac{\lambda^2}{2\left(\expec{Y}+\lambda/3\right)}\right).
    \end{align*}
    Substituting $\expec{Y} = \expec{n_L}\left(\frac 1k-4\theta\right)$ and $\lambda =  \expec{\opt(I)}^{23/40}$,
     \begin{align}
        \prob{\expec{n_L}\left(\frac 1k-4\theta\right)-Y\ge (\expec{\opt(I)})^{23/40}}\nonumber\\
        \le 2\exp\left(-\frac{(\expec{\opt(I)})^{23/20}}{2\left(\expec{n_L}\left(\frac 1k-4\theta\right)+(\expec{\opt(I)})^{23/40}/3\right)}\right).\label{eq:big-eqn}
    \end{align}

    We separately process the LHS and RHS of the above inequality.
    First, let us look at the LHS.
    We require
    \begin{align*}
        \prob{Y \le \frac{\expec{n_L}}{k}-\frac{4\sqrt k\expec{n_L}}{\expec{\opt(I)}^{17/40}}-(\expec{\opt(I)})^{23/40}}.
    \end{align*}
    But $\expec{n_L}$ is at most $\frac{1}{\delta}\expec{\opt(I)}$. Hence, the previous probability is at least
    \begin{align*}
        \prob{Y \le \frac{\expec{n_L}}{k}-\frac{4\sqrt k}{\delta}{\expec{\opt(I)}^{23/40}}-(\expec{\opt(I)})^{23/40}}.
    \end{align*}
    This in turn is at least
    \begin{align*}
        \prob{Y \le \frac{\expec{n_L}}{k}-\frac{5\sqrt k}{\delta}(\expec{\opt(I)})^{23/40}},
    \end{align*} 
    since $\sqrt k > \delta$.
    Let us now take a look at the RHS
    \begin{align*}
        2\exp\left(-\frac{{\expec{\opt(I)}^{23/20}}}{2\left(\expec{n_L}\left(\frac 1k-4\theta\right)+(\expec{\opt(I)})^{23/40}/3\right)}\right) \\\leq 2\exp\left(-\frac{{\expec{\opt(I)}}^{23/20}}{2\left(\expec{n_L}\left(\frac 1k\right)+(\expec{\opt(I)})^{23/40}/3\right)}\right).
    \end{align*}
    Now, $\frac{\expec{n_L}}{k}\leq \frac{\expec{\opt}}{\delta k}$. Also, recalling that $k = 1/\delta^2 = \expec{\vol(I)}^{1/5}$, we have $(\expec{\opt(I)})^{23/40}/3 \leq \frac{\expec{\opt}}{k}$.
    Hence, 
\begin{align*}
        \prob{Y \le \frac{\expec{n_L}}{k}-\frac{5\sqrt k}{\delta}(\expec{\opt(I)})^{23/40}} &\le 2\exp\left(-\frac{k\delta{\expec{\opt(I)}^{23/20}}}{4\expec{\opt(I)}}\right)\\
        &= 2\exp\left(-\frac{k\delta(\expec{\opt(I)})^{3/20}}{4}\right).
    \end{align*}
    This completes the proof.
\end{proof}

\begin{claim}
    \label{claim:lg-right-end}
    With probability at least $1-2\exp\left(-\frac{k\delta(\expec{\opt(I)})^{3/20}}{6}\right)$, the number of items in $I_L$ that have sizes in the interval $\left(y_{j}^{(\ell)},y_{j+1}^{(u)}\right]$ is at most
    \begin{align*}
        \frac{\expec{n_L}}{k} + \frac{5\sqrt k}{\delta}(\expec{\opt(I)})^{23/40}.
    \end{align*}
\end{claim}
\begin{proof}
    Consider an input item $X_i\:(i\in[n])$ and let $Y_i$ be the indicator random variable that denotes if $X_i$ lies in the interval $\left(y_{j}^{(\ell)},y_{j+1}^{(u)}\right]$ or not.
    We have
    \begin{align*}
        \expec{Y_i} = F_{\mathcal X_i}\left(y_{j+1}^{(u)}\right)-F_{\mathcal X_i}\left(y_{j}^{(\ell)}\right).
    \end{align*}
    Let $Y=\sum_i Y_i$ denote the number of input items with size lying in $\left(y_{j}^{(\ell)},y_{j+1}^{(u)}\right]$.
    Then
    \begin{align*}
        \expec{Y} &= \sum_{i=1}^n \left(F_{\mathcal X_i}\left(y_{j+1}^{(u)}\right)-F_{\mathcal X_i}\left(y_{j}^{(\ell)}\right)\right)\\
                    &= n\left(F_{\mathcal M}\left(y_{j+1}^{(u)}\right)-F_{\mathcal M}\left(y_{j}^{(\ell)}\right)\right)\\
                    &= n\left(F_{\mathcal M}\left(1\right)-F_{\mathcal M}\left(\delta\right)\right)\left(\frac 1k+4\theta\right)\\
                    &= \expec{n_L}\left(\frac 1k+4\theta\right).
    \end{align*}
    We now apply Bernstein's inequality with $\lambda = \expec{\opt(I)}^{23/40}$
    to obtain
    \begin{align*}
        \prob{\abs{\sum_{i=1}^nY_i-\sum_{i=1}^n\expec{Y_i}}\ge \lambda}\le 2\exp\left(-\frac{\lambda^2}{2\left(\sum_{i=1}^n\expec{Y_i}+\lambda/3\right)}\right).
    \end{align*}

    This means 
     \begin{align}
        \prob{\sum_{i=1}^nY_i-\expec{n_L}\left(\frac 1k+4\theta\right)\ge \expec{\opt(I)}^{23/40}}\nonumber\\
        \le 2\exp\left(-\frac{{\expec{\opt(I)}^{23/20}}}{2\left(\expec{n_L}\left(\frac 1k+4\theta\right)+(\expec{\opt(I)})^{23/40}/3\right)}\right).\label{eq:another-eq-}
    \end{align}
    We upper bound the RHS above by the following three inequalities.
    \begin{align*}
        \expec{n_L} \le \frac{\expec{\opt(I)}}{\delta},\qquad \frac{\expec{\opt(I)}^{23/40}}{3} \le \frac{\expec{\opt(I)}}{\delta k},\qquad 4\theta \le \frac 1k.
    \end{align*}
    Then we obtain the following upper bound on RHS.
    \begin{align*}
         2\exp\left(-\frac{{\expec{\opt(I)}^{23/20}}}{2\left(\expec{n_L}\left(\frac 1k+4\theta\right)+(\expec{\opt(I)})^{23/40}/3\right)}\right)\\
         \leq 2\exp\left(-\frac{{\expec{\opt(I)}^{23/20}}}{6\frac{\expec{\opt(I)}}{\delta k}}\right).
    \end{align*}

    We now lower bound LHS of \cref{eq:another-eq-} using the fact that
    \begin{align*}
        \expec{n_L}\theta \le \frac{\expec{\opt(I)}}{\delta}\left(\frac{\sqrt k}{\expec{\opt(I)}^{17/40}}\right) = \frac{\sqrt k\expec{\opt(I)}^{23/40}}{\delta}.
    \end{align*}
    Hence, LHS of \cref{eq:another-eq-} can be lower bounded by
        \begin{align*}
            \prob{Y\ge \frac{\expec{n_L}}{k}+\frac{5\sqrt k}{\delta}\expec{\opt(I)}^{23/40}}.
        \end{align*}
        Hence, finally we obtain
\begin{align*}
        \prob{\sum_{i=1}^nY_i \ge \frac{\expec{n_L}}{k}+\frac{5\sqrt  k}{\delta}{\expec{\opt(I)}}^{23/40}} 
        \leq 2\exp\left(-\frac{k\delta(\expec{\opt(I)})^{3/20}}{6}\right).
    \end{align*}
    This completes the proof.
\end{proof}
Recall that $G_1,G_2,\dots,G_k$ are the groups obtained after using linear grouping on $S_L$
and recall that $s_j^{\max}$ is used to denote the size of the maximum item in $G_j$ (with $s_0^{\max}\coloneqq \delta)$.
We say that an item from input $I$ belongs to group $j\in[k]$ if its size lies in the interval $(s_{j-1}^{\max},s_j^{\max}]$.
Let $n_j$ denote the number of input items that belong to group $j$.
\begin{lemma}
    \label{lem:overflow-3}
    Fix any group $j\in[k]$. With probability at least $1-30\exp(-\frac{3\delta}{8}(\expec{\opt(I)})^{3/20})$, we have
    \begin{align*}
        \abs{n_j-\frac{s_L}{k}}\le \frac{6\sqrt k}{\delta}(\expec{\opt(I)})^{23/40}.
    \end{align*}
\end{lemma}
\begin{proof}
    Observe that the $j^{\Th}$ linear group has items of sizes in $\left(s_{j-1}^{\max}, s_{j}^{\max}\right]$. 
    Further, this interval contains $(y_{j-1}^{(u)}, y_{j}^{(\ell)})$ and is contained in $(y_{j-1}^{(\ell)}, y_{j}^{(u)})$ 
    with probability at least $1-12\exp\left(-k\frac{\delta}{6}\expec{\opt(I)}^{3/20}\right)$  by \cref{claim:min-lg-sample}.

    Now, using \cref{claim:lg-left-end}, we know that $(y_{j-1}^{(u)}, y_{j}^{(\ell)})$ contains at least 
    \begin{align*}
        \frac{\expec{n_L}}{k} - \frac{5\sqrt k}{\delta}(\expec{\opt(I)})^{23/40}
    \end{align*} elements with probability at least $1-2\exp\left(-\frac{k\delta}{4}(\expec{\opt(I)})^{3/20}\right)$. Therefore, since this interval is contained in $\left(s_{j-1}^{\max},s_j^{\max}\right]$, the latter interval also contains as many elements,
    with probability at least $1-14\exp(-\frac{\delta}{2}(\expec{\opt(I)})^{3/20})$.

    Further, by Claim~\ref{claim:lg-right-end}, the interval $(y_{j-1}^{(\ell)}, y_{j}^{(u)})$ contains at most 
    \begin{align*}
    \frac{\expec{n_L}}{k} + \frac{5\sqrt k}{\delta}(\expec{\opt(I)})^{23/40} 
    \end{align*}
    elements with probability at least $1-2\exp\left(-\frac{k\delta}{6}(\expec{\opt(I)})^{3/20}\right)$. Since this interval contains $\left(s_{j-1}^{\max},s_{j}^{\max}\right]$, the latter has at most as many elements, with the probability being at least \\
    $1-14\exp(-\frac{\delta}{2}(\expec{\opt(I)})^{3/20})$.

    Finally observe that $\expec{n_L} = \expec{s_L}$. Therefore we get
    \begin{align*}
        \prob{\abs{ \frac{\expec{s_L}}{k}-n_j}  \leq \frac{5\sqrt k}{\delta}(\expec{\opt(I)})^{23/40}}\geq 1-28\exp\left(-\frac{\delta}{2}(\expec{\opt(I)})^{3/20}\right). 
    \end{align*}
    Now, observe that by Lemma~\ref{lem:samplelarge-inputlarge-2}, with high probability, 
    \begin{align*}
        \prob{\abs{ \frac{1}{k}(s_L - \expec{s_L})} \leq \frac{1}{k}\expec{\opt(I)}^{23/40}}\geq 1-2\exp\left(-\frac{3\delta}{8}(\expec{\opt(I)})^{3/20}\right).
    \end{align*}
    Combining all the above arguments, and taking union bound over all the probabilities, we finally get that 
    \begin{align*}
        \prob{\abs{n_j-\frac{s_L}{k}}\ge \frac{6\sqrt k}{\delta}(\expec{\opt(I)})^{23/40}} \le 30\exp\left(-\frac{3\delta}{8}\expec{\opt(I)}^{3/20}\right).
    \end{align*}
    This completes the proof.
\end{proof}

Finally, we prove the packing guarantee for this case. 
\begin{theorem}
\label{thm: high probability final bound}
    Suppose $\expec{n_L} \ge \delta\expec{\vol(I)}$.
    Then the number of bins used to pack the input $I$ is at most
    \begin{align*}
        \left(1+21\delta+\frac{6}{\delta k}\right)\opt(I)+\frac{36k\sqrt k}{\delta}(\expec{\opt(I)})^{23/40}+O(\log^2\opt(I)),
    \end{align*}
     with probability at least $1-76k\exp(-\frac{3\delta}{8}\expec{\opt(I)}^{3/20})$.
\end{theorem}
\begin{proof}
\cref{eq:blueprint+small} tells us that with probability at least $1-4\exp(-\frac 38(\expec{\opt(I)})^{3/20})$, 
the number of bins used by the blueprint as well as the extra small items is at most 
\begin{align}
    (1+7\delta)\opt(S)+ 5\expec{\opt(I)}^{23/40}+O(\log^2\opt(S)).\label{eq:final-bp+small}
\end{align}
We are just left with upper bounding the number of bins used by the extra large items.
Recall that $n_j$ denotes the number of input items that belong to group $j$,
whereas the number of sample items (by definition) in group $j$ is $s_L/k$.
For a group $j\in[k-1]$, the number of extra bins opened by the input items belonging to group $j$ is exactly $\max\left(0,n_j-\frac{s_L}{k}\right)$,
and \cref{lem:overflow-3} gives an upper bound on this number. Hence, the total number of extra bins opened by items in the first $k-1$ groups is at most
\begin{align}
    \frac{6k\sqrt k}{\delta}(\expec{\opt(I)})^{23/40},\label{eq:final-large-unmatched}
\end{align}
with probability at least $1-30(k-1)\exp(-\frac{3\delta}{8}\expec{\opt(I)}^{3/20})$.
Finally, every large item belonging to the last ($k\Th$) group will open a new bin. This number can be upper-bounded by
\begin{align}
    n_k &\le \frac{s_L}{k}+\frac{6\sqrt k}{\delta}\expec{\opt(I)}^{23/40}\nonumber\tag{from \cref{lem:overflow-3}}\\
        &\le \frac{\expec{s_L}}{k}+\frac{7\sqrt k}{\delta}(\expec{\opt(I)})^{23/40}\nonumber\tag{from \cref{lem:samplelarge-inputlarge-2}}\\
        &\le \frac{\expec{\opt(S)}}{\delta k}+\frac{7\sqrt k}{\delta}(\expec{\opt(I)})^{23/40}\nonumber\\
        &\le \frac{2\expec{\vol(S)}}{\delta k}+\frac{8\sqrt k}{\delta}(\expec{\opt(I)})^{23/40}\nonumber\\
        &\le \frac{2\vol(S)+2(\expec{\opt(I)})^{23/40}}{\delta k}+\frac{8\sqrt k}{\delta}(\expec{\opt(I)})^{23/40}\nonumber\tag{from \cref{cor:conc-vol}}\\
        &\le \frac{2\opt(S)}{\delta k}+\frac{9\sqrt k}{\delta}(\expec{\opt(I)})^{23/40}
        \label{eq:final-large-last-group},
\end{align}
with probability at least $1-38\exp(-\frac{3\delta}{8}\expec{\opt(I)}^{3/20})$,
where the penultimate inequality follows by \cref{cor:conc-vol}.

We now combine \cref{eq:final-bp+small,eq:final-large-unmatched,eq:final-large-last-group} to obtain our bound on the total number of bins used by our algorithm as
\begin{align}
    \left(1+7\delta+\frac{2}{\delta k}\right)\opt(S)+\frac{11k\sqrt k}{\delta}(\expec{\opt(I)})^{23/40}+O(\log^2\opt(S))\label{eq:final-bins-in-terms-S}
\end{align}
with probability at least $1-38k\exp(-\frac{3\delta}{8}(\expec{\opt(I)})^{3/20})$.

One final trick is required, however, since we would like to bound the cost of our algorithm in terms of $\opt(I)$ instead of $\opt(S)$.
We do this as follows.
Note that the expression in \cref{eq:final-bins-in-terms-S} is an upper bound on $\opt(I)$.
Due to symmetry between $I$ and $S$, it must also hold that
\begin{align*}
    \opt(S)\le \left(1+7\delta+\frac{2}{\delta k}\right)\opt(I)+\frac{11k\sqrt k}{\delta}(\expec{\opt(I)})^{23/40}+O(\log^2\opt(I))
\end{align*}
with probability at least $1-38k\exp(-\frac{3\delta}{8}(\expec{\opt(I)})^{3/20})$.
Therefore, our final cost can be upper bounded by 
\begin{align*}
    &\left(1+7\delta+\frac{2}{\delta k}\right)^2\opt(I)+\frac{36k\sqrt k}{\delta}(\expec{\opt(I)})^{23/40}+O(\log^2\opt(I))\\
    \le &\left(1+21\delta+\frac{6}{\delta k}\right)\opt(I)+\frac{36k\sqrt k}{\delta}(\expec{\opt(I)})^{23/40}+O(\log^2\opt(I)).
\end{align*}
with probability at least $1-76k\exp(-\frac{3\delta}{8}(\expec{\opt(I)})^{3/20})$. This completes the proof.
\end{proof}

\subsubsection{Showing the Competitive Ratio of \Cref{thm:prophet-upper}}
\label{subs:pro:cr}
To show the final competitive ratio, we need to calculate the expected number of bins used by our algorithm.
For this, we in turn need to bound the number of bins used by our algorithm in the scenario when the
high probability event given by \cref{thm: high probability final bound} does not occur.
\begin{lemma}
\label{lem: universal bound}
    The number of bins used by the algorithm is always upper bounded by $\frac{1}{\delta}\opt(I)+1$.
\end{lemma}
\begin{proof}
    We claim that every bin we open, apart from the last bin is at least $\delta$ full. In order to see this, observe that if the bin contains a large item, we are done, as a large item has size at least $\delta$.
    
    Suppose a bin contains only small items. Then, this bin can be one that is part of the blueprint packing or it can be a bin newly opened by small items. If it is part of the blueprint, recall that we consider only those $\mathbb S$-slots that are of volume at least $2\delta$; so, this bin will be filled to a volume at least $\delta$.
    On the other hand, if the bin is newly opened by small items, (with at most one exception)
    it must be filled to a volume of at least $1-\delta$, which is in turn at least $\delta$. Thus, we obtain the lemma.
\end{proof}

Finally, we analyze the performance of the algorithm ($\Alg(I)$).
We can use Theorem ~\ref{thm: high probability final bound} that with probability at least $1-76k\exp\left(-\frac{3\delta}{8}(\expec{\opt(I)})^{3/20}\right)$, we have that 
    \begin{align}
        \Alg(I)\leq \left(1+21\delta+\frac{6}{\delta k}\right)\opt(I)+\frac{36k\sqrt k}{\delta}(\expec{\opt(I)})^{23/40}+O(\log^2\opt(I)).\label{eq:high-prob-guarantee}
\end{align}
Let us call the various events that occur to give the above bound to be $A$.
Now, we have that 
\begin{align*}
    \expec{\Alg(I)} = \expec{\Alg(I) \mid A}\prob{A} + \expec{\Alg(I) \mid \bar{A}}\prob{\bar{A}}.
\end{align*}
Substituting the values $\delta=\expec{\vol(I)}^{-1/10}$ and $k=1/\delta^2$ in \cref{eq:high-prob-guarantee} and taking expectation, we obtain
\begin{align*}
    \expec{\Alg(I) \mid A} \le \expec{\opt(I)}+64\expec{\opt(I)}^{39/40}.
\end{align*}
We simply upper bound $\prob{A}$ by $1$.
Now, we would like to bound
\begin{align*}
    \expec{\frac{1}{\delta}\opt(I)\mid {\bar{A}}}\prob{\bar A} &= \expec{\vol(S)^{1/10}\opt(I)\mid {\bar{A}}}\prob{\bar A}\\
                &\le \expec{\opt(S)\opt(I)\mid {\bar{A}}}\prob{\bar A}.
\end{align*}

As both $S$ and $I$ are random variables, in the low probability event, $\opt(S)$ and $\opt(I)$ can be quite far, and thus we need to analyze carefully here.

Let us define 
\begin{align*}
    \alpha = \frac{1}{\sqrt{76k}}\exp\left(\frac{3\delta}{16}\expec{\opt(I)}^{3/20}\right).
\end{align*}
The motive behind choosing $\alpha$ as such is because $1-1/\alpha^2$ precisely is the probability guarantee as stated in \cref{thm: high probability final bound}.
In other words, $\prob{\bar A} \le 1/\alpha^2$.

For $i\ge 0$, let $P_i$ denote the event when $i\alpha \leq \opt(I)\leq (i+1)\alpha$.
Similarly, let $Q_i$ denote the event when $i\alpha \leq \opt(S)\leq (i+1)\alpha$.
Now, observe that 
\begin{align}
    \expec{\opt(S)\opt(I)\mid \bar{A}}\prob{\bar A} 
    &= \expec{\opt(S)\opt(I)\mid \bar A , P_0, Q_0}\prob{P_0, Q_0\mid \bar A}\prob{\bar A}+\nonumber\\
    &\sum_{i=1}^{n/\alpha}\sum_{j=0}^{n/\alpha}\expec{\opt(S)\opt(I)\mid \bar A , P_i, Q_j}\prob{P_i, Q_j\mid \bar A}\prob{\bar A} +\nonumber\\
    &\sum_{j=1}^{n/\alpha}\expec{\opt(S)\opt(I)\mid \bar A , P_0, Q_j}\prob{P_0, Q_j\mid \bar A}\prob{\bar A}).\label{eq:low-prob-three-expr}
\end{align}
We bound each of three summands in each line of the RHS above separately.
First summand can be bounded as follows:
\begin{align*}
    \expec{\opt(S)\opt(I)\mid \bar A , P_0, Q_0}\prob{P_0, Q_0\mid \bar A}\prob{\bar A} &\leq \expec{\opt(S)\opt(I)\mid \bar A , P_0, Q_0}\prob{\bar A}\\
    &\leq \alpha^2\cdot \frac{1}{\alpha^2} = 1\tag{as $\prob{\bar A}\le 1/\alpha^2$.}
\end{align*}

For the other terms, we use the following strategy:
\begin{align*}
    \expec{\opt(S)\opt(I)\mid \bar A , P_i, Q_j}\prob{P_i, Q_j\mid \bar A}\prob{\bar A} &\leq \expec{\opt(S)\opt(I)\mid \bar A , P_i, Q_j}\prob{P_i, Q_j}\\
    &=\expec{\opt(S)\opt(I)\mid \bar A , P_i, Q_j}\prob{P_i}\prob{Q_j},
\end{align*}
since $P_i$ and $Q_j$ are independent events.
Now, we would like to upper bound $\prob{P_i}$.
By definition of $P_i$,
\begin{align*}
    \prob{P_i} \le \prob{\opt(I)\geq i\alpha}.
\end{align*}
Now, we use the fact that for any instance $I$, $\vol(I)\leq \opt(I)\leq 2\vol(I)$. Hence,
\begin{align*}
    \prob{P_i}\leq \prob{\vol(I)\geq i\alpha/2}
\end{align*}
This means that we need to upper bound
\begin{align*}
    \prob{\vol(I)-\expec{\vol(I)}\geq \frac{i\alpha}{2} - \expec{\vol(I)}} \leq \prob{\vol(I)-\expec{\vol(I)}\geq \frac{i\alpha}{4}}.
\end{align*}
The last inequality follows since $\expec{\vol(I)}\leq \frac i4\alpha$.
To upper bound the above expression, we use Bernstein's inequality.
Now, recall that $X_\ell$ denotes the size of the $\ell^{th}$ item that arrives in the input. Then $\vol(I) = \sum_\ell X_\ell$. We would now like to use Bernstein's inequality.
We now apply Bernstein's inequality  to obtain
    \begin{align*}
        \prob{\abs{\vol(I)-\expec{\vol(I)}}\ge \lambda}\le 2\exp\left(-\frac{\lambda^2}{2\left(\expec{\vol(I)}+\lambda/3\right)}\right).
    \end{align*}
Substituting the values, we get 
\begin{align*}
    \prob{\vol(I)-\expec{\vol(I)}\geq i\alpha/4}&\leq \exp\left({-\frac{\frac{i^2\alpha^2}{16}}{\frac{2}{3}\frac{i\alpha}{4}+2\expec{\vol(I)}}}\right)\\
    &\leq \exp\left(-\frac{\frac{i^2\alpha^2}{16}}{\frac{2i\alpha}{3}}\right)\tag{as $\expec{\vol(I)}\leq \frac i4\alpha$}\\
    &\leq \exp(-3i\alpha/32).
\end{align*}
Hence, $\prob{P_i}\leq \exp(-3i\alpha/32)$. Since $P_i, Q_j$ are independent events, we have 
\[
    \prob{P_i, Q_j}\leq \exp\left(-(i+j)\alpha/32\right).
\]
We now bound the second summand of \cref{eq:low-prob-three-expr}.
\begin{align*}
    &\sum_{i=1}^{n/\alpha}\sum_{j=0}^{n/\alpha}\expec{\opt(S)\opt(I)\mid \bar A , P_i, Q_j}\prob{P_i, Q_j} \\
    \leq &\sum_{i=1}^{n/\alpha}\sum_{j=0}^{n/\alpha}((i+1)\alpha)((j+1)\alpha)\exp(-3(i+j)\alpha/32)\\
    \leq &\sum_{i=1}^{\infty}\sum_{j=0}^{\infty}(i+1)(j+1)\alpha^2\exp(-3(i+j)\alpha/32)\\
    \le &\left(\sum_{i=1}^{\infty}\frac{(i+1)\alpha}{\exp(3i\alpha/32)}\right)\left(\sum_{j=0}^{\infty}\frac{(j+1)\alpha}{\exp(3j\alpha/32)}\right)\\
    \le& 4,
\end{align*}
since $(i+1)\alpha$ increases very slowly as compared to the denominator $\exp(3i\alpha/32)$.

In the same way, the third summand of \cref{eq:low-prob-three-expr} can be bounded by a constant (say $4$) as well.
Therefore, we obtain
\begin{align*}
    \expec{\Alg(I)\mid \bar A}\prob{\bar A}\le \expec{\opt(S)\opt(I)\mid \bar{A}}\prob{\bar A} \le 21,
\end{align*}
Overall, we obtain
\begin{align*}
    \expec{\Alg(I)} \le \expec{\opt(I)}+65\expec{\opt(I)}^{39/40}.
\end{align*}

This shows that the expected competitive ratio is $1$, concluding the proof of \Cref{thm:prophet-upper}.

\subsubsection{Extension to Distributions with Point Masses}
\label{sec:atomic-mixtures}

\textbf{Extension to Items of Same Size.}
\label{subsec: alg for same size groups}
    In \cref{alg:prophet-bp}, we assumed that all the large items in $S'$ have distinct sizes.
    In particular, this assumption was needed to prevent the following ambiguity.
    Suppose for some group $j\in[k]$, we have $\max(G_{j-1}) = \max(G_j)$.
    Hence, if an item $X_i$ of size equal to $\max(G_j)$ arrives, it is not clear if $X_i$ should be assigned to group $j-1$ or group $j$.
    Breaking ties arbitrarily is not going to work: In the worst case, suppose every large item in $S'$ has the same size $s$ and suppose every $X_i$ also has size $s$.
    Then if we assign every $X_i$ to group $1$, say, then we open too many extra bins.

\begin{figure}[H]
        \centering
        \includesvg[width=0.2\linewidth]{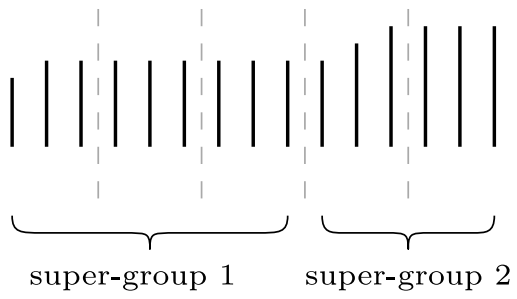}
        \caption{Super-groups formed by merging groups of same maximum item size. Here we took $5$ groups and each group has $3$ items.}
        \label{fig: super-groups}
    \end{figure}

    We fix this issue in the following simple manner.
    Partition the family $\{G_1,G_2,\dots,G_k\}$ such that each part has groups with the same size of its largest item.
    Let us call each part a \emph{super-group}; note that each super-group contains a consecutive set of groups. (See \cref{fig: super-groups}.)

Let $H_1,H_2,\dots,H_h$ be the super-groups and let $t_r$ denote the number of groups in the $r$-th super-group.
For every group $G_j$ and index $r\in[h]$, we associate a counter $C_{j,r}$ which is initialized to $0$ and can reach a maximum of $M_{j,r}$ where
\begin{align*}
    M_{j,r} = \abs{\left\{i:S_i \in \left(\max(H_{r-1}),\max(H_r)\right]\right\}\cap G_j}
\end{align*}
Now, when an input item $X_i$ arrives, we first check which index $r\in[h]$ satisfies the condition $X_i\in \left(\max(H_{r-1}),\max(H_r)\right]$.
We then assign it to the first group $G_j$ for which $C_{j,r}$ has not reached $M_{j,r}$ and increment $C_{j,r}$.
(Consequently, we pack $X_i$ in place of a blueprint item from group $G_{j+1}$ if $j<k$ and open a new bin otherwise.)
If it cannot be assigned to any group, then we open a new bin for it.

\textbf{Analysis.}
The extra number of bins opened by small items, analyzed in \cref{subs:pro:small}, stays the same.
If $\expec{s_L} < \delta \expec{\vol(I)}$, then the analysis in \cref{sec:large-insignificant} does not change.
So, we assume $\expec{s_L} \ge \delta \expec{\vol(I)}$.

We will also give a sketch of how to get rid of the simplifying assumption that $\delta$ is a deterministic quantity equal to $\expec{\vol(I)}^{-1/10}$.
Let $\check{\delta} = 1/(2\expec{\vol(I)})^{1/10}$. Recall that $\delta = \vol(S)^{-1/10}$ was a random variable. However, by Bernstein's inequality
\begin{align*}
    \abs{\vol(S)-\expec{\vol(I)}} \le \expec{\vol(I)}
\end{align*}
with probability at least $1-2\exp\left(-\frac 18\expec{\opt(I)}\right)$, which
is also a lower bound on the probability with which $\check{\delta}\le \delta$ holds.

For every super-group index $r$, if we can show that the number of sample items and input items with sizes in the range $\left(\max(H_{r-1}),\max(H_r)\right]$
are close, then we are done.
Every super-group is a union of some set of groups $G_{j_1},\dots,G_{j_2}$.
Hence, it suffices to show that number of sample items and input items with sizes in the range $\left(\max(G_{j_1-1}),\max(G_{j_2})\right]$
are close, since we can apply a union bound over all possibilities of $j_1,j_2$.
In turn, it suffices to show that for any fixed $j\in[k]$, the number of input items and sample items with sizes in range $\left(\delta,s_j^{\max}\right]$ is close,
where $s_j^{\max}$ denotes the size of the maximum item in group $G_j$.
This is formalized in the below lemma.
\begin{lemma}
\label{lem:group-atoms}
    Consider an index $j\in[k]$, and denote $s_j^{\max} = \max(G_j)$.
    Let $M_j$ be the number of sample items with size in $\left(\delta, s_j^{\max}\right]$ and let $N_j$ be the number of input items in the same size range.
    Then, with probability at least $1-5\exp(-\frac{1}{20} \expec{\opt(I)}^{1/20})$,  we have
    \begin{align*}
        \abs{N_j-M_j} \le 14\expec{\opt(I)}^{23/40}.
    \end{align*}
\end{lemma}

\begin{proof}
    Recall that $S$ denotes the sample set and $I$ denotes the input set.
    For every $x\in(\check{\delta},1]$, define $I(x)$ (resp. $S(x)$) to be the number of items in the input (resp. sample) with sizes in range $(\check{\delta},x]$.
    For any subset $J$ of $(\check{\delta},1]$, write $E(J)$ to denote the expected number of input items with size in $J$. Define 
    \begin{align*}
        R\coloneqq \expec{\opt(I)}^{23/40}\quad \text{and} \quad \eta = E((\check{\delta},1]).
    \end{align*}
    Call $a\in(\check{\delta},1]$ a heavy point if $E(\{a\}) > R$. Note that there can be at most $\eta/R$ number of heavy points.
    Let $H$ be the set of heavy points.
    Let $I(\{a\})$ (resp. $S(\{a\})$) denote the number of input items (resp. sample items) with size exactly $a$. 
    A simple application of Bernstein's inequality gives us
    \begin{align}
        \prob{\abs{I(\{a\})-S(\{a\})} \ge \expec{\opt(I)}^{23/40}} &\le 4\exp\left(-\frac{\expec{\opt(I)}^{23/20}}{4\eta+\frac 23 \expec{\opt(I)}^{23/40}}\right)\nonumber\\   
                                                                &\le 4\exp\left(-\frac15 \check{\delta} \expec{\opt(I)}^{3/20}\right),\label{atoms-conc}
    \end{align}
    where the last inequality follows since $\eta \le \expec{\opt(I)}/\check{\delta}$.
    We now construct a set $B = \{x_0,x_1,\dots,x_L\}$ of deterministic points such that $H\subseteq B$ and
    \begin{align*}
        \check{\delta} = x_0<x_1<\dots<x_L = 1
    \end{align*}
    and such that each subset $J_j = (x_{j-1},x_j)$ for $j\in[L]$ satisfies $E(J_j)\le 2R$.
    We moreover also require $L$ to the least possible.
    Then, it is easy to see that $L \le 2(1+\eta/R) \le 3\eta/R$.

    For any arbitrary but fixed $x\in(\check{\delta},1]$, define $D(x)=I(x)-S(x)$. Note that $\expec{D(x)} = 0$ and $\var{D(x)} \le 2\eta$.
    Hence, Bernstein's inequality with deviation $\expec{\opt(I)}^{23/40}$ gives us
    \begin{align}
        \prob{\abs{D(x)} \ge \expec{\opt(I)}^{23/40}} &\le 2\exp\left(-\frac{\expec{\opt(I)}^{23/20}}{4\eta+\frac23 \expec{\opt(I)}^{23/40}}\right)\nonumber\\
                            &\le 2\exp\left(-\frac15\check{\delta} \expec{\opt(I)}^{3/20}\right).\label{eq: normal-point}
    \end{align}
    Using the above bound for each point in $B$, and using a union bound, we obtain
    \begin{align}
        \prob{\max_{x\in  B}\abs{D(x)} \ge \expec{\opt(I)}^{23/40}} \le 2\exp\left(-\frac16 \check{\delta} \expec{\opt(I)}^{3/20}\right).\label{eq: heavy points}
    \end{align}
    We now move to a subset $J_j$.
    Define $I(J_j)$ (resp. $S(J_j)$) to be the number of input (resp. sample) items with sizes in the subset $J_j$.
    By construction, $\expec{I(J_j)} = \expec{S(J_j)} = E(J_j) \le 2R$.
    For every $x\in J_j$, we have
    \begin{align*}
        &\abs{I(x)-I(x_{j-1})} \le I(J_j),\\
        &\abs{S(x)-S(x_{j-1})} \le S(J_j).
    \end{align*}
    Therefore,
    \begin{align*}
        \abs{I(x)-S(x)} &\le \abs{I(x)-I(x_{j-1})}+\abs{S(x)-S(x_{j-1})}+\abs{D(x_{j-1})}\\
                        &\le I(J_j)+S(J_j)+\abs{D(x_{j-1})}.
    \end{align*}
    We now bound $I(J_j),S(J_j)$ using Bernstein's inequality.
    \begin{align*}
        \prob{I(J_j) \ge 2R+R} &\le 2\exp\left(-\frac{R^2}{4R+\frac23 R}\right)\\
                            &\le 2\exp\left(-\frac15 R\right).
    \end{align*}
    Substituting $R = \expec{\opt(I)}^{23/40}$, and using \cref{eq: normal-point}, we have
    \begin{align*}
        \prob{\forall x\in J_j, \: \abs{I(x)-S(x)}\le 7\expec{\opt(I)}^{23/40}} &\ge 1-6\exp\left(-\frac16 \check{\delta} \expec{\opt(I)}^{3/20}\right).
    \end{align*}
    Using a union bound on all $j\in[L]$, and using \cref{eq: heavy points}, we obtain
    \begin{align*}
        \sup_{x\in(\check{\delta},1]}\abs{I(x)-S(x)} \le 7\expec{\opt(I)}^{23/40}
    \end{align*}
    with probability at least $1-2\exp(-\frac{1}{10}\check{\delta} \expec{\opt(I)}^{3/20})$.
    We instantiate the above inequality with $x=\delta$ and $x=s_j^{\max}$ to obtain
    \begin{align*}
        &\abs{I(\delta)-S(\delta)} \le 7\expec{\opt(I)}^{23/40},\\
        &\abs{I(s_j^{\max})-S(s_j^{\max})} \le 7\expec{\opt(I)}^{23/40},
    \end{align*}
    with probability at least $1-5\exp(-\frac{1}{10}\check{\delta} \expec{\opt(I)}^{3/20})$.
    Hence
    \begin{align*}
        \abs{N_j-M_j} &= \abs{\left(I(s_j^{\max})-I(\delta)\right)-\left(S(s_j^{\max})-S(\delta)\right)}\\
                    &\le \abs{\left(I(s_j^{\max})-S(s_j^{\max})\right)}+\abs{\left(I(\delta)-S(\delta)\right)}\\
                    &\le 14\expec{\opt(I)}^{23/40},
    \end{align*}
    with probability at least $1-5\exp(-\frac{1}{20} \expec{\opt(I)}^{1/20})$.
\end{proof}
The above lemma shows that if $N_{j_1,j_2}$ (resp. $M_{j_1,j_2}$) denotes the number of items in the input (resp. sample) with sizes in $\left(s_{j_1}^{\max},s_{j_2}^{\max}\right]$, then
\begin{align*}
    \abs{N_{j_1,j_2}-M_{j_1,j_2}} &\le \abs{N_{j_1}-M_{j_1}}+\abs{N_{j_2}-M_{j_2}}\\
                                &\le 28 \expec{\opt(I)}^{23/40}
\end{align*}
with probability at least $1-10\exp(-\frac{1}{20} \expec{\opt(I)}^{1/20})$.
Using a union bound, we in turn obtain
\begin{align*}
    \max_{j_1,j_2}\abs{N_{j_1,j_2}-M_{j_1,j_2}} \le 28 \expec{\opt(I)}^{23/40}
\end{align*}
with probability at least $1-10\exp(-\frac{1}{25} \expec{\opt(I)}^{1/20})$.
Therefore for any super-group $r$, the number of input items and sample items with sizes in $\left(\max(H_{r-1}),\max(H_r)\right]$
differs by at most $28 \expec{\opt(I)}^{23/40}$ with probability at least $1-10\exp(-\frac{1}{25} \expec{\opt(I)}^{1/20})$.
Since there are at most $k$ super-groups, the number of new bins opened by large items, except those assigned to the last group, is at most
\begin{align*}
    28k\cdot \expec{\opt(I)}^{23/40} \le 56 \expec{\opt(I)}^{31/40}
\end{align*}
with high probability.
The items assigned to the last group always open new bins.
Their number is roughly $\expec{s_L}/k$ which is at most  $C\cdot \expec{\opt(I)}^{9/10}$ with high probability.
Overall, the number of extra bins opened is sublinear in $\expec{\opt(I)}$ with high probability.
This completes the analysis.

\section{Lower Bounds for Prophet Bin Packing Based on Moments}
\label{sec: Prophet Lower Bounds}
In Appendix~\ref{sec: Prophet Bin Packing}, we have described an algorithm for prophet bin packing, where a single sample from each of the $n$ distributions suffices to obtain a near-optimal algorithm.
In order to complement this result, we show that it is not possible to get a near-optimal algorithm even with access to finitely many moments from each of the $n$ distributions.
This shows a separation in the power of one sample and access to finitely many moments from the bin packing instance.
The formal statement is as follows.
\prophetlb*
The case of $K=1$ has already been covered in \cref{main body hardness}.
Hence assume from now on that $K>1$.
To prove the aforementioned lower bound, we first require the existence of two distinct distributions
such that their first $K$ moments are equal.
For a random variable $X$, we write $X^t$ for its $t$-th power, so that $\mathbb{E}[X^t]$
denotes the $t$-th moment. For a distribution $D$, we write $D(\{x\})$ for the probability
mass that $D$ assigns to the point $x$.

\begin{lemma}\label{lem:adversarial-distribution}
    Let $K \in \mathbb{N}$ and $\epsilon \in \left(0, \tfrac16\right)$ be fixed, and define
    \[
        \mu \coloneqq \frac{1}{2} + \epsilon.
    \]
    Then there exist two distributions $D_A$ and $D_B$, such that
    \begin{enumerate}
        \item $\operatorname{supp}(D_A) \subseteq \left(\frac{1}{2}, 1\right]$ and
        $\operatorname{supp}(D_B) \subseteq \left(\frac{1}{2}, 1\right]$,
        \item $D_A$ and $D_B$ are symmetric around $\mu$, i.e.,
        \[
            D(\{\mu+\delta\}) = D(\{\mu-\delta\})
            \qquad \text{for every } \delta \text{ and } D \in \{D_A,D_B\},
        \]
        \item $\mathbb{E}[X] = \mathbb{E}[Y] = \mu$ where $X\sim D_A, Y\sim D_B$,
        \item $\mathbb{E}[X^t] = \mathbb{E}[Y^t]$ for all $t \in \{2,\dots,K\}$ where  $X\sim D_A, Y\sim D_B$,
        \item $\alpha_K\coloneqq D_A(\{\mu\}) = \Omega\left(\frac 1K\right)$, whereas $D_B(\{\mu\}) = 0$.
    \end{enumerate}
\end{lemma}

The above lemma will be proven in \cref{sec: MM Distributions - Construction}. The value of $\alpha_K$ will also be defined later. 
We make use of the Lemma to construct our lower bound instance.
\subsection{\texorpdfstring{Lower Bound Construction assuming the Existence of $D_A,D_B$}{Lower Bound Construction assuming the Existence of D(A),D(B)}}
The adversary operates in two phases.
In the first phase, the adversary sends $n/2$ items of size $1/2-\eps$.
At this point, the adversary observes the number of bins used by the algorithm and adaptively sends $n/2$ items from $D_A$ or $n/2$ items from $D_B$.
Recall that $\mathcal X_i$ denotes the distribution from which the $i\Th$ item is drawn.

In the first phase, we set
\[
\mathcal{X}_j=\frac{1}{2}-\epsilon
\qquad \text{a.s.}
\]
for all $j\in\{1,2,\dots,n/2\}$. Assume $\epsilon<1/6$. No bin opened in the first phase can contain more than two items.

Let $B$ be the number of bins opened by the algorithm after the first phase. Let $U$ and $P$
denote the numbers of bins containing one item and two items, respectively. Then
\begin{align*}
U+2P &= \frac{n}{2}, \\
U+P &= B.
\end{align*}
Hence
\begin{align}
P &= \frac{n}{2}-B,\nonumber \\
U &= 2B-\frac{n}{2}. \label{eq:U-first-phase}
\end{align}
Depending on the value of $B$, the adversary's strategy for the second phase is as follows.
Define $$\beta = \frac{15+\alpha_K}{40-4\alpha_K}.$$ 
If $B \le \beta n$, the adversary draws all the remaining items from $D_A$.
Otherwise, the adversary draws the rest of the items from $D_B$.
We now analyze the competitive ratio in both cases. 
Throughout the section, we define the function \((x)_{+}\) to be 
\(\max\{0, x\} \).

\paragraph{Case 1: $B \le \beta n$.}
Recall that in this case, for every $j\in\{n/2+1,\dots,n\}$ the adversary sets
\[
\mathcal{X}_j = D_A.
\]
Since $D_A$ is symmetric around $\mu = 1/2+\eps$ (see point 2 in \cref{lem:adversarial-distribution}), the probability that an item in the second phase
has size at most $1/2+\eps$ (including $1/2+\eps$) is $\alpha_K+(1-\alpha_K)/2$.

If $N^A_+$ denotes the number of items in the second phase with size strictly greater than $1/2+\eps$, by the design of the distribution we have 

\begin{equation*}
    N_+^A \sim \operatorname{Bin}\left(\frac{n}{2}, \frac{1-\alpha_K}{2}\right)
\end{equation*}
and therefore
\[
\expec{N^A_{+}} = \frac{n}{2}\cdot \frac{1-\alpha_K}{2}
= \frac{(1-\alpha_K)n}{4}.
\]
By the design of the adversarial instance, if $N^A_{-}$ denotes the number of items of size at most $1/2+\eps$ in the second phase, we must have $N_{-}^A = \frac{n}{2} - N^A_{+}$

Thus, the input consists of
\begin{align*}
    \text{First phase:}&\quad \frac{n}{2}  \text{ items of size } \frac{1}{2}-\epsilon\\
    \text{Second phase:}&\quad
        \begin{cases}
            N_{-}^A & \text{items of size in } \left(\frac{1}{2},\frac{1}{2}+\epsilon\right],\\[2mm]
            N^A_{+} & \text{items of size in } \left(\frac{1}{2}+\epsilon,1\right).
        \end{cases}
\end{align*}

To compute $\mathbb{E}[\opt]$, observe that the items in
$\left(\frac{1}{2},\frac{1}{2}+\epsilon\right]$ can be paired with items of size
$\frac{1}{2}-\epsilon$, while the items in $\left(\frac{1}{2}+\epsilon,1\right)$ must be packed
alone.
The number of bins used by \(\OPT\) is 

\begin{equation*}
    \OPT =N_{-}^A
    + \left\lceil\frac{n/2 - N_{-}^{A}}{2}\right\rceil + N^A_{+} =\frac{n}{2} + \left\lceil\frac{N^A_{+}}{2}\right\rceil 
    \leq \frac{n}{2} + \frac{N^A_{+}}{2} + \frac12
\end{equation*}

as there are exactly \(\tfrac{n}{2} - 
N^A_{+}\) items that can be paired with the \(\tfrac{n}{2}\) items from Phase I, the rest of the items from Phase I would have to be paired with themselves and each item of size of second type can only be placed in a bin alone by itself.
Therefore, 
\begin{equation}
    \expec{\OPT} \leq \frac{n}{2} + \frac{n(1-\alpha_K)}{8} + \frac{1}{2} = \frac{(5-\alpha_K) n}{8} + \frac12
\end{equation}

We now proceed to lower bound $\expec{\Alg}$.
Since $\alpha_K \le 1$, we can verify that
\begin{align*}
    \beta = \frac{15+\alpha_K}{40-4\alpha_K} \le \frac{3+\alpha_K}{8}.
\end{align*}
From \eqref{eq:U-first-phase} and the assumption $B\le \beta n$ we get
\[
U = 2B-\frac{n}{2}
\le \left(2\beta-\frac{1}{2}\right)n
\le \frac{(1+\alpha_K)n}{4}
= \expec{N^A_{-}}.
\]
Hence the algorithm has at most $U$ singleton bins available to absorb second-phase items from
$\left(\frac{1}{2},\frac{1}{2}+\epsilon\right]$. Consequently, at least $(N_{-}^A - U)_+$ of those items must
open new bins and cannot be paired with anything else, and all $N^A_{+}$ items from $\left(\frac{1}{2}+\epsilon,1\right)$ also open new bins and similarly cannot be paired with anything else. 
Thus, 
\begin{equation}
    \Alg \geq B + N^{A}_{+} + \left(N_{-}^A - U\right)_{+} 
\end{equation}
Taking expectations on both sides, we get
\[
\mathbb{E}[\Alg]
\geq B + \expec{N_+^A} + \expec{\left(N_{-}^A - U\right)_{+}}
\]
Since the function \(x \to (x-U)_{+}\) is convex, we have 
\begin{equation*}
    \expec{\Alg } \geq B + \expec{N_+^A} +\left( \expec{N_{-}^A - U}\right)_{+} = B + \frac{n}{2} - U = n - B
\end{equation*}
as $U=2B-\frac{n}{2}$. Therefore
\begin{align}
    \frac{\mathbb{E}[\Alg]}{\mathbb{E}[\opt]}
\ge \frac{8(1-\beta)}{5-\alpha_K + \frac{4}{n}}  = \frac{10}{10-\alpha_K} - O\left(\frac{1}{n}\right). \label{eq:phophet lb case 1}
\end{align}

\paragraph{Case 2: $B > \beta n$.}
In this case, recall that for every $j\in\{n/2+1,\dots,n\}$ the adversary sets
\[
\mathcal{X}_j = D_B.
\]
Since $D_B$ has no probability mass at $\mu=\frac{1}{2}+\eps$ and is symmetric around $\mu$, if
$N^B_{+}$ denotes the number of second-phase items with size strictly greater than $\frac{1}{2}+\eps$,
then
\begin{equation*}
    N_+^B \sim \operatorname{Bin}\left(\frac{n}{2}, \frac{1}{2}\right)
\end{equation*}
and therefore
\[
\expec{N^B_{+}} = \frac{n}{4}.
\]
If $N^B_{-}$ denotes the number of second-phase items with size in
$\left(\frac{1}{2},\frac{1}{2}+\eps\right]$, then $N^B_{-}=\frac{n}{2}-N^B_{+}$. 
Thus, the input consists of
\begin{align*}
    \text{First phase:}&\quad \frac{n}{2}  \text{ items of size } \frac{1}{2}-\epsilon\\
    \text{Second phase:}&\quad
        \begin{cases}
            N_{-}^B & \text{items of size in } \left(\frac{1}{2},\frac{1}{2}+\epsilon\right],\\[2mm]
            N^B_{+} & \text{items of size in } \left(\frac{1}{2}+\epsilon,1\right).
        \end{cases}
\end{align*}
Exactly as above, the optimal packing uses
\begin{equation*}
    \OPT = N_{-}^B + \left\lceil\frac{n/2 - N_{-}^{B}}{2}\right\rceil + N^B_{+}
    \leq  \frac{n}{2} + \frac{N_{B}^{+}}{2} + \frac12.
\end{equation*}
Taking expectations and using $\expec{N^B_{+}}=\frac{n}{4}$, we get
\begin{equation*}
    \expec{\OPT} \leq \frac{5n}{8} + \frac12.
\end{equation*}

We now lower bound $\expec{\Alg}$. Every item from $\left(\frac{1}{2}+\epsilon,1\right)$ must open a
new bin, regardless of how the first phase was packed. Hence,
\[
\Alg \ge B + N^B_{+}.
\]
Taking expectations on both sides gives
\[
\expec{\Alg} \ge B + \expec{N^B_{+}} = B + \frac{n}{4} \ge \beta n+\frac{n}{4},
\]
and so
\begin{align}
\frac{\mathbb{E}[\Alg]}{\mathbb{E}[\opt]}
\ge \frac{8\beta+2}{5 +\tfrac{4}{n}} = \frac{10}{10-\alpha_K} - O\left(\frac{1}{n}\right).\label{eq:phophet lb case 2}
\end{align}
This ends the case analysis.
Observing \cref{eq:phophet lb case 1,eq:phophet lb case 2}, we obtain the following lemma.
\begin{lemma}
    Any algorithm for prophet bin packing with access to $K$ moments from each input distribution incurs an asymptotic competitive ratio of at least $\frac{10}{10-\alpha_K}  - O\left(\tfrac{1}{n}\right)$ which is (asymptotically) $1+\Omega\left(\frac{1}{K}\right)$ in the case when \(K = o(n)\).
\end{lemma}

    \begin{remark}
        The same arguments can be extended to show that even randomized algorithms must suffer a competitive ratio of at least $1+\Omega\left(\frac 1K\right)$.
        This is because after the first phase, one of cases $B\le \beta n$ and $B>\beta n$ must occur with at least $1/2$ probability.
        Say $\prob{B\le \beta n}\ge 1/2$.
        Then, the adversary sends all items from distribution $D_A$ in the second phase.
        On the other hand, if $\prob{B> \beta n}\ge 1/2$, the adversary chooses $D_B$ for the second phase.
    \end{remark}

\subsection{Construction of the Moment-Matching Distributions}
\label{sec: MM Distributions - Construction}
We now construct the distributions promised by Lemma~\ref{lem:adversarial-distribution}.
It is conceptually cleaner to first build two symmetric distributions $P$ and $Q$ centered at $0$,
and then obtain $D_A$ and $D_B$ by shifting them by $\mu=\frac{1}{2}+\epsilon$.

We recall a basic, well-known result about Vandermonde matrices.
\begin{proposition}[\cite{vandermonde}]
    \label{prop:vandermonde}
    Consider the Vandermonde matrix
    \[
            V =
        \begin{pmatrix}
        1 & 1 & \dots & 1 \\
        x_1 & x_2 & \dots & x_{m+1} \\
        \vdots & \vdots & & \vdots \\
        x_1^m & x_2^m & \dots & x_{m+1}^m
        \end{pmatrix}.
    \]
The $(i,j)$-th element of its inverse, i.e., $(V^{-1})_{i,j}$, is given by the coefficient of $x^{j-1}$ in the following Lagrange basis polynomial
\begin{align*}
    L_{i}(x) = \prod_{\substack{1\le s\le m+1\\s\ne i}}\frac{x-x_s}{x_i-x_s}.
\end{align*}
\end{proposition}



With the help of the above proposition, we are now ready to prove our main lemma.
\begin{proof}[Proof of Lemma~\ref{lem:adversarial-distribution}]
Without loss of generality, let us assume that $K$ is an odd multiple of $2$.
(If not, there must exist $K'\in\{K+1,K+2,K+3\}$ that is an odd multiple of $2$; hence we can match $K'$ moments instead of $K$.)
In particular, let $K=2m$ where $m$ is odd.
Define
\[
    \lambda = \frac{\epsilon}{2(m+1)}.
\]
The supports of the distributions $P$ and $Q$ which we respectively denote by $\mathcal S_P,\mathcal S_Q$ will be given by
\[
    \mathcal{S}_P = \{0,\pm \lambda,\pm 2\lambda,\dots,\pm (m+1)\lambda\},
    \qquad
    \mathcal{S}_Q = \{\pm \lambda,\pm 2\lambda,\dots,\pm m\lambda\}.
\]
The value of $\lambda$ implies that minimum and maximum values in $\mathcal S_P$ are $-\frac{\eps}{2},\frac{\eps}{2}$ respectively.
Hence, when we finally shift the distribution $P$ by $\mu = \frac12+\eps$ to obtain $D_A$, we notice that the support of $D_A$ will be contained in $(1/2,1]$.
Similarly, we can also show that the support of $D_B$ will be contained in $(1/2,1]$ as well.
This shows point 1 of \cref{lem:adversarial-distribution}.

We require $P,Q$ to be symmetric around $0$. Hence we impose,
\begin{align*}
    &p_i\coloneqq\prob{X=i\lambda} =\prob{X=-i\lambda}\quad\quad i\in\{1,2,\dots,m+1\},\\
    &q_j\coloneqq\prob{Y=j\lambda} = \prob{Y=-j\lambda}\quad\quad j\in\{1,2,\dots,m\}.
\end{align*}
Further, we require $P$ to have a mass of $\alpha_K$ at $0$. 
Together with the symmetry constraints to hold, we impose
\[
p_0=\alpha_K,
\qquad
\sum_{i=1}^{m+1} p_i = \frac{1-\alpha_K}{2},
\qquad
\sum_{j=1}^{m} q_j = \frac{1}{2}.
\]
We choose
\[
q_j=\frac{1}{2m}
\qquad \text{for every } j\in\{1,\dots,m\}.
\]

Because of symmetry, all odd moments of $P$ and $Q$ are zero.
Thus it suffices to match their even moments, i.e.,
\[
\sum_{i=1}^{m+1} p_i\, (i\lambda)^{2t}
=
\sum_{j=1}^{m} q_j\, (j\lambda)^{2t},
\qquad t=1,\dots,m.
\]
We cancel $\lambda^{2t}$ on both sides and impose the mass constraint $\sum_{i=1}^{m+1}p_i=(1-\alpha_K)/2$
and obtain the linear system given by
\begin{align}
    V 
    \begin{bmatrix}
    p_1 \\
    p_2 \\
    p_3\\
    \vdots \\
    p_{m+1}
    \end{bmatrix}\coloneqq \begin{bmatrix}
    1 & 1 & \cdots & 1 \\
    1^2 & 2^2  & \cdots & (m+1)^2 \\
    {(1^2)}^2 & {(2^2)}^2  & \cdots & ((m+1)^2)^2 \\
    \vdots  & \vdots & \ddots & \vdots \\
    {(1^2)}^m & {(2^2)}^m  & \cdots & ((m+1)^2)^m \\
    \end{bmatrix}
    \begin{bmatrix}
    p_1 \\
    p_2 \\
    p_3\\
    \vdots \\
    p_{m+1}
    \end{bmatrix}
    =
    \begin{bmatrix}
    \frac{1-\alpha_K}{2} \\
    \sum_{j=1}^{m} q_j\, j^{2} \\
    \vdots \\
    \sum_{j=1}^{m} q_j\, j^{2m}
    \end{bmatrix}.
    \label{eq:vandermonde-lineq}
\end{align}
Our revised goal now would be to find an $\alpha_K\in(0,1)$ such that each $p_i\:(i\in[m+1])$ is at least $0$.
(The condition that each $p_i\le 1$ will be taken care of by the first equation in the system.)
It can be easily seen that when $\alpha_K=0$ in the linear system given by \cref{eq:vandermonde-lineq},
then the system's unique solution is given by
\begin{align*}
    p_i(0)=\frac{1}{2m}\quad \text{for } i=1,\dots,m,
\qquad
p_{m+1}(0)=0.
\end{align*}
Consequently, for an arbitrary $\alpha_K$, the solution to \cref{eq:vandermonde-lineq} is given by
\begin{align}
    \begin{bmatrix}
    p_1 \\
    p_2 \\
    \vdots \\
    p_{m+1}
    \end{bmatrix} &= V^{-1}\begin{bmatrix}
    \frac{1}{2} \\
    \sum_{j=1}^{m} q_j\, j^{2} \\
    \vdots \\
    \sum_{j=1}^{m} q_j\, j^{2m}
    \end{bmatrix} - V^{-1}\begin{bmatrix}
    \frac{\alpha_K}{2} \\
    0 \\
    \vdots \\
    0
    \end{bmatrix}\nonumber\\
    & = \begin{bmatrix}
    p_1(0) \\
    p_2(0) \\
    \vdots \\
    p_m(0)\\
    p_{m+1}(0)
    \end{bmatrix} - \frac{\alpha_K}{2}V^{-1}\begin{bmatrix}
    1 \\
    0 \\
    \vdots \\
    0\\
    0
    \end{bmatrix}\nonumber\\
    & = \begin{bmatrix}
    1/(2m) \\
    1/(2m) \\
    \vdots \\
    1/(2m) \\
    0
    \end{bmatrix} 
    - \frac{\alpha_K}{2}V^{-1}
    \begin{bmatrix}
    1 \\
    0 \\
    \vdots \\
    0\\
    0
    \end{bmatrix}.\label{eq:p in vandermonde}
\end{align}



Let $c_i\:(i\in[m+1])$ denote the $i\Th$ element in the vector $V^{-1}[1,0,\dots,0]^\top$.
Hence $c_i$ is nothing but the $(i,1)$-th element in $V^{-1}$.
So, by \cref{prop:vandermonde}, we can infer that
$c_i$ is  the constant term in the polynomial given by
\[
L_i(x)=\prod_{\substack{1\le s\le m+1\\ s\neq i}}
\frac{x-s^2}{i^2-s^2}.
\]
The constant term in a polynomial is nothing but its value evaluated at $0$. Hence,
\[
c_i=L_i(0)=\prod_{\substack{1\le s\le m+1\\ s\neq i}}
\frac{-s^2}{i^2-s^2}.
\]

We now compute this product explicitly. First,
\[
\prod_{\substack{1\le s\le m+1\\ s\neq i}} (-s^2)
=
(-1)^m \frac{((m+1)!)^2}{i^2}.
\]
Next,
\[
\prod_{\substack{1\le s\le m+1\\ s\neq i}} (i^2-s^2)
=
\prod_{s\neq i}(i-s)(i+s).
\]
We compute the two factors separately:
\[
\prod_{s\neq i}(i-s)
=
(-1)^{m+1-i}(i-1)!(m+1-i)!,
\]
and
\[
\prod_{s\neq i}(i+s)
=
\frac{(m+1+i)!}{i!\,(2i)}.
\]
Therefore
\[
\prod_{s\neq i}(i^2-s^2)
=
(-1)^{m+1-i}(i-1)!(m+1-i)!
\cdot
\frac{(m+1+i)!}{i!\,(2i)}.
\]
Combining numerator and denominator and simplifying, we obtain
\[
c_i
=
(-1)^{i-1}
\frac{2((m+1)!)^2}{(m+1-i)!(m+1+i)!}.
\]

In particular, for $i=1$,
\[
c_1
=
\frac{2((m+1)!)^2}{m!(m+2)!}
=
\frac{2(m+1)}{m+2}.
\]
Further, it can also be inferred that $\abs{c_1}\ge \abs{c_2}\ge\dots\ge \abs{c_{m+1}}$.
Recall from \cref{eq:p in vandermonde} that
\[
p_i=\frac{1}{2m}-\frac{\alpha_K}{2}c_i
\qquad\text{for } i=1,\dots,m,\qquad\text{ and }\qquad p_{m+1} = -\frac{\alpha_K}{2}c_{m+1}. 
\]
We now complete the proof by showing that choosing $$\alpha_K = \frac{1}{mc_1}$$ implies that each $p_i\:(i\in[m+1])$ is non-negative.
The fact that $m$ is odd implies that $c_{m+1} < 0$ and hence $p_{m+1} > 0$.
For each $i\in[m]$,
\begin{align*}
    p_i = \frac{1}{2m} - \frac{\alpha_K}{2}c_i = \frac{1}{2m} \left(1-\frac{c_i}{c_1}\right) \ge 0.
\end{align*}
This completes the proof of points 1--4 in \cref{lem:adversarial-distribution}.
To show point 5, note that by construction, $Q(\{0\}) = 0$ and hence $D_B(\{\mu\}) = 0$.
Further, $$\alpha_K = \frac{m+2}{2m(m+1)} > \frac{1}{2m} = \frac{1}{K}.$$
\end{proof}

\subsection{Extension to Super-Constant Moments}

In this section, we show that even having access to super-constant number of moments is not enough the match the performance of our algorithm which works with just 1 sample from each distribution. 

\begin{theorem}
    Fix a constant \( 0 < \epsilon < 1
    \). For the prophet bin packing problem, no algorithm can obtain a guarantee of 
    \(\expec{\OPT(I)} + o \left(\expec{\OPT(I)}^{1-\epsilon}\right)\) even with access to super-constant number of moments, i.e., \(\Theta \left(\expec{\OPT(I)}\right)^{\epsilon}\) moments from each distribution.
\end{theorem}

\begin{proof}
    We use the same construction as described in \cref{lem:adversarial-distribution} and the guarantee in Theorem \ref{thm:prophet-lb}
    with \(K = \left\lceil \expec{\OPT(I)}^{\epsilon}\right\rceil {= O\left(n^{\epsilon}\right) = o(n)}\) for \(\epsilon < 1\). 
\end{proof} 

If we set \(\epsilon\) to be \(\tfrac{1}{40} - \gamma\), the above result shows us that it is not enough for us to know super-constant moments of each distribution to get a guarantee of  \(\expec{\OPT(I)} + o \left(\expec{\OPT(I)}^{39/40 + \gamma}\right)\)
for any constant \(\gamma \in (0, \frac{1}{40})\). In contrast,
our prophet bin packing results says
it suffices us to have one sample from each distribution to obtain a guarantee of  \(\expec{\OPT} + O \left(\expec{\OPT}^{39/40}\right)\).


\section{\texorpdfstring{Algorithm for the AOS Model}{Algorithm for the p-Sample model}}
\label{appsec:aos}

Let us first recapitulate the algorithm for the AOS model. 

\subsection{Algorithm}
Let $S$ denote the given random sample of $pn$ items, for $p = \Omega(\vol(I)^{-1/20})$.
We construct a proxy instance $S'$ by taking $1/p$ copies of $S$. We set the parameters
$\delta = \left(\frac{p}{\vol(S)}\right)^{1/10}$, and $k = 1/\delta^2$,
and invoke the subroutine \textsc{Learn-and-Execute}$(S', \delta, k)$ to process the input.

We will work with the following definition of $\delta$ since $\vol(S)$ is concentrated around $\expec{\vol(S)}$:
$\delta = \vol(I)^{-1/10}$.


\subsection{Analysis}
Now we will prove \Cref{thm:aosupper}.
Note that, similar to the Prophet model, the total number of bins used by our algorithm can be broken into three components:
\begin{enumerate}
    \item The number of bins used for the blueprint packing.
    \item The extra number of bins opened by small items.
    \item The extra number of bins opened by large items.
\end{enumerate}


By construction, if we were to use the algorithm by Karmarkar and Karp \cite{KarmarkarK82}, the number of bins used for the blueprint packing is at most
\begin{align}
    \opt(S')+O\left(\log^2\opt(S')\right).\label{eq:blueprint-psample}
\end{align}

Next, we will analyze the number of extra bins.
 First, we prove a few concentration bounds in \Cref{subs:aos:conc} and relate $\opt(S')$ and $\opt(I)$ in  \Cref{subs:aos:conc2}.
Then in \Cref{subs:aos:small} we show the extra bins due to small items are negligible.
The analysis for extra bins for large items is done in two cases: when they are insignificant (\Cref{subs:aos:largein}) and when they are significant (\Cref{subs:aos:largesig}).
Finally, in \Cref{subs:aos:cr} we conclude by handling the low probability events.

\subsubsection{Some Concentration Bounds}
\label{subs:aos:conc}
We first show a few concentration bounds that will be useful in the analysis.

\begin{lemma}
    \label{lem:conc-vol-sample}
    With probability at least $1-2\exp(-\frac{3p}{8}\opt(I)^{1/3})$, we have 
    \begin{align*}
        \abs{\vol(S) - p\cdot\vol(I)} \le p\opt(I)^{2/3}.
    \end{align*}
\end{lemma}
\begin{proof}
    Use Bernstein's inequality for sampling without replacement.
    We obtain
    \begin{align*}
        \prob{\abs{\frac{1}{pn}\vol(S)-\frac 1n\vol(I)}\ge \frac{\opt(I)^{2/3}}{n}}&\le 2\exp\left(-\frac{pn\opt(I)^{4/3}\frac{1}{n^2}}{\frac2n\vol(I)+\frac{2}{3n} \opt(I)^{2/3}}\right)\\
        &\le 2\exp\left(-\frac{3p}{8}\opt(I)^{1/3}\right),
    \end{align*}
    where in the last inequality, we used the fact that $\opt(I)\ge \vol(I)$.
\end{proof}
Due to this lemma, we infer that $\vol(S)/p$ is almost equal to $\vol(I)$.
Hence, we often work with the following, almost equivalent, definition of $\delta$.
\begin{align*}
    \delta = \frac{1}{\vol(I)^{1/10}}.
\end{align*}
Let $S_S$ denote the set of small items in the sample.
Using arguments similar to the above lemma, we infer the following corollary.
\begin{corollary}
    \label{cor:conc-small-sample}
    With probability at least $1-2\exp(-\frac{3p}{8}\opt(I)^{1/3})$, we have 
    \begin{align*}
        \abs{\vol(S_S) - p\cdot\vol(I_S)} \le p\opt(I)^{2/3}.
    \end{align*}
\end{corollary}

\subsubsection{Relating OPTs of Sample and Input}
\label{subs:aos:conc2}
Here, we prove the following key lemma.
\begin{restatable}{lemma}{concofopt}
    \label{lem:opt-close}
        Fix a $\delta\in(0,1)$ and integer $k>0$.
        Let $S$ be some $p$ fraction of items sampled uniformly randomly without replacement from an input set $I$. 
    We have with probability at least $1-4k\exp\left(-\frac{3p\delta}{8}\opt(I)^{1/3}\right)$ that
    \begin{align*}
        \opt(S)\le p\left(1+\frac{3}{k\delta}+2\delta\right)\opt(I)+3kp\opt(I)^{2/3}+2k.
    \end{align*}
\end{restatable}

First, we need the concept of \emph{configurations}, a notion ubiquitous in bin packing literature.
Informally speaking, a configuration is just a feasible way of packing items in a bin. Formally,
let $J$ be an arbitrary input set and suppose there are $d$ distinct sizes of items in $J$.
Arbitrarily order these size classes and let $n_t$ (resp. $s_t$) denote the number of items (resp. size of each item) in the $t\Th$ size class.
A configuration is nothing but a non-negative integer vector $(x_1,\dots,x_d)$ such that each $x_t\le n_t$ and such that $\sum_{t\in[d]}s_tx_t \le 1$.

We now proceed to prove the lemma.
Recall that $I_L$ denotes the set of large items $(>\delta)$ and $I_S$ denotes the set of small items $(\le \delta)$ in $I$.
Define $n_L\coloneqq \abs{I_L}$.
Similarly, $S_L,S_S$, respectively, denote the set of large and small items in $S$.

We first apply linear grouping on $I_L$ into $k$ groups and obtain groups $G_1,\dots,G_k$ as well as the rounded up instance $\hat{I_L}$.
We then compute a packing of $\hat{I_L}$ into at most $\opt(\hat{I_L})+k$ number of bins such that the
number of distinct configurations in the packing is at most $k$. This construction is as follows:
Let $\mathcal C$ denote the set of all configurations of items in $\hat{I_L}$.
Note that there are at most $k$ distinct size classes in $\hat{I_L}$; let $n_t$ denote the number of items of the $t\Th$ size class.
The configuration LP of the set $\hat{I_L}$ can be written as
\begin{align*}
    \min\quad &\sum_{C\in \mathcal C} x_C&\\
    \text{s. t.} \quad& \sum_{C\in\mathcal C: t\in C} a_{t,C} x_C \ge n_t&\text{ for each size class } t\\
                    & x_C \ge 0&\text{ for each configuration }C.
\end{align*}
In the constraint above, $a_{t,C}$ denotes the number of copies of items of size class $t$ in configuration $C$.
Since the number of constraints (excluding the non-negativity constraints) is at most $k$,
it follows that there exists an optimal solution to the above LP with at most $k$ non-zero coordinates.
Let the set of configurations corresponding to these non-zero coordinates be $\mathcal C'=\{C_1,\dots,C_{k'}\}$, with $k'\le k$.
We can then obtain an integral packing by rounding up each $x_C\:(C\in \mathcal C')$ to $\ceil{x_C}$.
We then obtain that the number of bins in this packing is at most
\begin{align*}
    \sum_{C\in\mathcal C'}\ceil{x_C} \le k'+\sum_{C\in\mathcal C'}x_C \le \mathrm{LP}^*+k \le \opt(\hat{I_L})+k,
\end{align*}
where $\mathrm{LP}^*$ denotes the optimal value of the configuration LP.

For each of the configurations $C_1,\dots,C_{k'}$,
let the respective number of bins in the obtained packing be $m_1,\dots,m_{k'}$.
(So, we have $m_1+\dots+m_{k'} \le \opt(\hat{I_L})+k$.)

We create a blueprint for packing $S$ by taking $\ceil{p\cdot m_\ell}$ copies of configuration $C_\ell$ for every $\ell\in[k']$.
Note that the size of the blueprint is then at most
\begin{align*}
    \sum_{\ell=1}^{k'} \ceil{p\cdot m_\ell} \le k+p\sum_{\ell=1}^{k'} m_\ell \le p\opt(\hat{I_L})+2k.
\end{align*}
Note that in this blueprint, there are at least $p\frac{n_L}{k}$ items from each group $G_j\:(j\in[k])$.
We say that a large item in $S_L$ belongs to group $j$ if its size lies in the interval $(\max(G_{j-1}),\max(G_j)]$.
Let $s_j$ denote the number of items in sample belonging to group $j$.
We have the following claim on $s_j$.
\begin{claim}
\label{claim: e.4}
    Fix a group $j$. We have with probability at least $1-2\exp(-\frac{3p\delta}{8}\opt(I)^{1/3})$
    \begin{align*}
        \abs{s_j - p\frac{n_L}{k}} \le p\opt(I)^{2/3}.
    \end{align*}
\end{claim}
\begin{proof}
    By using Bernstein's inequality for sampling without replacement, 
    \begin{align*}
        \prob{\abs{\frac{1}{np}s_j-\frac 1n\left(\frac{n_L}{k}\right)} \ge \frac{\opt(I)^{2/3}}{n}} &\le 2\exp\left(-\frac{np\frac{\opt(I)^{4/3}}{n^2}}{2\frac{n_L}{nk}+\frac23 \frac{\opt(I)^{2/3}}{n}}\right)\\
                                                            &\le 2\exp\left(-\frac{3p\delta}{8}\opt(I)^{1/3}\right),
    \end{align*}
    where the last inequality follows from the facts that $\opt(I) \ge \delta n_L$ and $\opt(I)^{2/3} \le \opt(I)/\delta$.
    Hence we obtain
    \begin{align*}
        \prob{\abs{s_j-p\frac{n_L}{k}} \ge p\opt(I)^{2/3}} \le 2\exp\left(-\frac{3p\delta}{8}\opt(I)^{1/3}\right),
    \end{align*}
    and this completes the proof.
\end{proof}
We now describe our procedure to pack $S$. First, we pack $S_L$  greedily by packing an item of group $j$ in place of a blueprint item from group $j$ opening a new bin if necessary.
The items of $S_S$  are packed greedily using Next-Fit on top of the packing of $S_L$ opening a new bin if necessary.

The number of extra bins opened by large items, from \cref{claim: e.4}, is at most $kp\opt(I)^{2/3}$ with probability at least $1-2k\exp\left(-\frac{3p\delta}{8}\opt(I)^{1/3}\right)$.
If the small items do not open any new bins, then we have
\begin{align*}
    \opt(S) &\le p\opt(\hat{I_L})+2k+ kp\opt(I)^{2/3}\\
            &\le p\left(1+\frac{1}{k\delta}\right)\opt(I_L)+kp\opt(I)^{2/3}+2k\tag{property of linear grouping}\\
            &\le p\left(1+\frac{1}{k\delta}\right)\opt(I)+kp\opt(I)^{2/3}+2k
\end{align*}
with probability at least $1-2k\exp\left(-\frac{3p\delta}{8}\opt(I)^{1/3}\right)$.
On the other hand, if the small items open new bins, then every bin (with at most one exception) must be filled to a volume of at least $1-\delta$.
Hence
\begin{align*}
    \opt(S) &\le \frac{\vol(S)}{1-\delta}+1\\
            &\le (1+2\delta)p\cdot \vol(I)+2p\opt(I)^{2/3} \tag{by \cref{lem:conc-vol-sample}}\\
            &\le (1+2\delta)p\opt(I)+2p\opt(I)^{2/3}.
\end{align*}
Combining the two cases, we obtain 
\begin{align*}
    \opt(S) &\le p\left(1+\frac{1}{k\delta}\right)(1+2\delta)\opt(I)+3kp\opt(I)^{2/3}+2k\\
            &\le p\left(1+\frac{3}{k\delta}+2\delta\right)\opt(I)+3kp\opt(I)^{2/3}+2k.
\end{align*}
This completes the proof.

\subsubsection{Extra Bins Opened by Small Items}
\label{subs:aos:small}
We now upper bound the number of extra bins opened by small items, and show that it is a negligible number.
The argument follows a similar template as in the prophet setting. 
\begin{lemma}
    \label{lem:extra-bins-small-psample}
    With probability at least $1-4\exp\left(-\frac{3p}{8}\opt(I)^{1/3}\right)$,
    the number of extra bins opened by small items is at most
    \begin{align}
        b_{\new} \le \frac{7\delta}{p}\opt(S)+2 \opt(I)^{2/3}.\label{eq:simplified-optS}
    \end{align}
\end{lemma}
\begin{proof}
    If we do not use any extra bins for small items, then the lemma is trivial. So consider otherwise.
    Recall that we only utilize the $\mathbb S$-slots that are of volume at least $2\delta$ and discard the others.
    As a result, the effective volume of the $\mathbb S$-slots available for packing the small items is at least
    \begin{align}
        V&\coloneqq\frac1p\vol(S_S) - 2\delta(\text{number of bins in blueprint})\nonumber\\
         &\ge\frac 1p\vol(S_S) - \frac 2p \delta\opt(S) - O\left(\delta \log^2\left(\frac 1p\opt(S)\right)\right)\label{eq:space-s-slots}.
    \end{align}
    Let $b_{\old}$ denote the number of these $\mathbb S$-slots in the blueprint packing.
    Let $b_{\new}$ denote the number of newly opened $\mathbb S$-slots.
    Each newly opened $\mathbb S$-slot has unit volume.
    The total volume of all the $\mathbb S$-slots is at least $V+b_{\new}$.
    On the other hand, in each of these $\mathbb S$-slots (with one possible exception), at most $\delta$ space will be wasted.
    Hence, we have
    \begin{align}
        \vol(I_S) &\ge V+b_{\new}-(b_{\new}+b_{\old})\delta-1\nonumber\tag{by \cref{eq:space-s-slots}}\\
                &\ge\frac 1p\vol(S_S) - \frac 2p\delta\opt(S) -b_{\old}\delta+b_{\new}(1-\delta)-O\left(\delta \log^2\left(\frac 1p\opt(S)\right)\right).\label{eq:s-slots-2}
    \end{align}
    By \cref{cor:conc-small-sample}, we have with probability at least $1-2\exp(-\frac{3p}{8}\opt(I)^{1/3})$ that
    \begin{align*}
        \vol(I_S) - \frac{1}{p}\vol(S_S) \le \opt(I)^{2/3}.
    \end{align*}
    On the other hand, $b_{\old}$ can be simply upper bounded by the size of the blueprint packing:
    \begin{align*}
        b_{\old} \le  \frac 1p\opt(S)+O\left(\log^2\left(\frac 1p\opt(S)\right)\right).
    \end{align*}
    Substituting these two bounds in \cref{eq:s-slots-2}, we obtain that
    \begin{align*}
        b_{\new} &\le \frac{6\delta}{p}\opt(S)+2 \opt(I)^{2/3}+O\left(\delta\log^2\left(\frac1p\opt(S)\right)\right),\\
        &\leq \frac{7\delta}{p}\opt(S)+2\opt(I)^{2/3}
    \end{align*}
    with probability at least $1-2\exp(-\frac{3p}{8}\opt(I)^{1/3})$. This completes the proof.
\end{proof}
Therefore, from \cref{eq:blueprint-psample} and \cref{lem:extra-bins-small-psample}, the number of bins for the blueprint, as well as for packing the extra small items, is at most
\begin{align}
    \left(\frac 1p+\frac{7\delta}{p}\right)\opt(S)+ 2\opt(I)^{2/3}+O\left(\log^2\left(\frac1p\opt(S)\right)\right),\label{eq:blueprint+small-sample}
\end{align}
with probability at least $1-4\exp\left(-\frac{3p}{8}\opt(I)^{1/3}\right)$.

\begin{lemma}
    \label{lem:blueprint+small-sample}
    With probability at least $1-6k\exp\left(-\frac{3p\delta}{8}\opt(I)^{1/3}\right)$, the number of bins required by the blueprint as well as the small items is at most
    \begin{align*}
        (1+47\delta)\opt(I) + 13k\opt(I)^{2/3}.
    \end{align*}
\end{lemma}
\begin{proof}
    Substituting $k = 1/\delta^2$ and $p \ge 1/\opt(I)^{1/20}$ in \cref{lem:opt-close}, we obtain
    \begin{align*}
        \opt(S)\le p(1+5\delta)\opt(I)+5kp\opt(I)^{2/3},
    \end{align*}
    with probability at least $1-4k\exp\left(-\frac{3p\delta}{8}\opt(I)^{1/3}\right)$.
    Substituting this upper bound on $\opt(S)$ in \cref{eq:blueprint+small-sample} and observing that $\log^2\left(\frac1p\opt(S)\right) \le \opt(I)^{2/3}$, we get the lemma.
\end{proof}

We are left with bounding the number of extra bins opened by large items.
We split this task into two parts: (1) when large items are an insignificant part of the input (2) when large items are significant.
The first task turns out to be easier.
\subsubsection{Extra Bins when Large Items are Insignificant}
\label{subs:aos:largein}
We consider the case when the number of large items is only a small part of the input:
when $n_L \le \delta \vol(I)$.
\begin{lemma}
    \label{lem:psample small large}
    Suppose $n_L \le \delta \vol(I)$.
    Then, with probability at least $1-\exp\left(-\frac 38\opt(I)^{1/6}\right)$, the number of bins used to pack the input $I$ is at most
    \begin{align*}
        \opt(I)+61\opt(I)^{9/10}.
    \end{align*}
\end{lemma}
\begin{proof}
    In this case, we simply bound the number of extra bins opened by large items by
    \begin{align*}
        n_L \le \delta\vol(I)\le \delta \opt(I).
    \end{align*}
    Combining this with \cref{lem:blueprint+small-sample}, the total number of bins used by our algorithm in this case is at most
    \begin{align*}
        (1+48\delta)\opt(I) + 13k\opt(I)^{2/3} &\le (1+48\delta)\opt(I)+13\opt(I)^{13/15}\tag{since $k=1/\delta^2 = \vol(I)^{1/5} \le \opt(I)^{1/5}$}\\
                    &\le \opt(I)+61\opt(I)^{9/10},
    \end{align*}
    with probability at least 
    \begin{align*}
        1-6k\exp\left(-\frac{3p\delta}{8}\opt(I)^{1/3}\right) &\ge 1-6\opt(I)^{1/5}\exp\left(-\frac{3}{8}\opt(I)^{11/60}\right)\tag{as $p\ge \opt(I)^{-1/20}$ and $\delta = \vol(I)^{-1/10}$}\\
                            &\ge 1-\exp\left(-\frac 38\opt(I)^{1/6}\right)\tag{for large enough $\opt(I)$},
    \end{align*}
    thus completing the proof.
\end{proof}
\subsubsection{Extra Bins when Large Items are Significant}
\label{subs:aos:largesig}
We now consider the case when $n_L > \delta \vol(I)$.

This case is intricate, however, simpler than the corresponding case in the prophet model, as we can do a direct analysis without going via distributional linear grouping. 

For simplicity, we assume that all the large items in the input have distinct sizes.
This assumption can be gotten rid off in a similar way by working with super-groups as done in \cref{sec:atomic-mixtures} in the case of prophet bin packing.

We define $k+1$ real-valued points in $[\delta,1]$ as follows.
Arrange the large items in the input according to increasing order of their sizes.
For $j\in[k]$, we define $y_j$ to be the size of the $(\frac jkn_L)$-th item and $y_0$ is defined as $\delta$.

Further, for each $y_j$, we define two nearby points $y_j^{(\ell)}$ and $y_j^{(u)}$ such that $y_j^{(\ell)} < y_j < y_j^{(u)}$ as:
\begin{align*}
    y_j^{(\ell)}  &= \textrm{size of the }n_L\left(\frac jk-2\theta\right)\textrm{-th item,}\\
    y_j^{(u)}  &= \textrm{size of the }n_L\left(\frac jk+2\theta\right)\textrm{-th item.}
\end{align*}
where
\begin{align*}
    \theta = \left(\frac{\sqrt k}{\sqrt{\opt(I)}}\right).
\end{align*}
Recall that we have $\sqrt k=1/\delta = \Theta(\opt(I)^{1/10})$ which is much smaller than $\sqrt{\opt(I)}$.
Also, note that we need to be careful while defining $y_0^{(\ell)}$ and $y_k^{(u)}$. We set $y_0^{(\ell)} = \delta$ and $y_k^{(u)} = 1$.

    We first show the following simple claim that proves concentration of $s_L$.
    \begin{claim}
        \label{claim:aos-small-intermediate}
        With probability at least $1-2\exp\left(-\frac{1}{5}pk\delta\right)$, we have
        \begin{align*}
            \expec{s_L}-\theta\expec{s_L} \le s_L \le \expec{s_L} + \theta\expec{s_L}.
        \end{align*}
    \end{claim}
    \begin{proof}
        Let $Z_i$ be the indicator random variable that takes value $1$ if $x_i$, the $i\Th$ item from the sample set is large.
        Note that $\sum_{i=1}^{pn} Z_i = s_L$.
        Applying Bernstein's inequality for sampling without replacement
        \begin{align*}
            \prob{\abs{\sum_{i=1}^{pn}Z_i-p\abs{I_L}}\ge \lambda}\le 2\exp\left(-\frac{\lambda^2}{2\left(p\abs{I_L}+\lambda/3\right)}\right).
        \end{align*}
        Substituting $\lambda = \theta\expec{s_L}=\theta p\abs{I_L}$, we obtain
        \begin{align*}
            \prob{\abs{s_L-\expec{s_L}} \ge \theta\expec{s_L}} &\leq 2\exp\left(-\frac{p^2\theta^2(\abs{I_L})^2}{2\left(p\abs{I_L}+p\theta\abs{I_L}/3\right)}\right)\\
            & \le 2\exp\left(-\frac 37 p\theta^2\abs{I_L}\right)\tag{since $\theta \le 1/2$}\\
            & = 2\exp\left(-\frac37\cdot\frac{pk}{\opt(I)}\times \abs{I_L}\right).
        \end{align*}
        Now, recall we are in the case when $\abs{I_L}\geq  \delta\vol(I)$. Hence 
        \begin{align*}
            \prob{\abs{s_L-\expec{s_L}} \ge \theta\expec{s_L}} &\leq 2\exp\left(-\frac 37\frac{pk}{\opt(I)}\times \abs{I_L}\right)\\
            &\leq 2\exp\left(-\frac37\frac{pk}{\opt(I)}\times \delta\vol(I)\right)\\
            &\leq 2\exp\left(-\frac 15p\delta k\right),
        \end{align*}
        where for the last inequality, we used that $\opt(I)\le 2{\vol(I)}+1\le \frac{15}{7}\vol(I)$.
    \end{proof}

        

After we have performed linear grouping on $S_L$, let us denote $s_j^{\max}$ to be the size of the largest item in the $j\Th$ group.
The following two claims are critical. The first one shows that the linear grouping of $I$ is quite similar to the linear grouping from $S'$. Second claim then shows that the number of input items belonging to any group defined by linear grouping of $S'$ is roughly $n_L/k$. Thus the blueprint packing can accommodate most of the input items.
\begin{claim}
    \label{claim:psample-max-range}
    With probability at least $1- 8\exp\left(-\frac{1}{5}pk\delta\right)$, we have
    \begin{align*}
        s_j^{\max} \in \left(y_j^{(\ell)},y_j^{(u)}\right].
    \end{align*}
\end{claim}
(Since we assume that all large items in $I$ have distinct sizes, the values $y_j,y_j^{(\ell)}, y_j^{(u)}$ are all distinct.)
\begin{proof}
   Let $s_L$ denote the number of large items in the sample set $S$.
   Note that $s_j^{\max}$ is nothing but the size of $(\frac jk s_L)$-th item when the large items in $S$ are arranged in increasing order of their sizes.
   To show the claim, it suffices to show that, with high probability, the number of large items in $S$ with size at most $y_j^{(\ell)}$ is at most $\frac jk s_L$
   and with size at most $y_j^{(u)}$ is at least $\frac jk s_L$. Since $s_L$ itself is a random variable, we deal with $\expec{s_L}$ instead of $s_L$ and then use the fact that $s_L$ is concentrated around $\expec{s_L}$.
   

Let $Z_i^{(\ell)}$ be the indicator random variable that takes value $1$ if $x_i$, the $i\Th$ item from the sample set, is large as well as has size at most $y_j^{(\ell)}$.
    Let $Z^{(\ell)}=\sum_i Z_i^{(\ell)}$.
    (So, $Z^{(\ell)}$ denotes the number of large items from the sample set with size at most $y_j^{(\ell)}$.)
    We have
    \begin{align*}
        \expec{ Z^{(\ell)}} &= p\cdot n_L\left(\frac jk-2\theta\right) = \expec{s_L}\left(\frac jk-2\theta\right).
    \end{align*}
    By Bernstein's inequality with $\lambda = \theta\expec{s_L}$ and $\sum_{i=1}^{pn}\expec{Z_i^{(\ell)}} = \expec{s_L}\left(\frac jk-2\theta\right)$, we obtain
    \begin{align*}
        \prob{\abs{\sum_{i=1}^{pn}Z_i^{(\ell)}-\sum_{i=1}^{pn}\expec{Z_i^{(\ell)}}}\ge \lambda}\le 2\exp\left(-\frac{\lambda^2}{2\left(\sum_{i=1}^{pn}\expec{Z_i^{(\ell)}}+\lambda/3\right)}\right).
    \end{align*}
    Hence, we obtain that,
    \begin{align*}
        \prob{Z^{(\ell)}-\expec{Z^{(\ell)}} \ge \theta\expec{s_L}} &\leq 2\exp\left(-\frac{\theta^2\expec{s_L}^2}{2\left(\expec{s_L}\left(\frac jk-2\theta\right)+\theta\expec{s_L}/3\right)}\right)\\
        & = 2\exp\left(-\frac{\theta^2\expec{s_L}}{2\frac jk - 10\theta/3 }\right)\\
        & \leq 2\exp\left(-\frac{k}{\opt(I)}\times \expec{s_L}\times 1/2\right).
    \end{align*}

    Now, recall we are in the case when $n_L\geq  \delta\vol(I)$. Hence, we get $\expec{s_L}\ge p\cdot n_L\ge p\delta\vol(I)\ge 2p\delta\opt(I)/5$. Thus
    \begin{align*}
        \prob{Z^{(\ell)}-\expec{Z^{(\ell)}} \ge \theta\expec{s_L}} \leq 2\exp\left(-\frac 15p\delta k\right).
    \end{align*}

    Substituting the expression for $\expec{Z^{(\ell)}}$ from above, we obtain
    \begin{align*}
        \prob{Z^{(\ell)} \ge \frac jk \expec{s_L} - \theta\expec{s_L}} \le 2\exp\left(-\frac{1}{5}pk\delta\right).
    \end{align*}
    Similarly, we define $Z^{(u)}$ to be the number of large items in the sample set with size at most $y_j^{(u)}$. 
    Calculating its expectation and using Bernstein's inequality once again, we obtain
    \begin{align*}
        \prob{Z^{(u)} \le \frac jk \expec{s_L} + \theta\expec{s_L}} \le 2\exp\left(-\frac{1}{5}pk\delta\right).
    \end{align*}
    Hence, with probability at least $1- 4\exp\left(-\frac{1}{5}pk\delta\right)$, we obtain that the interval $\left[Z^{(\ell)},Z^{(u)}\right]$ contains the interval $\left[\frac jk \expec{s_L} - \theta\expec{s_L},\frac jk \expec{s_L} + \theta\expec{s_L}\right]$.
    We also know from \cref{claim:aos-small-intermediate} that with probability at least $1- 4\exp\left(-\frac{1}{5}pk\delta\right)$, the interval $\left[\frac jk \expec{s_L} - \theta\expec{s_L},\frac jk \expec{s_L} + \theta\expec{s_L}\right]$ contains $\frac jk s_L$.

    Overall, with probability at least $1- 8\exp\left(-\frac{1}{5}pk\delta\right)$, the interval $\left[Z^{(\ell)},Z^{(u)}\right]$ contains $\frac jk s_L$.

    Since each group has $\frac{1}{k}s_L$ number of items, the maximum item of the $j^{\Th}$ group is contained in the interval $(y_{j}^{(\ell)}, y_{j}^{(u)}]$. 
    This completes the proof.
\end{proof}
\begin{claim}
    \label{claim:lg-bounds}
    Let $n_j$ denote the number of items in input $I$ belonging to group $j$, i.e., whose sizes lie in $\left(s_{j-1}^{\max},s_{j}^{\max}\right]$.
    With probability at least $1- 32\exp\left(-\frac{1}{5}pk\delta\right)$, we have
    \begin{align*}
        \abs{\frac{n_L}{k}-n_j} \le 4n_L\theta.
    \end{align*}
\end{claim}
\begin{proof}
The claim directly follows from \cref{claim:psample-max-range}:
With probability at least $1- 16\exp\left(-\frac{1}{5}pk\delta\right)$, the interval $\left(s_{j-1}^{\max},s_{j}^{\max}\right]$ 
contains $(y_{j-1}^{(u)},y_{j}^{(\ell)}]$ and is contained in $(y_{j-1}^{(\ell)},y_{j}^{(u)}]$.
By definitions of $y_{j-1}^{(u)},y_{j}^{(\ell)}$, the interval $(y_{j-1}^{(u)},y_{j}^{(\ell)}]$ exactly 
contains $n_L(j/k-2\theta)-n_L((j-1)/k+2\theta)$ items from input $I$.
Hence, the number of input items with sizes in $\left(s_{j-1}^{\max},s_{j}^{\max}\right]$ is at least $n_L/k-4n_L\theta$.
Arguing along similar lines, we obtain that number of input items with sizes in $\left(s_{j-1}^{\max},s_{j}^{\max}\right]$ 
is at most $n_L/k+4n_L\theta$, with probability at least $1-32\exp(-\frac15 pk\delta)$.
\end{proof}

    

\begin{lemma}
\label{lem:psample high prob bound large large}
    Suppose $\abs{I_L} \ge \delta\vol(I)$.
    Then, with probability at least  $1-22\exp\left(-\frac 16\opt(I)^{1/20}\right)$, the number of bins used to pack the input $I$ is at most
    \begin{align*}
        \opt(I)+65\opt(I)^{9/10}.
    \end{align*}
\end{lemma}
\begin{proof}
    By \cref{lem:blueprint+small-sample}, the number of bins used by the blueprint as well as the extra bins used for packing small items is at most
    \begin{align*}
        (1+47\delta)\opt(I) + 13k\opt(I)^{2/3},
    \end{align*}
    with probability at least $1-6k\exp\left(-\frac{3p\delta}{8}\opt(I)^{1/3}\right)$.
    
    We are now left with upper bounding the number of bins used by the extra large items.
    Consider a group $j<k$. The number of input items assigned to group $j$ which open new bins is exactly given by $\max(n_j-s_L/(pk),0)$.
    By triangle inequality, this number can be upper bounded as
    \begin{align*}
       \max(n_j-s_L/(pk),0) \le  \abs{n_j-\frac{s_L}{pk}} &\le \abs{n_j-\frac{n_L}{k}}+\abs{\frac{n_L}{k}-\frac{s_L}{pk}}\\
                                                        &\le 4\theta n_L + \frac{\theta n_L}{k} \tag{from \cref{claim:lg-bounds} and \cref{claim:aos-small-intermediate}}\\
                                                        &\le 5\theta n_L,
    \end{align*}
    with probability at least $1-34\exp(-\frac 15 pk\delta)$.
    Hence, the number of extra bins opened by large items in the first $k-1$ groups is at most
    \begin{align*}
        5kn_L\theta = \frac{5k^{3/2}n_L}{\sqrt{\opt(I)}} \le \frac{5k^{3/2}\sqrt{\opt(I)}}{\delta}
    \end{align*}
    and this happens with probability at least $1- 34(k-1)\exp \left(-\frac{1}{5}pk\delta\right) = 1- 34(k-1)\exp\left(-\frac{1}{5}p\delta\opt(I)^{1/5}\right)$.
    Finally, every large item belonging to the last ($k\Th$) group will open a new bin. This number, $n_k$, can be upper bounded as
    \begin{align*}
    n_k \le \frac{n_L}{k} + 4n_L \theta \le \frac{5 n_L}{k} \tag{from \cref{claim:lg-bounds}}
    \end{align*}
    with probability at least $1- 32\exp\left(-\frac{1}{5}pk\delta\right)$.
    Combining all these, the total number of bins required is at most
    \begin{align*}
        (1+47\delta)\opt(I) + 13k\opt(I)^{2/3}+\frac{5k^{3/2}\sqrt{\opt(I)}}{\delta}+\frac{5\opt(I)}{\delta k},
    \end{align*}
    with probability at least $1-38k\exp\left(-\frac{p\delta}{5}\opt(I)^{1/5}\right)$.
    We now substitute $\delta = \vol(I)^{-1/10}$ and $k = 1/\delta^2$ to obtain the simplified upper bound of
    \begin{align*}
        &(1+47\delta)\opt(I) + 13\opt(I)^{13/15}+6\opt(I)^{9/10}+6\opt(I)^{9/10}\\
        \le & \opt(I)+65\opt(I)^{9/10},
    \end{align*}
    with probability at least 
    \begin{align*}
        1-38k\exp\left(-\frac{p\delta}{5}\opt(I)^{1/5}\right) &\ge 1-38\vol(I)^{1/5}\exp\left(-\frac{1}{5}\opt(I)^{1/20}\right)\tag{as $p\ge \opt(I)^{-1/20}$}\\
                            &\ge 1-22\exp\left(-\frac 16\opt(I)^{1/20}\right)\tag{for large enough $\opt(I)$},
    \end{align*}
    thus completing the proof.
\end{proof}

Combining \cref{lem:psample small large} and \cref{lem:psample high prob bound large large}, we obtain our main theorem.
\begin{theorem}
    \label{lem:final psample high prob bound}
    With probability at least $1-22\exp\left(-\frac 16\opt(I)^{1/20}\right)$, the number of bins used to pack input $I$ is at most
    \begin{align*}
        \opt(I)+65\opt(I)^{9/10}.
    \end{align*}
\end{theorem}

\subsubsection{Showing the Competitive Ratio of \Cref{thm:aosupper}}
\label{subs:aos:cr}
To show the final competitive ratio of $1$, we need to calculate the expected number of bins used by our algorithm.
For this, we in turn need to bound the number of bins used by our algorithm in the scenario when the
high probability event given by \cref{lem:final psample high prob bound} does not occur.
\begin{lemma}
\label{lem: universal bound psample}
    The number of bins used by the algorithm is always upper bounded by $\frac{1}{\delta}\opt(I)+1$.
\end{lemma}
\begin{proof}
    This is because every bin (except one) will be filled to volume of at least $\delta$.
\end{proof}

We know that, from \cref{lem:final psample high prob bound}, with probability at least $1-22\exp\left(-\frac{1}{6}\opt(I)^{1/20}\right)$, the number of bins used to pack the input $I$ is at most $\opt(I)+65\opt(I)^{9/10}$. With probability at most $22\exp\left(-\frac{1}{6}\opt(I)^{1/20}\right)$, the number of bins used to pack the input $I$ is at most $\frac{1}{\delta}\opt(I)+1$. Recall we require $p = \Omega(\vol(I)^{-1/20})$.
Hence
\begin{align*}
    \delta = \left(\frac{p}{\vol(S)}\right)^{1/10} \ge \left(\frac{\Omega(\vol(I)^{-1/20})}{\vol(I)}\right)^{1/10} = \Omega\left(\vol(I)^{-21/200}\right).
\end{align*}

Let $E$ be the single event that represents all the good events that need to occur for \cref{lem:final psample high prob bound} to hold.

Putting these two together, if $\Alg$ denotes our algorithm cost, we get
\begin{align*}
    \expec{\Alg} &= \expec{\Alg\mid E}\prob{E} + \expec{\Alg\mid \bar{E}}\prob{\bar{E}}\\
    &\leq (\opt(I)+65\opt(I)^{9/10})\left(1-22\exp\left(-\frac{1}{6}\opt(I)^{1/20}\right)\right) \\&+ O\left(\opt(I)^{221/200}\right)\left(22\exp\left(-\frac{1}{6}\opt(I)^{1/20}\right)\right)\\
    &\leq \opt(I)+66\opt(I)^{9/10}+1\\
    &= \opt(I) + o(\opt(I)).
\end{align*}
This shows that the expected competitive ratio is $1$, concluding the proof of \Cref{thm:aosupper}.
\section{Lower Bounds for the AOS Model}
\label{appsec:aos lower bound}
To complement our positive result for the AOS model, we show that very sparse sampling does not
improve over the classical online lower bounds. The idea is as follows: start from a classical hard
family, pad it with many dummy items of size $0$\footnote{This argument can easily be modified to accommodate nonzero size of dummy items, e.g., by making their sizes \(\tfrac{\epsilon}{2n}\) as it can increase \(\OPT\) by at most 1, which does not make a difference asymptotically}, and observe that when $p$ is too small, the
random sample is overwhelmingly likely to contain only dummy items. Conditioned on that event, the sample
reveals no information about which hard instance is being played, so the AOS algorithm behaves
exactly like an ordinary online algorithm on the underlying classical family.

\begin{theorem}\label{thm:aos-lower-bound-three-halves}
In the AOS model, there exists no deterministic algorithm that
achieves an expected competitive ratio smaller than $3/2$ whenever
\[
    p=o\!\left(\frac{1}{\OPT}\right).
\]
\end{theorem}
Throughout this section, we use \(a \concat b\) to denote the concatenation of the two lists \(a\) and \(b\). The classical hard family that we use is the following.

\begin{proposition}[Yao's Instance, Theorem~2 of~\cite{yao1980new}]\label{prop:yao-classical-three-halves}
Fix $\varepsilon>0$ to be a very small constant and let $m=12k$ for some positive integer $k$. Define
\[
    x = \frac16-2\varepsilon,
    \qquad
    y = \frac13+\varepsilon,
    \qquad
    z = \frac12+\varepsilon.
\]
Let $L_1$ be a sequence of $m$ items of size $x$, let $L_2$ be a sequence of $m$ items of size $y$,
and let $L_3$ be a sequence of $m$ items of size $z$. Then, for every deterministic online
algorithm $\Alg$,
\[
    \max\left\{
    \frac{\Alg(L_1)}{\OPT(L_1)},
    \frac{\Alg(L_1\concat L_2)}{\OPT(L_1\concat L_2)},
    \frac{\Alg(L_1\concat L_2\concat L_3)}{\OPT(L_1\concat L_2\concat L_3)}
    \right\}
    \ge \frac32.
\]
\end{proposition}

Note that ${\OPT(L_1)},{\OPT(L_1\concat L_2)},{\OPT(L_1\concat L_2\concat L_3)}$ are all within constant factors. 
Now we prove \Cref{thm:aos-lower-bound-three-halves}.

\begin{proof}[Proof of \Cref{thm:aos-lower-bound-three-halves}]
For every $m=12k$, define the three classical hard sequences
\[
    I_m^{1} = L_1,
    \qquad
    I_m^{2} = L_1\concat L_2,
    \qquad
    I_m^{3} = L_1\concat L_2\concat L_3,
\]
where $L_1,L_2,L_3$ are as in \Cref{prop:yao-classical-three-halves}. Let $\ell_r m$ denote the
number of items in $I_m^{r}$, where $\ell_1=1$, $\ell_2=2$, and $\ell_3=3$. We now convert these instances into instances for the AOS model as follows. Set
\[
    n = \lceil Cm^2 \rceil.
\]
for a large enough constant \(C > 0\).
For each $r\in\{1,2,3\}$, define the AOS instance
\[
    J_n^{r} \coloneqq I_m^{r} \concat \underbrace{0\concat 0\concat \cdots \concat 0}_{n-\ell_r m\text{ dummy items}}.
\]
Since the dummy items have size $0$, they do not affect the optimum, and therefore
\[
    \OPT\bigl(J_n^{r}\bigr)=\OPT\bigl(I_m^{r}\bigr)
    \qquad \text{for every } r\in\{1,2,3\}.
\]

Fix an arbitrary deterministic algorithm $\Alg_{\mathrm{AOS}}$ for the AOS model. Let
\[
    t_n = \floor{p\,n}
\]
be the sample size on inputs of length $n$. For each $r\in\{1,2,3\}$, let $E_m^{r}$ denote the
event that the random sample on $J_n^{r}$ contains no positive-size item. Since $J_n^{r}$
contains at most $3m$ positive-size items and each fixed item is sampled with marginal probability
$t_n/n$, a union bound gives
\[
    \prob{\bigl(E_m^{r}\bigr)^c}
    \le 3m\cdot \frac{t_n}{n}
    \le 3m\,p.
\]
Hence, whenever $p=o(1/m)$,
\[
    \prob{E_m^{r}}=1-o(1)
    \qquad \text{uniformly over } r\in\{1,2,3\}.
\]

Now condition on the event $E_m^{r}$. On this event, the revealed sample consists only of
dummy items of size $0$. Hence the sample gives $\Alg_{\mathrm{AOS}}$ no information about which
of the three padded instances is being played: in every case, the side information is just an
all-zero sample. Moreover, all positive-size items of $I_m^{r}$ remain to be seen in the testing
phase, and the adversary may present them in exactly the same order as in the original classical
instance $I_m^{r}$, followed by the remaining dummy items.
Therefore, conditioned on $E_m^{r}$, the behavior of $\Alg_{\mathrm{AOS}}$ on $J_n^{r}$ can be
viewed as that of an ordinary deterministic online algorithm on $I_m^{r}$: first expose an
all-zero sample, then feed the items of $I_m^{r}$ in their original order, and copy the packing
decisions of $\Alg_{\mathrm{AOS}}$. Let $\Alg_{\mathrm{on}}$ denote this induced online algorithm.
Since the only items outside $I_m^{r}$ are dummy items of size $0$, they never force the opening of
a new bin \footnote{In the case that dummy item sizes are \(\tfrac{\epsilon}{n}\), that only helps us.}. Consequently, on the event $E_m^{r}$,
\[
    \Alg_{\mathrm{AOS}}\bigl(J_n^{r}\bigr)=\Alg_{\mathrm{on}}\bigl(I_m^{r}\bigr).
\]
In particular, because $\Alg_{\mathrm{on}}$ is a deterministic ordinary online algorithm for the
classical family $\{I_m^1,I_m^2,I_m^3\}$, \Cref{prop:yao-classical-three-halves} yields
\[
    \max_{r\in\{1,2,3\}}
    \frac{\Alg_{\mathrm{on}}\bigl(I_m^{r}\bigr)}{\OPT\bigl(I_m^{r}\bigr)}
    \ge \frac32.
\]
Also, since the number of bins opened is always nonnegative,
\[
    \expec{\Alg_{\mathrm{AOS}}\bigl(J_n^{r}\bigr)}
    \ge
    \prob{E_m^{r}}\,\Alg_{\mathrm{on}}\bigl(I_m^{r}\bigr)
    \qquad \text{for every } r\in\{1,2,3\}.
\]

Dividing by \(\OPT(J_n^{r}) = \OPT (I_{m}^{r})\) on both sides and maximizing over \(r \in \{1,2,3\}\) we have,
\[
    \max_{r\in\{1,2,3\}}
    \frac{\expec{\Alg_{\mathrm{AOS}}\bigl(J_n^{r}\bigr)}}{\OPT\bigl(J_n^{r}\bigr)}
    \ge
    \left(\min_{r\in\{1,2,3\}} \prob{E_m^{r}}\right)
    \cdot
    \max_{r\in\{1,2,3\}}
    \frac{\Alg_{\mathrm{on}}\bigl(I_m^{r}\bigr)}{\OPT\bigl(I_m^{r}\bigr)}.
\]
By \Cref{prop:yao-classical-three-halves}, the second factor is at least $3/2$, while the first
factor is $1-o(1)$ whenever $p=o(1/m)$. Hence
\[
    \limsup_{m\to\infty}
    \max_{r\in\{1,2,3\}}
    \frac{\expec{\Alg_{\mathrm{AOS}}\bigl(J_n^{r}\bigr)}}{\OPT\bigl(J_n^{r}\bigr)}
    \ge \frac32.
\]
This proves a $3/2$ lower bound in the AOS model under the condition $p=o(1/m)$.

It remains only to rewrite this condition in terms of $\OPT$. Since every positive-size item in the
first family has size at least
\[
    x=\frac16-2\varepsilon>0,
\]
and each instance $I_m^{r}$ contains between $m$ and $3m$ such items, we have uniformly over
$r\in\{1,2,3\}$,
\[
    x m
    \le
    \OPT\bigl(I_m^{r}\bigr)
    =
    \OPT\bigl(J_n^{r}\bigr)
    \le 3m.
\]
Thus $\OPT\bigl(J_n^{r}\bigr)=\Theta(m)$ uniformly in $r$, and so the condition $p=o(1/m)$ is
equivalent, up to some constant factors, to
\[
    p=o\!\left(\frac{1}{\OPT\bigl(J_n^{r}\bigr)}\right).
\]
for \(r \in \{1,2,3\}\). This proves the theorem.
\end{proof}

\begin{remark}
The same padding argument can be applied to any hard instance of classical online bin packing with constant sizes. We stated the proof above
for Yao's $3/2$ construction for the sake of convenience as it already gives the sharp qualitative message we need here:
when $p=o(1/\OPT)$, sparse sampling is not strong enough to beat the classical online lower bounds.
\end{remark}


\begin{remark}
    The lower bound also extends to randomized algorithms. \cite{CHANDRA199215} gives a family of online bin packing instances on which every randomized algorithm has expected competitive ratio at least \(4/3\).
    We reduce this hard family to the AOS model by padding each instance with a sufficiently large number of dummy items of size \(0\). For such a padded instance, the sample revealed to the algorithm in the AOS model consists, with high probability, only of dummy items, and therefore carries essentially no information about the nontrivial part of the input. Consequently, when $p=o(1/\opt)$, it follows that no randomized algorithm in the AOS model can achieve expected competitive ratio smaller than \(4/3\).
\end{remark}

\section{Random-Order Model}
\label{sec: app roa}
In this section, we design an algorithm for the random-order model with expected competitive ratio of 1, settling the open problem posed by \cite{DBLP:conf/soda/Kenyon96}.
In the random-order model, a set of $n$ items is (adversarially) chosen, and the said set is randomly permuted, and then the input arrives in an online fashion.
Let the input set be $I$.
We design an algorithm that achieves an expected competitive ratio of $1$.

As mentioned in \cref{sec:roa}, it is easy to adapt our algorithm for the AOS model when we know $n$ as well as $\vol(I)$. \footnote{The model where optimal cost is known beforehand is called {\em known-$\opt$} model. Classical online bin packing is well-studied \cite{balogh2013semi}  in this {\em semi-online} model with a lower bound of 1.4 \cite{balogh2019lower}.}
We get rid of both these assumptions now.
First, in \Cref{sec:roa known n}, we devise our algorithm assuming that we know the value of $n$, the number of items in the input.
Later, in \Cref{sec:roa:gen}, we will get rid of this assumption to achieve our expected competitive ratio of $1$ in full generality.
\subsection{\texorpdfstring{Algorithm for Known Number of Items $n$}{Algorithm for known number of items n}}
\label{sec:roa known n}
In this section, we describe our algorithm for the random-order model when the input length is known.
At a high level, our strategy is to adapt the algorithm described in \cref{appsec:aos} for the AOS model:
we pack a certain prefix of the input using a greedy algorithm like Next-Fit and then, using this prefix as our sample, we pack the rest of the items using our 
algorithm for the AOS model.


We choose $p = 1/\vol(I)^{1/20}$ and pack the first $pn$ items using the Next-Fit algorithm.
Note that we do not know $\vol(I)$ and hence setting $p$ a priori is not possible.
However, in the later parts of the section, we formally see how we can detect when we reach a fraction of the input that is close to $1/\vol(I)^{1/20}$.

After we pack the first $pn$ items using Next-Fit, we use this set of $pn$ items as our sample, and pack the remaining items using our algorithm for bin packing under the AOS model with parameter $p$.
Again, note that to use the algorithm under AOS model, we need to set 
\begin{align*}
\delta = \frac{1}{\vol(I)^{1/10}}\:\text{ and }\: k=\frac{1}{\delta^2},
\end{align*}
which, in turn, assumes the knowledge of $\vol(I)$.
However, since we have detected $p$ as mentioned above, we can estimate $\vol(I)$ as $1/p^{20}$ and set $\delta$ and $k$ within a small, constant, factor of their desired values.

Now, first let us analyze the algorithm assuming that we can estimate $p$ as mentioned above.
Then we show how to estimate $p$.
Finally, we end with the pseudocode of the algorithm

\paragraph{Analysis of the Algorithm.}
We now analyze the algorithm.
\begin{theorem}
    \label{thm:random order high prob}
    With probability at least $1-26\exp(-\frac16 \opt(I)^{1/20})$,
    the number of bins used by our algorithm is at most
    \begin{align*}
        \opt(I) + 18\opt(I)^{19/20}.
    \end{align*}
\end{theorem}
\begin{proof}
    Let the prefix of the first $pn$ items be denoted by $S$.
    Since we use Next-Fit for this prefix, the number of bins used by our algorithm for this part is at most
    \begin{align*}
        2\opt(S) &\le 2p\left(1+\frac{3}{k\delta}+2\delta\right)\opt(I) + 6kp\opt(I)^{2/3}+4k\tag{by \cref{lem:opt-close}}\\
                &= 2p\left(1+\frac{5}{\opt(I)^{1/10}}\right)\opt(I)+6p\opt(I)^{13/15}+4\opt(I)^{1/5}\\
                &\le 12p\opt(I)+6p\opt(I)^{13/15}+4\opt(I)^{1/5}\\
                &\le 17\opt(I)^{19/20},
    \end{align*}
    with probability at least $1-4k\exp\left(-\frac{3p\delta}{8}\opt(I)^{1/3}\right) \ge 1-4\exp\left(-\frac14 \opt(I)^{11/60}\right)$.
    By \cref{lem:final psample high prob bound}, with probability at least $1-22\exp(-\frac 16\opt(I)^{1/20})$, the number of bins used to pack $I\setminus S$
    is at most
    \begin{align*}
        \opt(I)+65\opt(I)^{9/10}.
    \end{align*}
    Hence, the number of bins used to pack the entire input $I$ is at most
    \begin{align*}
        \opt(I) + 18\opt(I)^{19/20},
    \end{align*}
    with probability at least $1-26\exp(-\frac16 \opt(I)^{1/20})$.
    This completes the analysis.
\end{proof}

\paragraph{Estimation of $p$.}
We now explain how to detect when we reach $p$ fraction of the input.
For a random permutation $I_\sigma$ of the input $I$, and for a given $t\le n$,
define $I_\sigma(t)$ as the prefix of items till time $t$.
Our goal is to detect the time when we reach $pn$ items.
To perform this detection, we check for the first timestep $t$ when
\begin{align}
    \frac tn \text{ exceeds } \frac{1}{\vol(I_\sigma(t))^{1/19}} \eqqcolon f(t). \label{eq:check}
\end{align}
(The motive behind this check is as follows: In expectation, we know $\vol(I_\sigma(pn)) = p\vol(I) = \vol(I)^{19/20} = 1/p^{19}$. Hence, in the expected scenario, $p= 1/\vol(I_\sigma(pn))^{1/19}$.)

When we view this as an equation in one variable $t$, we note that the function $t/n$ is increasing, whereas $f(t)$ is decreasing (irrespective of $\sigma$).
So, the above equation has exactly one solution $\hat t$. We now show that $\hat t$ lies within the interval $(pn/2,2pn)$ with high probability.
\begin{lemma}
    \label{lem: check}
    With probability at least $1-4\exp\left(-\frac 18 \opt(I)^{17/60}\right)$, it holds that $pn/2\le \hat t \le 2pn$.
\end{lemma}
\begin{proof}
    We prove that $pn/2 \le \hat t$; showing the other side is analogous.
    To do so, if we can show that
    \begin{align}
        \frac{pn/2}{n} \le f(pn/2),\label{eq:check inequlaity}
    \end{align}
    with high probability, then we are done because of the previous stated reason that $t/n$ is increasing whereas $f(t)$ is decreasing and $\hat t$ is the unique solution to $t/n = f(t)$.
    \cref{eq:check inequlaity} can be equivalently transformed as follows.
    \begin{align}
        &\frac{pn/2}{n} \le f(pn/2)\nonumber\\
        \iff\: &\frac{1}{2\vol(I)^{1/20}} \le \frac{1}{\vol\left(I_\sigma\left(pn/2\right)\right)^{1/19}}.\nonumber
    \end{align}
    To show this inequality, it suffices to show
    \begin{align}
        &\frac{1}{\vol(I)^{1/20}} \le \frac{1}{\vol\left(I_\sigma\left(pn/2\right)\right)^{1/19}}\nonumber\\
        \iff\: &\vol\left(I_\sigma\left(\frac{pn}{2}\right)\right) \le \vol(I)^{19/20}.\label{eq:dkkdflkldlkdljkd}
    \end{align}
    Hence, we focus on showing \cref{eq:dkkdflkldlkdljkd}.
    Indeed, by Bernstein's inequality,
    \begin{align*}
        \prob{\vol\left(I_\sigma\left(\frac{pn}{2}\right)\right) - \frac{p}{2}\vol(I) \ge \frac{p}{2}\vol(I)^{2/3}} &\le 2\exp\left(-\frac38\cdot \frac p2 \opt(I)^{1/3}\right)\\
                                                    &\le 2\exp\left(-\frac 18 \opt(I)^{17/60}\right).
    \end{align*}
    This implies that with probability at least $1-2\exp\left(-\frac 18 \opt(I)^{17/60}\right)$,
    \begin{align*}
         \vol\left(I_\sigma\left(\frac{pn}{2}\right)\right) &\le  \frac 12\vol(I)^{19/20}+\frac 12\vol(I)^{2/3}\\
                                                    &\le \vol(I)^{19/20}.
    \end{align*}
    Analogous arguments show that $\hat t\le 2pn$ with probability at least $1-2\exp\left(-\frac 18 \opt(I)^{17/60}\right)$.
    This completes the proof.
\end{proof}
    Hence $\hat t/n$ is a good estimate of $p$.
    However, since $\hat t$ is a random variable, we instead consider $\tilde t$, the next integer power of, say, $6$ just greater than $\hat t$.
    Since $\hat t$ lies in $[pn/2,2pn]$ with high probability, it follows that $\tilde t$ can be one of two deterministic values.
    (For example, suppose $pn = 6^r$.
    If $\hat t < pn$, then $\tilde t = 6^r$; if $\hat t\ge pn$, we have $\tilde t = 6^{r+1}$.)
    For each of these two values of $\tilde t$, we know we can choose $p = \tilde t/n$
    and run the algorithm for the known $n, \vol(I)$ (by estimating $\vol(I)$ from $\tilde t$).
    Finally, we can apply a union bound over these two possibilities of $\tilde t$ and get \cref{thm:random order high prob}.

\paragraph{Pseudocode.}
For completeness, we give the full pseudocode in \cref{alg:randomorderwith n}.
\begin{algorithm}[H]
    \caption{Algorithm for the random-order model assuming $n$.}
    \label{alg:randomorderwith n}
    \begin{algorithmic}[1]
        \Repeat
            \State Next-Fit on the first $t$ items.
        \Until{$\frac tn$ exceeds $\frac{1}{\vol(I_\sigma(t))^{1/19}}$.}
        \State $p\gets \frac tn, S\gets$ the set of first $t$ items.
        \State $S'\gets \frac 1p$ copies of $S$, $\delta \gets p^2, k\gets 1/\delta^2$.
        \State Pack the rest of the input using \textsc{Learn-and-Execute}$(S',\delta,k)$.
    \end{algorithmic}
\end{algorithm}


\subsection{\texorpdfstring{Relaxing the Assumption on Knowledge of $n$}{Relaxing the Assumption on Knowledge of n}}
\label{sec:roa:gen}

We now describe the process for relaxing our assumption about the knowledge of $n$. In order to do this, we employ a variant of the doubling trick.
The algorithm runs in epochs.
In the first epoch $E_1$, the algorithm guesses $n$ to be $n_1\coloneqq 1$.
Let $n_i$ denote the total number of items till the end of the $i\Th$ epoch, which we denote by $E_i$.
At the start of the $(i+1)\Th$ epoch, the algorithm revises its guess of $n$ to $n_{i+1}\coloneqq n_i(1+\mu_{i+1})$ where
\begin{align*}
    \mu_{i+1} = \min\left(\frac{1}{\vol(E_1\cup\dots\cup E_i)^{1/5}},1\right),
\end{align*}
so that the $(i+1)\Th$ epoch contains $n_i\mu_{i+1}$ number of items.
In each epoch, we run the algorithm for random-order arrival with known number of items from \cref{sec:roa known n}.
The pseudocode is given in \cref{alg:randomorderwithoutn}.
\begin{algorithm}[H]
    \caption{Algorithm for the random-order model without knowing $n$.}
    \label{alg:randomorderwithoutn}
    \begin{algorithmic}[1]
        \State $i\gets 1$. \Comment{\texttt{Epoch number}}
        \State $n_i \gets 1$.
        \For{epoch $E_i$}
            \State Run the algorithm for random-order arrival with known number of items (\cref{sec:roa known n}).
            \State $ \mu_{i+1} = \min\left(\frac{1}{\vol(E_1\cup\dots\cup E_i)^{1/5}},1\right).$
            \State $n_{i+1} = n_i(1+\mu_{i+1})$.
            \State $i\gets i+1$
        \EndFor
    \end{algorithmic}
\end{algorithm}

For the sake of completeness, we give a complete pseudocode\footnote{\label{fn:roa}A slight catch and an easy fix is mentioned in \cref{thm:roa-final-comp}. This fix is only required to handle low probability events.}
in \cref{alg: RoA full pseudocode} by setting our algorithm into the \textsc{Learn-and-Execute} framework.
In this pseudocode, $E_i(t_i)$ denotes the set of first $t_i$ items in epoch $E_i$.

\begin{algorithm}[H]
    \caption{Full description of the algorithm for random order. (See footnote \ref{fn:roa}.)}
    \label{alg: RoA full pseudocode}
    \begin{algorithmic}[1]
        \State $i\gets 1$. \Comment{\texttt{Epoch number}}
        \State $n_i \gets 1$. (Set $n_0=0$.) \Comment{\texttt{number of items in the first $i$ epochs}}
        \For{epoch $E_i$}
            \Repeat
                \State Next-Fit on the first $t_i$ items of $E_i$.
            \Until{$\frac{t_i}{n_i-n_{i-1}}$ exceeds $\frac{1}{\vol(E_i(t_i))^{1/19}}$ or the epoch ends.}\Comment{\texttt{End of sampling in Epoch $E_i$}}
            \State $p_i\gets \frac{t_i}{n_i-n_{i-1}}, S_i\gets$ the set of first $t_i$ items in $E_i$.
            \State $S_i'\gets \frac{1}{p_i}$ copies of $S_i$, $\delta_i \gets p_i^2, k_i\gets 1/\delta_i^2$.
            \State Pack rest of $E_i$ using \textsc{Learn-and-Execute}$(S_i',\delta_i,k_i)$.
            \Statex
            \State $ \mu_{i+1} = \min\left(\frac{1}{\vol(E_1\cup\dots\cup E_i)^{1/5}},1\right).$\Comment{\texttt{Setting parameters for next epoch}}
            \State $n_{i+1} = n_i(1+\mu_{i+1})$.
            \State $i\gets i+1$
        \EndFor
    \end{algorithmic}
\end{algorithm}

\paragraph{Analysis of Algorithm.} We now analyze our algorithm.
Let $m$ denote the total number of epochs.
We partition the set of epochs into \emph{initial} epochs and \emph{final} epochs.
The initial epochs are the shortest prefix of epochs that together contain the first $\frac{n}{\vol(I)^{1/10}}$
items.
Specifically, if $m'$ denotes the smallest index such that $n_{m'} \ge \frac{n}{\vol(I)^{1/10}}$, then $E_1,\dots, E_{m'}$ are the initial epochs.
The rest of the epochs are the final epochs.

Intuitively, the analysis works in three steps.
First, we analyze initial epochs in \Cref{sec:roa:inep}.
Intuitively, the number of items  in initial epochs is small, thus their total volume (and bins needed to pack) is also small. 
Then,  we analyze final epochs in \Cref{sec:roa:finep}.
Note that there are only a small number of such epochs. 
As epoch sizes increase only by a small factor, the loss due to the last epoch is negligible. 
In other epochs, we use our algorithm for the known-$n$ case and use the corresponding guarantees over all (small number of) final epochs. 
Finally, we combine both cases and prove \Cref{thm:roaupper} in \Cref{sec:roa:combep}.
Let us now upper bound the number of items in the initial epochs.
\begin{claim}
    \label{claim: initial epochs}
    The initial epochs contain at most $\frac{2n}{\vol(I)^{1/10}}$ many items.
\end{claim}
\begin{proof}
We know $\abs{E_1\cup \dots\cup E_{m'}} = n_{m'} = (1+\mu_{m'})n_{m'-1}$.
By definition, $\mu_{m'} \le 1$ and $n_{m'-1} < \frac{n}{\vol(I)^{1/10}}$.
The claim then follows.
\end{proof}

We now upper bound the number of final epochs.

\begin{lemma}
\label{lem: Number of final epochs}
    There are at most $\vol(I)^{1/4}$ many final epochs.
\end{lemma}
\begin{proof}
    Recall that the final epochs are $E_{m'+1},E_{m'+2},\dots,E_m$.
    In the initial epochs, we have that the number of items that has arrived is at least $\frac{n}{\vol(I)^{1/10}}$,
    i.e., $n_{m'} \ge \frac{n}{\vol(I)^{1/10}}$. Moreover, by definition of $m$, we have that $n\ge n_{m-1}$.
    Therefore,
    \begin{align*}
       n \ge n_{m-1} = n_{m'}\Pi_{i = m'+1}^{m-1}(1+\mu_{i}) \ge \frac{n}{\vol(I)^{1/10}}\Pi_{i = m'+1}^{m-1}(1+\mu_{i}).
    \end{align*}
    Note that the definition of $\mu_i$-s implies that $\mu_1\ge \mu_2\ge \dots\ge \mu_m \ge \frac{1}{\vol(I)^{1/5}}$.
    Hence, we obtain that 
    \begin{align*}
        n \ge \frac{n}{\vol(I)^{1/10}}\left(1+\frac{1}{\vol(I)^{1/5}}\right)^{m-m'-1}.
    \end{align*}
    We now use the fact that $\log(1+x) \geq \frac{x}{2}$ for $0 < x \leq 1$ to get:
    \begin{align*}
        m - m'&\le 1+ \frac{\log \vol(I)}{10\log\left(1+\frac{1}{\vol(I)^{1/5}}\right)}\\
             &\le 1+\frac{2\vol(I)^{1/5}\log\vol(I)}{10}\\
             &\le \vol(I)^{1/4},
    \end{align*}
    for large enough $\vol(I)$.
    This completes the proof.
\end{proof}
We now account for the total number of bins packed in initial and final epochs separately. Let us deal with the initial epochs first.
\subsubsection{Analysis of Initial Epochs}
\label{sec:roa:inep}
\begin{lemma}
\label{lem: Initial bins vol bound}
    With probability at least $1-2\exp\left(-\frac{1}{8}\opt(I)^{4/5}\right)$, the total volume of the items in the initial epochs is at most $3\vol(I)^{9/10}$.
\end{lemma}
\begin{proof}
    By \cref{claim: initial epochs}, the number of items in the initial epochs is at most $\frac{2n}{\vol(I)^{1/10}} \eqqcolon n'$.
    Hence, to bound the volume of items in the initial epochs, we only need to bound the volume of the items in the prefix of length $n'$.
    Let $V$ denote the total volume in this prefix.
    We use Bernstein's inequality for sampling without replacement.
    \begin{align*}
        \prob{V-\frac{n'}{n}\vol(I) \ge \vol(I)^{9/10}} &\le 2\exp\left(-\frac{\vol(I)^{9/5}}{2\frac{n'}{n}\vol(I)+\frac23 \vol(I)^{9/10}}\right)\\
                                                    &\le 2\exp\left(-\frac{\vol(I)^{9/5}}{2\vol(I)+\frac23 \vol(I)^{9/10}}\right)\\
                                                    &\le 2\exp\left(-\frac38 \vol(I)^{4/5}\right)\\
                                                    &\le 2\exp\left(-\frac18 \opt(I)^{4/5}\right).
    \end{align*}
    The proof is complete after substituting $n' = \frac{2n}{\vol(I)^{1/10}}$.
\end{proof}

\begin{lemma}
    \label{lem: number of initial bins RoA}
    The number of bins used by the algorithm in the initial epochs is at most \\ $4\opt(I)^{189/190}$ with probability at least $1-2\exp\left(-\frac{1}{8}\opt(I)^{4/5}\right)$.
\end{lemma}
\begin{proof}
    Recall that in each epoch $E_i$, we run the algorithm for bin packing under random order with known number of items.
    And in each epoch $E_i$, after packing the initial prefix using Next-Fit, we choose a $\delta_i$ at least $\vol(E_i)^{-2/19}$,
    which we use to distinguish between small and large items in the epoch.
    Further, each bin opened in $E_i$ (with at most two exceptions) will be filled to a volume of at least $\delta_i$.
    Hence, the number of bins opened in $E_i$ can be trivially upper bounded by $\vol(E_i)/\delta_i+2 \le \vol(E_i)/\delta'+2$ 
    where $\delta' = 1/\opt(E_1\cup\dots\cup E_{m'})^{2/19}$.

    For simplicity, let us assume that in all the initial epochs combined, there is at most one bin which is not filled to a volume of at least $\delta'$.
    This can be easily done by utilizing such a bin opened during $E_{i-1}$ to pack items from $E_i$.

    Then, the number of bins used for the initial epochs is at most
    \begin{align*}
        \frac{\vol(E_1\cup\dots\cup E_{m'})}{\delta'}+1 &\le \vol(E_1\cup\dots\cup E_{m'})^{21/19}+1\\
                            &\le 3^{21/19}\vol(I)^{189/190}+1\tag{by \cref{lem: Initial bins vol bound}}\\
                            &\le 4\opt(I)^{189/190} \tag{for large enough $\opt(I)$}.
    \end{align*}
    This ends the proof.
\end{proof}
\subsubsection{Analysis of Final Epochs}
\label{sec:roa:finep}
Let us now move on to bound the number of bins packed in the final epochs.
The last epoch, i.e., $E_m$, needs to be analyzed separately because the actual number of items $n$ in the input may be strictly less than $n_m$.
(We have $n>n_{m-1}$ though.)
However, since the last epoch's length is very tiny compared to $n$, we can show that the number of bins required for the last epoch is small.
\begin{lemma}
    \label{lem: last epoch}
    The number of bins used to pack items in the last epoch is at most $5\opt(I)^{86/95}$ with probability at least $1-6\exp\left(- \opt(I)^{3/5}\right)$.
\end{lemma}
\begin{proof}
    Note that (irrespective of the number of items in the last epoch) each bin, with at most one exception, will be filled to volume of at least $\delta$,
    where $\delta = 1/\vol(I)^{2/19}$.
    Hence, if $V$ denotes the total volume of items in the last epoch, we have that the number of bins used for the last epoch
    is at most $V/\delta+1$.

    We now find an upper bound on $V$.
    Recalling that the last epoch contains at most $\mu_m n$ number of items, we first find an upper bound on $\mu_m$.
    Note that since each $\mu_i$ is at most $1$, we have $\abs{E_1\cup\dots\cup E_{m-1}} \ge n/2$.
    Hence, to upper bound $\mu_m$, we in turn lower bound $\vol(E_1\cup\dots \cup E_{m-1})$.
    Since $E_1\cup\dots \cup E_{m-1}$ contains at least $n/2$ items, to lower bound $\vol(E_1\cup\dots \cup E_{m-1})$, we can simply lower bound the volume of the first $n/2$ items. Let $V'$ denote this volume.
    Therefore, by Bernstein's inequality
    \begin{align*}
        \prob{\abs{V' - \frac{n/2}{n}\vol(I)} \ge \frac{n/2}{2n}\vol(I)}
        &\le 2\exp\left(-\frac{\frac{(n/2)^2}{4n^2}\vol(I)^2}{2\frac{n/2}{n}\vol(I)+\frac23\cdot\frac{n/2}{n}\vol(I)}\right)\\
        &\le 2\exp\left(-\frac{3}{128}\vol(I)\right)\\
        &\le 2\exp(-\opt(I)^{3/5})\tag{for large enough $\opt(I)$}.
    \end{align*}
    Therefore, $\mu_m \le 4^{1/5}/\vol(I)^{1/5} \le 2/\vol(I)^{1/5}$.
    Let $\mu_m'$ be the deterministic quantity $2/\vol(I)^{1/5}$.
    The number of items in the final epoch is at most $\mu_m'n$.
    Hence, we can apply Bernstein's inequality as follows to show that $V$ is at most $2\mu_m' \vol(I)$ with high probability:
    \begin{align*}
        \prob{V-\mu_m'\vol(I) \ge \mu_m'\vol(I)} &\le 2\exp\left(-\frac{(\mu_m')^2\vol(I)^{2}}{2\vol(I)+\frac 23\mu_m'\vol(I)}\right)\\
                                                &\le 2\exp\left(-\frac38{(\mu_m')^2\vol(I)}\right)\\
                                                &\le 2\exp\left(-\frac38 \vol(I)^{3/5}\right). \tag{as $\mu_m' \ge \vol(I)^{-1/5}$}
    \end{align*}
    Therefore, the number of bins used for the last epoch is at most
    \begin{align*}
        \frac{V}{\delta}+1 &\le \frac{2\mu_m'\vol(I)}{1/\vol(I)^{2/19}}+1\\
                    &\le 5\vol(I)^{86/95},
    \end{align*}
    with probability at least  $1-6\exp\left(- \opt(I)^{3/5}\right)$.
    This ends the proof.
\end{proof}

Now, we calculate the total number of bins used in the final epochs (excluding the last epoch).

\begin{lemma}
    \label{lem: opt of final epoch}
    For each final epoch $E_i$ (which is not the last epoch), we have with probability at least $1-\exp\left(-\frac14 \opt(I)^{1/120}\right)$ that
    \begin{align*}
        \opt(E_i)\le \frac{\abs{E_i}}{n}\opt(I) + 8\frac{\abs{E_i}}{n} \opt(I)^{39/40} + 3\opt(I)^{1/20}.
    \end{align*}
\end{lemma}
\begin{proof}
    Ideally, we would like to use \cref{lem:opt-close} to show $\opt(E_i)$ is roughly less than $\frac{\abs{E_i}}{n}\opt(I)$.
    However, we cannot do this directly since $E_i$ is a random chunk of the input.
    Hence, we take a different approach.
    
    Let $I_\sigma$ denote our input permutation and for any two timesteps $t_1<t_2$, let $I_\sigma(t_1,t_2)$ denote the input starting at time $t_1$ and ending at $t_2$.
    Let $s_\sigma$ and $t_\sigma$ respectively denote the start and end times of epoch $E_i$.
    Note that since $E_i$ is a final epoch, we have 
    \begin{align}
        \abs{E_i} = n_{i-1}\mu_i &\ge n_{m'}\mu_i\nonumber\\
                                &\ge \frac{n}{\vol(I)^{1/10}}\cdot \frac{1}{\vol(I)^{1/5}}\nonumber\\
                                &=  \frac{n}{\vol(I)^{3/10}}\nonumber\\
                                &\ge \frac{n}{\opt(I)^{3/10}}.\label{eq: min length of epoch}
    \end{align}
    We define $\opt(I)$ number of equidistant timesteps as follows (ignoring floors and ceilings):
    \begin{align*}
        T^{(0)} = 0, T^{(1)} = \frac{n}{\opt(I)}, T^{(2)} = \frac{2n}{\opt(I)}, \dots, T^{(\opt(I))} = n.
    \end{align*}
    Let $k_1(\sigma) < k_2(\sigma)$ be two integers such that
    \begin{align*}
        T^{(k_1(\sigma))} \le s_\sigma < t_\sigma \le T^{(k_2(\sigma))},
    \end{align*}
    and such that $k_1(\sigma)$ is maximum possible and $k_2(\sigma)$ is minimum possible.
    We have, by these definitions,
    \begin{align}
        t_\sigma-s_\sigma\le T^{(k_2(\sigma))}-T^{(k_1(\sigma))} \le  t_\sigma-s_\sigma+\frac{2n}{\opt(I)}. \label{eq: bound t-s}
    \end{align}
    Also, observe that
    \begin{align}
        k_2(\sigma)-k_1(\sigma) &= \frac{\opt(I)}{n}\left(T^{(k_2(\sigma))}-T^{(k_1(\sigma))}\right)\nonumber\\
                                &\ge \frac{\opt(I)}{n}(t_\sigma-s_\sigma)\nonumber\\
                                &= \frac{\opt(I)}{n}\abs{E_i}\nonumber\\
                                &\ge \opt(I)^{7/10}. \label{eq: bound k2-k1}
    \end{align}
    where the last inequality follows from \cref{eq: min length of epoch}.
    Now, consider any arbitrary (deterministic) integers $\ell_1,\ell_2$ such that $0\le \ell_1< \ell_2\le \opt(I)$ and $\ell_2-\ell_1 \ge \opt(I)^{7/10}$.
    Substituting $\delta = 1/\opt(I)^{1/40}$ and $k = 1/\delta^2$ in \cref{lem:opt-close} we obtain
    \begin{align}
        &\quad\opt(I_\sigma(T^{(\ell_1)},T^{(\ell_2)})) \nonumber\\
        &\le \frac{T^{(\ell_2)}-T^{(\ell_1)}}{n}(1+5\delta)\opt(I) + 3\left(\frac{T^{(\ell_2)}-T^{(\ell_1)}}{n}\right) \opt(I)^{43/60} + 2\opt(I)^{1/20}\nonumber\\
                &= \frac{T^{(\ell_2)}-T^{(\ell_1)}}{n}\opt(I) + 5\left(\frac{T^{(\ell_2)}-T^{(\ell_1)}}{n}\right)\opt(I)^{39/40} + 3\left(\frac{T^{(\ell_2)}-T^{(\ell_1)}}{n}\right) \opt(I)^{43/60}\nonumber \\
                    &\qquad\qquad\qquad\qquad\qquad\qquad\qquad\qquad\qquad\qquad\qquad\qquad\qquad\qquad+ 2\opt(I)^{1/20}\nonumber\\
                    &\le \frac{T^{(\ell_2)}-T^{(\ell_1)}}{n}\opt(I) + 8\left(\frac{T^{(\ell_2)}-T^{(\ell_1)}}{n}\right) \opt(I)^{39/40} + 2\opt(I)^{1/20}.\nonumber
    \end{align}
    We now use the definitions of $T^{(\ell_1)},T^{(\ell_2)}$ to obtain
    \begin{align}
                  \opt(I_\sigma(T^{(\ell_1)},T^{(\ell_2)}))  &\le (\ell_2-\ell_1)+8\left(\frac{\ell_2-\ell_1}{\opt(I)^{1/40}}\right) + 2\opt(I)^{1/20},\label{eq: opt ell1 ell2}
    \end{align}
    and the associated probability (from \cref{lem:opt-close}) becomes at least
    \begin{align}
        &\quad 1-4k\exp\left(\frac{-3\delta}{8}\cdot\frac{\ell_2-\ell_1}{\opt(I)}\opt(I)^{1/3}\right) \nonumber\\
        &\ge 1-\frac{4}{\delta^2}\exp\left(-\frac{3}{8\opt(I)^{1/40}}\cdot\frac{1}{\opt(I)^{3/10}}\opt(I)^{1/3}\right)\nonumber\tag{since $\ell_2-\ell_1 \ge \opt(I)^{7/10}$}\\
        &\ge 1-4\opt(I)^{1/20}\exp\left(-\frac{3}{8}\opt(I)^{1/120}\right),\label{eq: assoc prob}
    \end{align}
    for large enough $\opt(I)$.

Since $\ell_1\le \ell_2 \le \opt(I)$, there are at most $\opt(I)^2$ number of possibilities for the pair $(\ell_1,\ell_2)$.
Taking a union bound over all these possibilities, we obtain from \cref{eq: opt ell1 ell2} that for \emph{all} values of $\ell_1,\ell_2$ such that $\ell_2-\ell_1 \ge \opt(I)^{7/10}$,
\begin{align}
    \opt(I_\sigma(T^{(\ell_1)},T^{(\ell_2)})) \le (\ell_2-\ell_1)+8\frac{\ell_2-\ell_1}{\opt(I)^{1/40}} + 2\opt(I)^{1/20},\label{eq: opt l1 to l2}
\end{align}
with probability at least 
\begin{align*}
    1-4\opt(I)^{41/20} \exp\left(-\frac 38 \opt(I)^{1/120}\right) \ge 1-\exp\left(-\frac 14 \opt(I)^{1/120}\right), \tag{from \cref{eq: assoc prob}}
\end{align*}
for large enough $\opt(I)$. In particular, since $k_2(\sigma)-k_1(\sigma) \ge \opt(I)^{7/10}$ by \cref{eq: bound k2-k1}, we can use \cref{eq: opt l1 to l2}:
\begin{align*}
    &\quad\quad\opt(I_\sigma(T^{(k_1(\sigma))},T^{(k_2(\sigma))})) \\
    &\le (k_2(\sigma)-k_1(\sigma))+8\cdot\frac{k_2(\sigma)-k_1(\sigma)}{\opt(I)^{1/40}} + 2\opt(I)^{1/20}\\
                                                    &= \frac{T^{(k_2(\sigma))}-T^{(k_1(\sigma))}}{n}\opt(I) + 8\left(\frac{T^{(k_2(\sigma))}-T^{(k_1(\sigma))}}{n}\right)\opt(I)^{39/40}+2\opt(I)^{1/20}\\
                                                    &\le \frac{t_\sigma-s_\sigma+\frac{2n}{\opt(I)}}{n}\opt(I) +8\left(\frac{t_\sigma-s_\sigma+\frac{2n}{\opt(I)}}{n}\right)\opt(I)^{39/40}+2\opt(I)^{1/20}\tag{by \cref{eq: bound t-s}}\\
                                                    &\le \frac{t_\sigma-s_\sigma}{n}\opt(I) +8\left(\frac{t_\sigma-s_\sigma}{n}\right)\opt(I)^{39/40}+3\opt(I)^{1/20}\tag{for large $\opt(I)$}\\
                                                    &= \frac{\abs{E_i}}{n}\opt(I) + \frac{8\abs{E_i}}{n}\opt(I)^{39/40}+3\opt(I)^{1/20},
\end{align*}
with probability at least $1-\exp\left(-\frac 14 \opt(I)^{1/120}\right)$. Finally, we use the fact that $\opt(E_i)\le \opt(I_\sigma(T^{(k_1(\sigma))},T^{(k_2(\sigma))}))$ to complete the proof.
\end{proof}
We now use the above lemma to obtain a bound on the number of bins used in a final epoch $E_i$ (that is not the last).
\begin{lemma}
\label{lem:per-final-epoch-cost}
    With probability at least $1-3\exp\left(-\frac14 \opt(I)^{1/120}\right)$,
    the number of bins used to pack a final epoch $E_i$ (which isn't the last one) is at most
    \begin{align*}
        \Alg(E_i) &\le \frac{\abs{E_i}}{n}\opt(I) + \frac{3\abs{E_i}}{n}\opt(I)^{99/100}+6\opt(I)^{1/20}.
    \end{align*}
\end{lemma}
\begin{proof}
    Since in each epoch we use our random-order arrival algorithm for known number of items,
    by ~\cref{thm:random order high prob}, we obtain that with probability at least $1-26\exp(-\frac16 \opt(E_i)^{1/20})$, the number of bins used by our algorithm is at most
    \begin{align}
        \Alg(E_i) &\le \opt(E_i) + 18\opt(E_i)^{19/20}\nonumber\\
                   &\le \opt(E_i) + \opt(E_i)^{39/40}. \label{eq: RoA known n subroutine}
    \end{align}
    Even though the set $E_i$ is a random set, we can still obtain \cref{eq: RoA known n subroutine} because of the following reasoning.
    Conditioned on the sets $E_1, E_2,\dots, E_{i-1}$,  the number of items in $E_i$ is fixed. Then, for any set of already arrived items $E_1\cup\dots\cup E_{i-1}$,
    we can think of the set $E_i$ generated via a two-step process: 
        \begin{enumerate}
            \item Sample $|E_i|$ number of items uniformly randomly, without replacement, from the remaining set of items, i.e., $I\setminus (E_1\cup\dots\cup E_{i-1})$.
            \item Send these sampled items in uniform random order.
        \end{enumerate}
    The probability with which \cref{eq: RoA known n subroutine} holds is at least $1-26\exp(-\frac16 \opt(E_i)^{1/20})$, which is in terms of $\opt(E_i)$.
    To express this in terms of $\opt(I)$, we lower bound $\opt(E_i)$ as follows.
    We follow the notation in the proof of \cref{lem: opt of final epoch}.
    Similar to \cref{eq: bound t-s}, we obtain
    \begin{align*}
        t_\sigma-s_\sigma \ge T^{(k_2(\sigma)-1)}-T^{(k_1(\sigma)+1)}.
    \end{align*}
    Hence,
    \begin{align}
        \opt(E_i) \ge \vol(E_i) \ge \vol\left(I_\sigma\left(T^{(k_1(\sigma)+1)},T^{(k_2(\sigma)-1)}\right)\right). \label{eq: what is this}
    \end{align}
    We now apply Bernstein's inequality with $\lambda = \frac 12\left(\frac{T^{(k_2(\sigma)-1)}-T^{(k_1(\sigma)+1)}}{n}\right)\vol(I)$ to lower bound $V\coloneqq \vol\left(I_\sigma\left(T^{(k_1(\sigma)+1)},T^{(k_2(\sigma)-1)}\right)\right)$.
    Note that $\expec{V} = 2\lambda$. Hence
    \begin{align}
        \prob{\abs{V-2\lambda} \ge \lambda} \le 2\exp\left(-\frac{\lambda^2}{4\lambda+\frac 23 \lambda}\right). \label{eq: this is this}
    \end{align}
    Observe now that
    \begin{align*}
        \lambda &= \frac 12\left(\frac{T^{(k_2(\sigma)-1)}-T^{(k_1(\sigma)+1)}}{n}\right)\vol(I)\\
                &= \frac 12\left(\frac{T^{(k_2(\sigma))}-T^{(k_1(\sigma))}-(2n)/\opt(I)}{n}\right)\vol(I)\\
                &\ge \frac 12 \left(\frac{t_\sigma-s_\sigma-(2n)/\opt(I)}{n}\right)\vol(I)\\
                &\ge \frac 12 \left(\frac{n/\opt(I)^{3/10}-(2n)/\opt(I)}{n}\right)\vol(I)\\
                &\ge \frac{1}{12}\opt(I)^{7/10}.
    \end{align*}
    Hence, from \cref{eq: what is this}, \cref{eq: this is this}, we obtain
    \begin{align*}
        \opt(E_i) \ge V\ge  \lambda \ge \frac{1}{12}\opt(I)^{7/10},
    \end{align*}
    with probability at least $1-2\exp(-3\lambda/14) \ge 1-2\exp(-\frac{3}{14\cdot 12}\opt(I)^{7/10})$.
    As a result, we obtain that \cref{eq: RoA known n subroutine} holds with probability at least
    \begin{align*}
        \left(1-26\exp\left(-\frac{1}{72} \opt(I)^{7/200}\right)\right)\left(1-\exp\left(-\frac{3}{14\cdot 12}\opt(I)^{7/10}\right)\right) \ge 1-27\exp\left(-\frac{1}{72}\opt(I)^{7/200}\right).
    \end{align*}

    We now proceed towards upper bounding the r.h.s.\ of \cref{eq: RoA known n subroutine}.
    By \cref{lem: opt of final epoch}, we have
    \begin{align}
        \opt(E_i) \le \frac{\abs{E_i}}{n}\opt(I) + 8\frac{\abs{E_i}}{n} \opt(I)^{39/40} + 3\opt(I)^{1/20}.\label{eq: fmmmmmmmmm}
    \end{align}
    with probability at least $1-\exp\left(-\frac14 \opt(I)^{1/120}\right)$.
    Further, due to subadditivity of $f(x) = x^{39/40}$, we have
    \begin{align*}
    \opt(E_i)^{39/40} &\le \left( \frac{\abs{E_i}}{n} \right)^{39/40} \opt(I)^{39/40} \left( 1 + 8 \opt(I)^{-1/40} \right)^{39/40}+3\opt(I)^{1/20} \\
                &\le \left( \frac{\abs{E_i}}{n} \right)^{39/40} \opt(I)^{39/40} (2)+3\opt(I)^{1/20} \\
                &\le \frac{\abs{E_i}}{n} \left( \frac{n}{\abs{E_i}} \right)^{1/40} \opt(I)^{39/40} (2)+3\opt(I)^{1/20}.
\end{align*}

Since we have the bound $\abs{E_i} \ge n/\opt(I)^{3/10}$, we can bound the inverted fraction:
\begin{align*}
    \left( \frac{n}{\abs{E_i}} \right)^{1/40} &\le \left( \opt(I)^{3/10} \right)^{1/40} = \opt(I)^{3/400}.
\end{align*}

Substituting this back yields:
\begin{align*}
    \opt(E_i)^{39/40} &\le 2\cdot \frac{\abs{E_i}}{n} \opt(I)^{39/40} \cdot \opt(I)^{3/400}+3\opt(I)^{1/20} \\
     &\le 2 \cdot \frac{\abs{E_i}}{n} \opt(I)^{99/100}+3\opt(I)^{1/20}
\end{align*}
with probability at least $1-2\exp\left(-\frac14 \opt(I)^{1/120}\right)$.
Now, in \cref{eq: RoA known n subroutine}, we use the upper bound on $\opt(E_i)$ from 
\cref{eq: fmmmmmmmmm} and the above upper bound on $\opt(E_i)^{39/40}$ to obtain
\begin{align*}
    \Alg(E_i) &\le \frac{\abs{E_i}}{n}\opt(I) + 8\frac{\abs{E_i}}{n} \opt(I)^{39/40} + 6\opt(I)^{1/20}\\
                &\quad +2 \cdot \frac{\abs{E_i}}{n} \opt(I)^{99/100}+6\opt(I)^{1/20}\\
                &\le \frac{\abs{E_i}}{n}\opt(I) + \frac{3\abs{E_i}}{n}\opt(I)^{99/100}+6\opt(I)^{1/20},
\end{align*}
with probability at least $1-3\exp\left(-\frac14 \opt(I)^{1/120}\right)$.
This completes the proof.
\end{proof}

We now combine the above lemma and the guarantee we obtained for the last epoch (\cref{lem: last epoch})
to bound the number of bins in all the final epochs combined.
\begin{lemma}
    \label{lem: all final phases}
    With probability at least $1-4\exp\left(-\frac15 \opt(I)^{1/120}\right)$, the number of bins used by the algorithm for all the final epochs is at most
    \begin{align*}
        \opt(I) + 21\opt(I)^{99/100}.
    \end{align*}
\end{lemma}
\begin{proof}
    For the last epoch, by \cref{lem: last epoch}, the total number of bins required by our algorithm is at most $5\opt(I)^{86/95} \le \opt(I)^{99/100}$
    with probability at least $1-6\exp(-\opt(I)^{3/5})$ which in turn is at least $1-2\exp(-\frac15 \opt(I)^{1/120})$.

    For all the final epochs, except the last, combined, the total number of bins we use is at most
    \begin{align*}
        \sum_{i=m'+1}^{m-1}\Alg(E_i) &\le \sum_{i=m'+1}^{m-1}\left(\frac{\abs{E_i}}{n}\opt(I)+3\cdot \frac{\abs{E_i}}{n} \opt(I)^{99/100}+6\opt(I)^{1/20}\right)\\
                            &\le \opt(I)+17 \opt(I)^{99/100}+6(m-m')\opt(I)^{1/20}\\
                            &\le \opt(I)+20 \opt(I)^{99/100},\tag{by \cref{lem: Number of final epochs}}
    \end{align*}
    and this happens with probability at least $1-3(m-m')\exp\left(-\frac14 \opt(I)^{1/120}\right)$, which in turn is at least
    $1-2\exp\left(-\frac15 \opt(I)^{1/120}\right)$ due to \cref{lem: Number of final epochs}.

    Combining all the final epochs, i.e., including the last epoch, we obtain the lemma.
\end{proof}
\subsubsection{Combined Analysis over all Epochs}
\label{sec:roa:combep}
We now complete the analysis of our algorithm by combining the guarantees for initial and final epochs.
\begin{lemma}
    \label{lem: Roa alg final cost}
    The algorithm cost to pack the entire input $I$ is at most
    \begin{align*}
        \opt(I) + 25\opt(I)^{189/190}
    \end{align*}
    with probability at least $1-6\exp(-\frac15\opt(I)^{1/120})$.
\end{lemma}
\begin{proof}
    The proof directly follows from Lemma~\ref{lem: number of initial bins RoA} (for initial epochs) and \cref{lem: all final phases} (for final epochs).
    By \cref{lem: number of initial bins RoA}, the number of bins required for the initial epochs is at most $4\opt(I)^{189/190}$
    with probability at least $1-2\exp\left(-\frac 18\opt(I)^{4/5}\right)$.
    This probability is in turn at least $1-2\exp\left(-\frac 15\opt(I)^{1/120}\right)$ for large enough $\opt(I)$.

    On the other hand, by \cref{lem: all final phases}, the number of bins required for all the final epochs combined is at most
    $\opt(I) + 21\opt(I)^{99/100}$ with probability at least $1-4\exp\left(-\frac15 \opt(I)^{1/120}\right)$.

    Hence, the total number of bins used by our algorithm is at most $\opt(I)+25\opt(I)^{189/190}$ 
    with probability at least $1-6\exp\left(-\frac 15\opt(I)^{1/120}\right)$.
    This completes the proof.
\end{proof}

\begin{theorem}
    \label{thm:roa-final-comp}
    There exists an algorithm for bin packing under random-order with expected competitive ratio $1$.
\end{theorem}
\begin{proof}
    Let $A$ denote the good event as stated by \cref{lem: Roa alg final cost}.
    When $A$ does not occur, we bound the total number of bins used as follows.
    We know that in each epoch $E_i$, every bin, except possibly one under-filled bin, will be filled to a volume of at least $\delta_i$.
    Moreover, we also have a lower bound on $\delta_i$, which is $\delta_i \ge 1/\vol(I)^{2/19} \eqqcolon \delta$.
    We can also ensure that every bin in the final packing, except possibly one, will be filled to a volume of at least $\delta$
    by utilizing the under-filled bin of epoch $E_i$ to pack the small items from $E_{i+1}$.
    Hence we obtain,
    \begin{align*}
        \expec{\Alg} &\le \expec{\Alg | A}\prob{A} + \expec{\Alg | \bar A}\prob{\bar A}\\
                    &\le \opt(I) + 25\opt(I)^{189/190} + \left(\frac{\vol(I)}{\delta}+1\right)6\exp\left(-\frac15\opt(I)^{1/120}\right)\\
                    &= \opt(I) + 25\opt(I)^{189/190} + \left(\vol(I)^{21/19}+1\right)6\exp\left(-\frac15\opt(I)^{1/120}\right)\\
                    &\le \opt(I)+25\opt(I)^{189/190}+12\opt(I)^{21/19} \exp\left(-\frac15\opt(I)^{1/120}\right).
    \end{align*}
    However, note that for large enough $\opt(I)$, the term $\exp\left(-\frac15\opt(I)^{1/120}\right)$ can be upper bounded by $\opt(I)^{-21/190}$.
    Hence,
    \begin{align*}
        \expec{\Alg} \le \opt(I)+37\opt(I)^{189/190}.
    \end{align*}
    This completes the proof of \Cref{thm:roaupper}.
\end{proof}

\end{document}